\documentclass[numberwithinsect]{no-lipics}

\usepackage{amssymb}
\usepackage{mathtools}
\usepackage{bm}
\usepackage{subcaption}
\usepackage{stmaryrd}
\usepackage[draft]{fixme}
\usepackage{booktabs}
\usepackage{todonotes}
\usepackage{accents}

\usetikzlibrary{calc, matrix, decorations.pathreplacing}

\usetikzlibrary{arrows,arrows.meta,shapes.misc, decorations.pathreplacing,decorations.pathmorphing,calligraphy, patterns.meta}
\usetikzlibrary{calc,matrix}
\tikzset{dotmark/.style={circle,fill,inner sep=1.5pt}}
\tikzset{emptymark/.style={circle,draw,fill=white,inner sep=1.5pt}}
\tikzset{crossmark/.style={thick,inner sep=1.5pt}}

\SetKwComment{Comment}{$\triangleright$\ \rm}{}
\SetKwInput{KwInput}{Input}
\SetKwInput{KwOutput}{Output}
\SetKwProg{Fn}{}{}{}

\allowdisplaybreaks

\def\twoheadleadsto{\tikz[baseline=(a.base)]{\draw[%
    decorate,decoration={zigzag,segment length=4, amplitude=.9},%
    ] (0,0) -- (.25, 0);%
    \draw[%
    -{Classical TikZ Rightarrow}.{Classical TikZ Rightarrow},%
    ] (.25, 0) -- (.4, 0);%
    \node (a) at (.4/2,-.03) {\phantom{\(\leadsto\)}};%
}}

\newcommand{\onto}{\twoheadleadsto}

\newcommand{\A}{\mathcal{A}}

\def\ShowAuthNotes{1}
\ifnum\ShowAuthNotes=1
\newcommand{\authnote}[3]{\textcolor{#3}{[{\bf #1:} { {#2}}]}}
\else
\newcommand{\authnote}[3]{}
\fi
\providecolor{Magenta}{cmyk}{0,1,0,0}
\providecolor{Gray}{cmyk}{0,0,0,0.5}
\providecolor{ForestGreen}{cmyk}{0.91,0,0.88,0.12}
\newcommand{\added}[1]{\ifmmode\begingroup\color{Magenta}#1\endgroup\else{\color{Magenta}#1}\fi}
\newcommand{\removed}[1]{\ifmmode\begingroup\color{Gray}#1\endgroup\else{\color{Gray}#1}\fi}
\newcommand{\approved}[1]{\ifmmode\begingroup\color{ForestGreen}#1\endgroup\else{\color{ForestGreen}#1}\fi}

\newcommand{\Oh}{\mathcal{O}}
\newcommand{\Ohtilde}{\tilde{\Oh}}

\DeclareMathOperator*{\argmax}{arg\,max}
\DeclareMathOperator{\E}{\mathbb{E}}

\def\fragmentco#1#2{\bm{[}\,#1\,\bm{.\,.}\,#2\,\bm{)}}
\def\fragmentoc#1#2{\bm{(}\,#1\,\bm{.\,.}\,#2\,\bm{]}}
\def\fragmentoo#1#2{\bm{(}\,#1\,\bm{.\,.}\,#2\,\bm{)}}
\def\fragment#1#2{\bm{[}\,#1\,\bm{.\,.}\,#2\,\bm{]}}
\def\dd{\mathinner{.\,.}}
\newcommand{\fragmentcc}[2]{[#1\dd #2]}

\def\position#1{\bm{[}\,#1\,\bm{]}}

\newcommand{\ceil}[1]{\lceil #1 \rceil}
\newcommand{\floor}[1]{\lfloor #1 \rfloor}

\newcommand{\hd}{\delta_H}
\newcommand{\wed}{\mathsf{ed}^{w}}
\newcommand{\hdw}{\omega} 

\newcommand\selfed{\mathsf{self}\text{-}\ed}
\newcommand{\OccE}{\mathrm{Occ}^E}
\newcommand{\OccH}{\mathrm{Occ}^H}
\newcommand{\Occ}{\mathrm{Occ}}
\newcommand{\Mis}{\mathrm{Mis}}
\newcommand{\PILLAR}{\texttt{PILLAR}\xspace}
\newcommand{\Esigma}{\Sigma_{\varepsilon}}
\def\ipmOpName{{\tt IPM}\xspace}
\def\accOpName{{\tt Access}\xspace}
\def\extractOpName{{\tt Extract}\xspace}
\def\lenOpName{{\tt Length}\xspace}

\def\lceOpName{{\tt LCP}\xspace}
\def\lcbOpName{{\tt LCP$^R$}\xspace}

\def\lceOp#1#2{{\tt LCP}(#1, #2)}
\def\lcbOp#1#2{{\tt LCP}^R(#1, #2)}
\def\ipmOp#1#2{{\tt IPM}(#1, #2)}

\newcommand{\ed}{\mathsf{ed}}

\newcommand{\mA}{\mathcal{A}}
\newcommand{\mB}{\mathcal{B}}

\newcommand{\mC}{\mathcal{C}}

\newcommand{\mD}{\mathcal{D}}

\newcommand{\mO}{\mathcal{O}}

\newcommand{\hx}{\hat{x}}

\newcommand{\bF}{\mathbf{F}}

\newcommand{\bG}{\mathbf{G}}
\newcommand{\bH}{\mathbf{H}}

\newcommand{\bT}{\mathbf{T}}

\newcommand{\cP}{\mathcal{P}}
\newcommand{\diam}{\operatorname{diam}}

\renewcommand{\epsilon}{\varepsilon}

\DeclarePairedDelimiter\abs{\lvert}{\rvert}
\DeclarePairedDelimiter\norm{\lVert}{\rVert}

\makeatletter
\let\oldabs\abs
\def\abs{\@ifstar{\oldabs}{\oldabs*}}
\let\oldnorm\norm
\def\norm{\@ifstar{\oldnorm}{\oldnorm*}}
\makeatother

\newcommand{\defproblem}[3]{%
  \begin{problem}{#1}
    \PInput{#2}
    \POutput{#3}
  \end{problem}%
}

\newcommand{\WHPM}{\textsc{Weighted Hamming PM}}
\newcommand{\BED}{\textsc{Boundary ED}}
\newcommand{\DPED}{\textsc{Dynamic Prefix ED}}
\newcommand{\PME}{\textsc{Pattern Matching with Edits}}

\definecolor{decfirst}{HTML}{D55E00}
\definecolor{decmid}{HTML}{0072B2}
\definecolor{declast}{HTML}{009E73}
\newcommand{\cfirst}[1]{\textcolor{decfirst}{#1}}
\newcommand{\cmid}[1]{\textcolor{decmid}{#1}}
\newcommand{\clast}[1]{\textcolor{declast}{#1}}
\definecolor{decocc}{HTML}{C00000}
\newcommand{\cocc}[1]{\textcolor{decocc}{#1}}

\makeatletter
\renewenvironment{cases}{%
  \matrix@check\cases\env@cases
}{%
  \endarray\right.%
}
\def\env@cases{%
  \let\@ifnextchar\new@ifnextchar
  \left\lbrace
  \def\arraystretch{1.1}%
  \array{@{\;}c@{\quad}l@{}}%
}
\makeatother

\def\mid{\ensuremath :}

\def\emptyset{\varnothing}

\newcommand\thefont{\expandafter\string\the\font}

\newcommand{\MP}{\mathrm{M}_{P}}
\newcommand{\MT}{\mathrm{M}_{T}}
\newcommand{\MTw}[1]{\mathrm{M}_{T}(#1)}
\newcommand{\MPT}[1]{\mathrm{M}_{PT}(#1)}

\SetLabelAlign{inline}{#1}

\title{Near-Optimal Pattern Matching under\texorpdfstring{\\}{ } Weighted Edit Distance for Incompressible Patterns}

\author{Tomasz Kociumaka}{Max Planck Institute for Informatics, SIC,\\Saarbrücken, Germany}{tomasz.kociumaka@mpi-inf.mpg.de}{https://orcid.org/0000-0002-2477-1702}{}
\author{Jakob Nogler}{Massachusetts Institute of Technology\\Cambridge, United States}{jnogler@mit.edu}{https://orcid.org/0009-0002-7028-2595}{}

\titlerunning{Near-Optimal Weighted Edit Distance Pattern Matching for Incompressible Patterns}
\authorrunning{T. Kociumaka, J. Nogler}

\begin{document}
\pagenumbering{roman}
\maketitle
\begin{abstract}
In the \emph{Pattern Matching with Edits} problem, given a text $T$ of length $n$, a pattern $P$ of length $m$, and a threshold $k$, the task is to find the starting positions of all substrings of $T$ that are within edit distance $k$ of $P$.
The conditional hardness of edit distance [Backurs, Indyk; SICOMP'18] implies that $\Ohtilde(n+n/m\cdot k^{2-o(1)})$ time is the best one could hope for, and it long remained open whether this bound can be achieved.
Very recent manuscripts [\href{https://anonymath.ai/papers/R732C991NRV8}{anonymath:R732C991NRV8}, \href{https://hexagonmath.org/2612.05447v1}{hexagonmath:2612.05447}] show that, in general, it cannot: assuming the four-list Orthogonal Vectors Hypothesis, the problem requires $k^{8/3-o(1)}$ time already for $n=\Theta(m)$ and $k=\Theta(\sqrt{m})$.
The underlying hard instances, however, involve highly repetitive patterns.

We show that the quadratic bound can be achieved for \emph{incompressible} patterns: if the substring complexity $\delta(P)$, a standard repetitiveness measure based on the number of distinct substrings, exceeds $2k$ by a constant factor, then a randomized algorithm solves the problem in $\Ohtilde(n+n/m\cdot k^2)$ time, which is optimal up to subpolynomial factors assuming the Orthogonal Vectors Hypothesis.
Our algorithm extends to weighted edits: for integer edit costs between $1$ and $W$, it runs in $\Ohtilde(n+n/m\cdot W^3k^2)$ time.
\par 
\end{abstract}
\pagenumbering{arabic}

\section{Introduction}

In the classic \emph{Pattern Matching with Edits} problem~\cite{S80}, we are given a text $T$ of length $n$, a pattern $P$ of length $m$, and a threshold $k$, and the task is to find the starting positions of all substrings of $T$ that are within edit distance $k$ of $P$.
Here, the edit (Levenshtein) distance~\cite{Levenshtein66} $\ed(X,Y)$ between two strings $X$ and $Y$ is the minimum number of single-character edits (insertions, deletions, and substitutions) required to transform $X$ into $Y$.
Formally, the problem is defined as follows.

\defproblem{\PME}
{A pattern $P\in\Sigma^m$, a text $T\in\Sigma^n$, and a threshold $k\in\mathbb{Z}_{>0}$.}
{The set $\OccE_k(P,T)\coloneqq\{t\in\fragment{0}{n} \mid \exists_{t'\in\fragment{t}{n}}\,\ed(P,T\fragmentco{t}{t'})\leq k\}$ of starting positions of the $k$-error occurrences of $P$ in $T$.}

The problem arose in computational biology, signal processing, and text retrieval, where sequences are subject to mutations, measurement errors, and typos~\cite{Nav01}.
The first algorithm, given by Sellers~\cite{S80}, is based on dynamic programming and runs in $\Oh(nm)$ time.
As the threshold $k$ is much smaller than $m$ in typical applications~\cite{Nav01}, subsequent work focused on the dependence on $k$.
Landau and Vishkin improved the running time to $\Oh(nk^2)$~\cite{LV88} and then to $\Oh(nk)$~\cite{LandauV89}, and Sahinalp and Vishkin~\cite{SV96} were the first to achieve linear time for some $k=m^{\Omega(1)}$.
Cole and Hariharan~\cite{ColeH98} obtained $\Oh(n+n/m\cdot k^4)$ time, which is linear for $k=\Oh(m^{1/4})$.
Unless the pattern is mostly periodic, their algorithm takes only $\Oh(n+n/m\cdot k^3)$ time, and they conjectured that this running time is possible in general.
Two decades later, Charalampopoulos, Kociumaka, and Wellnitz~\cite{CKW22} obtained $\Ohtilde(n+n/m\cdot k^{3.5})$ time,\footnote{Throughout, $\Ohtilde(\cdot)$ hides factors polylogarithmic in the input size $n+m$.} and Kociumaka~\cite{Koc26} recently proved the conjecture up to polylogarithmic factors.
On the lower-bound side, the hardness of edit distance~\cite{bi18} rules out, assuming the Orthogonal Vectors Hypothesis, only $\Oh(n+n/m\cdot k^{2-\epsilon})$-time algorithms for a constant $\epsilon>0$~\cite{CKW22}, leaving a gap between quadratic and cubic dependence on $k$.

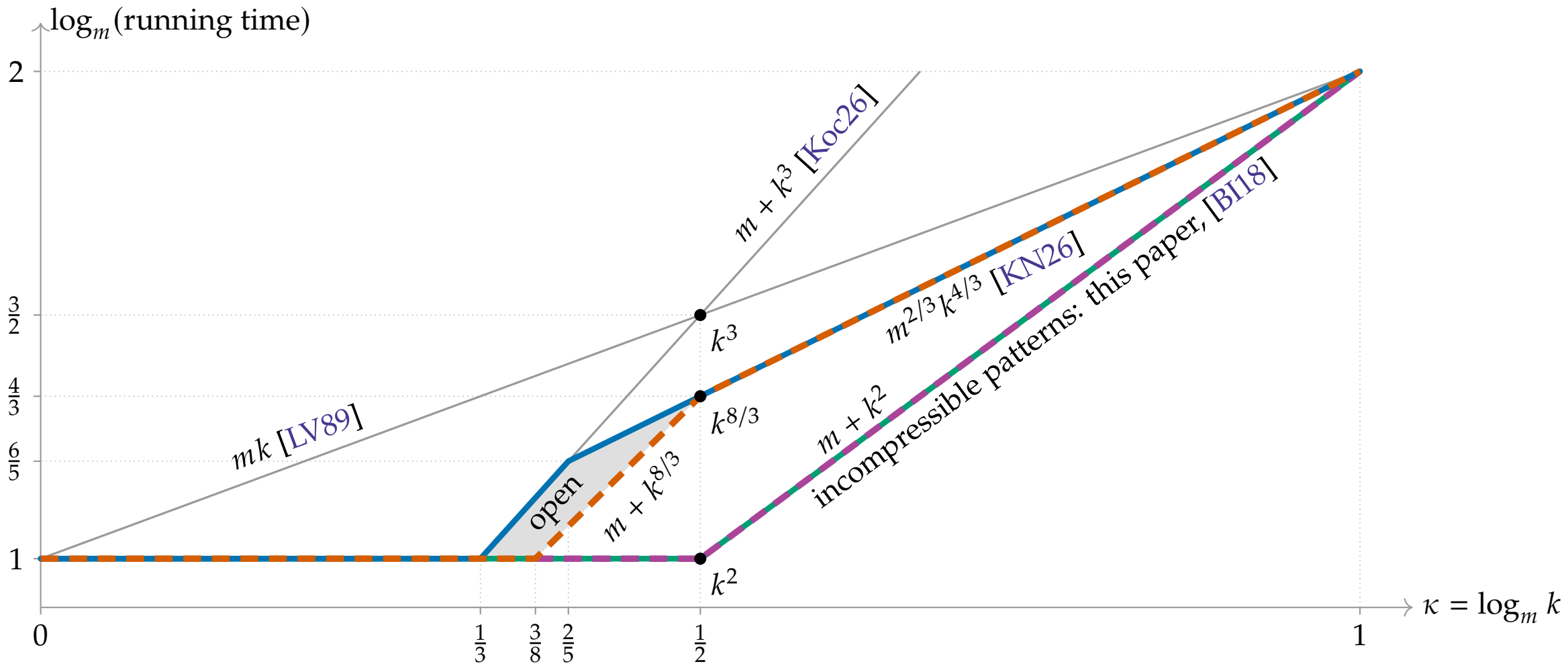
\begin{figure}[t]
    \centering
\definecolor{incomplower}{HTML}{AA4499}%
\begin{tikzpicture}[
    x=13cm, y=4.8cm, font=\footnotesize,
    line join=round,
    axis/.style={gray!80, line width=.4pt},
    guide/.style={gray!55, line width=.3pt, densely dotted},
    old/.style={gray!80, line width=.6pt},
    upper/.style={decmid, line width=1.6pt, line cap=round},
    lower/.style={decfirst, line width=1.8pt, dash pattern=on 5pt off 3pt},
    ourlower/.style={lower, draw=incomplower},
    ours/.style={declast, line width=1.6pt, line cap=round},
    lbl/.style={text=black, inner sep=2.5pt},
]
    \def\ybase{.9}

    \draw[guide] (1/3,\ybase) -- (1/3,1);
    \draw[guide] (3/8,\ybase) -- (3/8,1);
    \draw[guide] (2/5,\ybase) -- (2/5,6/5) -- (0,6/5);
    \draw[guide] (1/2,\ybase) -- (1/2,3/2) -- (0,3/2);
    \draw[guide] (0,4/3) -- (1/2,4/3);
    \draw[guide] (1,\ybase) -- (1,2) -- (0,2);

    \draw[axis,->] (0,\ybase) -- (1.04,\ybase) node[right, lbl] {$\kappa=\log_m k$};
    \draw[axis,->] (0,\ybase) -- (0,2.1) node[right, lbl] {$\log_m(\text{running time})$};
    \foreach \x/\l in {0/0, {1/3}/\frac13, {3/8}/\frac38, {2/5}/\frac25, {1/2}/\frac12, 1/1}
        \draw[axis] (\x,\ybase) -- ++(0,-2pt) node[below, lbl, inner xsep=0pt] {$\l$};
    \foreach \y/\l in {1/1, {6/5}/\frac65, {4/3}/\frac43, {3/2}/\frac32, 2/2}
        \draw[axis] (0,\y) -- ++(-2pt,0) node[left, lbl] {$\l$};

    \fill[gray!25] (1/3,1) -- (2/5,6/5) -- (1/2,4/3) -- (3/8,1) -- cycle;

    \draw[old] (0,1) -- (1,2)
        node[pos=.2, sloped, above, lbl] {$mk$~\cite{LandauV89}};
    \draw[old] (2/5,6/5) -- (2/3,2)
        node[pos=.72, sloped, above, lbl] {$m+k^3$~\cite{Koc26}};

    \draw[ours] (0,1) -- (1/2,1) -- (1,2);
    \draw[ourlower] (3/8,1) -- (1/2,1) -- (1,2);
    \path (1/2,1) -- (1,2)
        node[pos=.25, sloped, above, lbl] {$m+k^2$}
        node[pos=.5, sloped, below, lbl] {incompressible patterns: this paper,~\cite{bi18}};

    \draw[upper] (0,1) -- (1/3,1) -- (2/5,6/5) -- (1,2);
    \draw[lower] (0,1) -- (3/8,1) -- (1/2,4/3) -- (1,2);
    \path (1/2,4/3) -- (1,2)
        node[pos=.41, sloped, below, lbl] {$m^{2/3}k^{4/3}$~\cite{KN26}};
    \path (3/8,1) -- (1/2,4/3)
        node[pos=.52, sloped, below, lbl, inner sep=4pt] {$m+k^{8/3}$};

    \fill (1/2,3/2) circle (1.7pt) node[below right, lbl] {$k^{3}$};
    \fill (1/2,4/3) circle (1.7pt) node[below right, lbl] {$k^{8/3}$};
    \fill (1/2,1) circle (1.7pt) node[below right, lbl] {$k^{2}$};

    \node[rotate=46.2, inner sep=0pt, text=black] at (.3925,1.108) {open};
\end{tikzpicture}
    \caption{The exponent of $m$ in the running time of \PME{} for $n=\Theta(m)$ and $k=\Theta(m^{\kappa})$, up to subpolynomial factors: upper bounds for arbitrary (blue) and incompressible (green) patterns, conditional lower bounds (dashed), and earlier upper bounds (gray). The bounds of~\cite{KN26} are those of its first version.}
    \label{fig:exponent}
\end{figure}

Two very recent manuscripts~\cite{Ano26,KN26} settle the complexity of the problem almost completely, and, surprisingly, neither bound is optimal: the answer lies strictly in between.
Assuming the four-list Orthogonal Vectors Hypothesis,\footnote{The hypothesis states that, given four lists of $N$ vectors in $\{0,1\}^d$, one cannot decide in $\Oh(N^{4-\epsilon}d^{\Oh(1)})$ time, for any constant $\epsilon>0$, whether one can choose one vector from each list so that no coordinate is equal to $1$ in all four of them.} the problem requires $k^{8/3-o(1)}$ time already for $n=\Theta(m)$ and $k=\Theta(\sqrt{m})$~\cite{Ano26,KN26}.
More generally, $nk^{4/3\pm o(1)}/m^{1/3}$ time is necessary and sufficient whenever $k=\Theta(m^{\kappa})$ for a constant $1/2\leq\kappa<1$~\cite{KN26}.
The underlying algorithm works for all $m^{2/5}\leq k\leq m$ and improves upon~\cite{LandauV89}, the fastest algorithm for $k\geq\sqrt{m}$ since 1989, by a factor of roughly $(m/k)^{1/3}$.
Hence, up to subpolynomial factors, \cite{KN26} leaves only the case $m^{1/3}<k<\sqrt{m}$ open; see \cref{fig:exponent}.\footnote{The sources of~\cite{KN26} are maintained at \url{https://github.com/tomaszkociumaka/pattern_matching_with_edits}, together with addenda that, as of December 28, 2026, extend the lower bound to all real $\kappa$ and to longer texts and improve the upper bound in a part of this range. Further improvements are invited; see the repository for updates.}

This resolution is not entirely satisfactory, however: the hard instances behind the lower bounds of~\cite{Ano26,KN26} are highly repetitive, with both the pattern and the text consisting of many nearly identical copies of a single string.
\emph{Repetitiveness} is a central notion in string algorithms, underlying both classical tools such as periodicity and the modern theory of compressed data structures~\cite{N21}.
It is also remarkably robust: the common measures of the repetitiveness of a string $S$, including the size of the Lempel--Ziv parse~\cite{DBLP:journals/tit/ZivL77}, the size of the smallest grammar~\cite{Ryt03}, the number of runs in the Burrows--Wheeler transform~\cite{KempaKociumaka20}, and the size of the smallest string attractor~\cite{KP18}, are all within polylogarithmic factors of its \emph{substring complexity} $\delta(S)\coloneqq\max_{\ell}d_\ell(S)/\ell$, where $d_\ell(S)$ denotes the number of distinct length-$\ell$ substrings of $S$; moreover, $\delta(S)$ is a lower bound for each of them~\cite{KNP23}.
The patterns of the hard instances of~\cite{Ano26,KN26} satisfy $\delta(P)=\Oh(k/\log^2 k)$.

At the same time, highly repetitive patterns are of limited interest for approximate pattern matching.
First, they rarely arise: already Cole and Hariharan~\cite{ColeH98} believed that mostly periodic strings, an extreme case, are quite rare in practice.
Second, they are deliberately avoided: tools that search sequence databases for regions similar to a query routinely mask the low-complexity regions of the query, which would otherwise produce spurious matches.\footnote{For example, BLAST can mask regions such as long runs of a single character and short tandem repeats, using DUST~\cite{MGSA06} for nucleotide queries (where this is the default) and SEG~\cite{WF96} for protein queries.}
Third, when repetitive strings do arise, they can be processed in compressed form, by algorithms whose running time depends on the compressed size of the input~\cite{GS13,Tis14,BLRSSW15,CKW20}.
This raises the question of whether the quadratic dependence on $k$ can be achieved for the remaining patterns.

\subparagraph*{Our main result.}
We answer this question affirmatively: the quadratic dependence on $k$ can be achieved for \emph{incompressible} patterns, that is, whenever the substring complexity $\delta(P)$ of the pattern exceeds $2k$ by a constant factor.\ The text can be arbitrary, and $\delta(P)$ can be computed in $\Oh(m)$ time~\cite{CEKNP21}.

\begin{mtheorem}[Special case of \cref{thm:pmwe}]\label{thm:pme_incompressible}
    For every constant $\theta > 0$, there exists a randomized algorithm that, given $P \in \Sigma^{m}$, $T \in \Sigma^{n}$, and $k \in \mathbb{Z}_{> 0}$ with $\delta(P) \geq (2 + \theta) k$, computes $\OccE_{k}(P,T)$ in time $\Ohtilde(n + n/m \cdot k^2)$, correctly with high probability. \lipicsEnd
\end{mtheorem}

Assuming the Orthogonal Vectors Hypothesis, this running time is optimal up to subpolynomial factors: unlike the lower bounds of~\cite{Ano26,KN26}, the $k^{2-o(1)}$ lower bound of~\cite{bi18,CKW22} does not rely on compressibility.\footnote{Append the same $\lceil(2+\theta)k\rceil$ distinct fresh characters to both strings of a hard instance $(X,Y)$ to obtain $P$ and $T$. Then, $\delta(P)\geq(2+\theta)k$ because $P$ has that many distinct characters, and $0\in\OccE_k(P,T)$ if and only if $\ed(X,Y)\leq k$.}
The assumption on $\delta(P)$ is mild: for example, a uniformly random binary pattern satisfies it with high probability unless $k=\Omega(m/\log m)$, in which case the $\Oh(nm)$-time algorithm of Sellers~\cite{S80} matches the quadratic lower bound up to subpolynomial factors anyway.
It is also almost tight: for $k=\Theta(\sqrt{m})$, the hard instances of~\cite{Ano26,KN26} satisfy $k^{1-o(1)}\leq\delta(P)\leq\Oh(k/\log^2 k)$.

\subparagraph*{Weighted edits.}
In most applications, the cost of an edit depends on the characters involved: already Cole and Hariharan~\cite{ColeH98} noted that searching protein and nucleic acid databases requires appropriately weighted edits.
The weights used in practice are typically derived from substitution matrices, which score each pair of characters according to how frequently one replaces the other in related sequences, and they become small integers after normalization~\cite{GK25}.\footnote{Standard examples are the BLOSUM~\cite{HH92} and PAM~\cite{DSO78} matrices for amino acids.}
Formally, a \emph{weight function} $w:\Esigma^2\to\mathbb{R}_{\geq 0}$, where $\Esigma\coloneqq\Sigma\cup\{\varepsilon\}$, specifies the costs $w(a,b)$, $w(a,\varepsilon)$, and $w(\varepsilon,b)$ of substituting a character $a$ with a character $b$, deleting $a$, and inserting $b$, respectively; it is \emph{normalized} if $w(a,a)=0$ and $w(a,b)\geq1$ hold for all distinct $a,b\in\Esigma$.
With $\wed(X,Y)$ denoting the minimum total cost of edits that transform $X$ into $Y$ without editing any character more than once (see \cref{sec:preliminaries} for a formal definition), the \emph{Pattern Matching with Weighted Edits} problem asks to compute the set
\[
    \OccE_{k,w}(P,T)\coloneqq\{t\in\fragment{0}{n} \mid \exists_{t'\in\fragment{t}{n}}\,\wed(P,T\fragmentco{t}{t'})\leq k\},
\]
which coincides with $\OccE_k(P,T)$ if all edits have unit cost.

The $\Oh(nm)$-time algorithm of Sellers~\cite{S80} already supports weights, but the subsequent improvements do not: even small integer weights violate the monotonicity that the greedy approach of Landau and Vishkin~\cite{LV88,LandauV89} hinges on~\cite{GK25,CKW25}.
Only very recently, Charalampopoulos, Kociumaka, and Wellnitz~\cite{CKW25} obtained an $\Ohtilde(nk)$-time algorithm, very different from that of Landau and Vishkin, and an $\Ohtilde(n+n/m\cdot k^4)$-time algorithm, both for arbitrary normalized weights, as well as an $\Ohtilde(n+n/m\cdot W^4k^{3.5})$-time algorithm for metrics with values in $\fragmentcc{0}{W}\coloneqq\{0,1,\ldots,W\}$.

Our algorithm for incompressible patterns improves the dependence on $k$ and $W$ for integer weights.

\begin{restatable*}{mtheorem}{pmwe}
    \label{thm:pmwe}
    For every constant $0 < \theta \leq 1$, there exists a randomized algorithm that, given $P \in \Sigma^{m}$, $T \in \Sigma^{n}$, $k \in \mathbb{Z}_{> 0}$ with $\delta(P) \geq (2 + \theta) k$, and oracle access to a normalized weight function $w : \Esigma^2 \to \fragmentcc{0}{W}$, computes $\OccE_{k,w}(P,T)$ in time $\Ohtilde(n + n/m \cdot W^3 k^2)$, correctly with high probability.
\end{restatable*}

For $W=k^{o(1)}$, this is still optimal up to subpolynomial factors, assuming the Orthogonal Vectors Hypothesis. Unlike in the $\Ohtilde(n+n/m\cdot W^4k^{3.5})$-time algorithm of~\cite{CKW25}, $w$ need not be a metric.

\subparagraph*{Comparison with related results.}
A quadratic dependence on $k$ is also achieved in~\cite{Ano26} under several other structural assumptions.
Closest to our setting is a deterministic $\Ohtilde(n+n/m\cdot k^2)$-time algorithm for patterns whose fragments of a certain length $\Theta(k\log^2 n)$ all have \emph{self-edit distance}~\cite{CKW23} above a certain threshold $\Theta(k\log n)$~\cite[Theorem~9]{Ano26}.
This is a non-repetitiveness condition as well, but it is incomparable with ours.
On the one hand, it is local: it fails as soon as the pattern contains a single long run of the same character, whereas $\delta(P)\geq(2+\theta)k$ allows arbitrarily long periodic fragments, provided that the pattern as a whole has sufficiently many distinct substrings of some length.
On the other hand, it is satisfied by some patterns with $\delta(P)=\Ohtilde(1)$.\footnote{For example, consider a random hierarchy of strings: level $0$ consists of \smash{$\Theta(\log^2 n)$} distinct characters, and every further level has equally many strings, each the concatenation of \smash{$\Theta(\log^2 n)$} strings chosen independently and uniformly at random from the previous level. Let $P$ be the length-$m$ prefix of a string from a high enough level. Then, \smash{$\delta(P)=\Ohtilde(1)$} because $P$ has a grammar of size \smash{$\Ohtilde(1)$}. Yet, with high probability, all length-\smash{$\Theta(k\log^2 n)$} fragments of $P$ have self-edit distance $\omega(k\log n)$; intuitively, random sequences over large alphabets have only short common subsequences.}
The remaining algorithms of~\cite{Ano26} rely on a periodic structure of the pattern or of both strings, and all of them assume unit costs.

\subparagraph*{Further related work.}
For uniformly random patterns and texts, sublinear expected time suffices when $k$ is small~\cite{CL94,CM94}.
Pattern matching with edits has also been studied for compressed~\cite{GS13,Tis14,BLRSSW15,CKW20}, dynamic~\cite{CKW20}, and streaming~\cite{Sta17,KPS21,BK23} inputs, for circular patterns~\cite{CPR24}, and in the quantum~\cite{KNW24,KNW25} and one-way communication~\cite{KNW24,KNW26} models.
Computing the weighted edit distance of two strings has seen much recent progress as well~\cite{DGHKS23,CKW23,GK25,Wan26}.
Under Hamming distance, a quadratic dependence on $k$ is possible for all patterns~\cite{CFPSS16}, with improvements for large $k$~\cite{GU18}, most recently in~\cite{FJPU26}.

\subparagraph*{How this work was produced.}
The project dates back to the summer of 2023, when we devised the core of an $\Ohtilde(n+n/m\cdot k^{2.5})$-time algorithm for incompressible patterns, but neither worked out all the details nor wrote it down.
We returned to the project in July 2026 with the idea of using the marker lemma of Jin and Kociumaka~\cite{JinKociumaka25}.
We then proposed extending the approach to weighted Hamming distance, and a large language model (OpenAI's GPT-5.6) suggested using random metric partitions, which are now a key ingredient of our weighted marker lemma (\cref{thm:wmarkerlemma}).

In July and August 2026, we also asked GPT-5.6 to prepare a complete paper and to extend the results in several ways, including to weighted edit distance with small integer weights.
The resulting manuscript covered these extensions, but its approach was much more complicated than our own, whose details we worked out in August and September 2026 and which this paper follows.
The proof of \cref{lem:metric-partition} and, in adapted form, the proof of \cref{thm:wmarkerlemma} are taken from the AI-generated manuscript.
Various AI models, including Claude Fable, Claude Opus, GPT Astra, and GPT Sol, were later used to check and polish our write-up, to extend it to weighted edits, and to help us write the abstract, the introduction, and the overview.
Finally, our main results predate the recent manuscripts~\cite{Ano26,KN26}; this introduction inverts the chronology solely for the sake of exposition.

\section{Overview} \label{sec:overview}

Here, we outline the proof of \cref{thm:pmwe}.
Inspired by~\cite{BK23stoc,BK23}, the core of our algorithm is a simple randomized decomposition of $P$ and $T$ into blocks, which exists whenever $P$ is incompressible.
It leaves us with two problems: pattern matching under a weighted Hamming distance, with blocks as characters, and computing edit distances at the two ends of each occurrence.
To solve them, we combine four tools developed in recent years:
\begin{enumerate*}[(i), align=inline]
    \item the structural results on pattern matching with mismatches~\cite{CKW20}, by which there are $\Oh(k)$ occurrences with at most $k$ mismatches unless the pattern is almost periodic;
    \item the marker lemma~\cite{JinKociumaka25}, by which $\Ohtilde(k)$ positions cover the mismatches of all these occurrences;
    \item the communication complexity results for approximate pattern matching~\cite{KNW24}, by which the pairs of characters mismatched in these occurrences form a graph whose connected components are determined by just $\Oh(\log n)$ of the occurrences; and
    \item the dynamic edit distance algorithm~\cite{GK25}, which maintains the edit distance of two strings while they are being edited.
\end{enumerate*}

Throughout this section, let $P\in\Sigma^m$, $T\in\Sigma^n$, and $k\in\mathbb{Z}_{>0}$ satisfy $\delta(P)\geq(2+\theta)k$.
To make the presentation clearer, we make the following simplifying assumptions:
\begin{itemize}
    \item The threshold $k$ is at least a sufficiently large constant and satisfies $k<m/4$; the remaining cases are easier, and we do not discuss them here.
    \item We have $n\leq 3m/2$. This is not an issue because a longer text can initially be split into $\Oh(n/m)$ overlapping fragments of such length.
    \item We consider the unweighted edit distance. Thus, our goal is to compute the set $\OccE_k(P,T)$ of positions $t$ such that $\ed(P,T\fragmentco{t}{t'})\leq k$ for some $t'$, in $\Ohtilde(m+k^2)$ time.
    \item We have $\theta=1$, that is, $\delta(P)\geq 3k$.
\end{itemize}

\subsection{Block Decomposition}\label{sec:ov_decomposition}

The core of our approach is the following decomposition (we highlight some parts in color for easier readability).

\begin{lemma}[Simplified version of \cref{lem:cut}] \label{lem:cut_simplified}
    There is a randomized $\Oh(m)$-time algorithm that constructs $0=p_0<\cdots<p_{\bar{m}}=m$ and $0=t_0<\cdots<t_{\bar{n}}=n$ with $\bar{n}=\Oh(\bar{m})$, defining the blocks $P_i\coloneqq P\fragmentco{p_i}{p_{i+1}}$ and $T_j\coloneqq T\fragmentco{t_j}{t_{j+1}}$, such that every fixed fragment $\cocc{T\fragmentco{t}{t'}}$ with $\ed(P,\cocc{T\fragmentco{t}{t'}})\leq k$ satisfies the following with probability at least $1/4$:
    we have $\bar{m}\geq 2$ and
    \begin{equation}
        \ed(P,\cocc{T\fragmentco{t}{t'}}) = \cfirst{\ed(P_0,T\fragmentco{t}{t_h})} + \cmid{\sum_{i=1}^{\bar{m}-2}\ed(P_i,T_{h+i-1})} + \clast{\ed(P_{\bar{m}-1},T\fragmentco{t_{h+\bar{m}-2}}{t'})}
        \label{eq:cut_simplified}
    \end{equation}
    for some $h$ such that $t_{h-1}\leq t<t_h$ and $t_{h+\bar{m}-2}<t'\leq t_{h+\bar{m}-1}$. \lipicsEnd
\end{lemma}

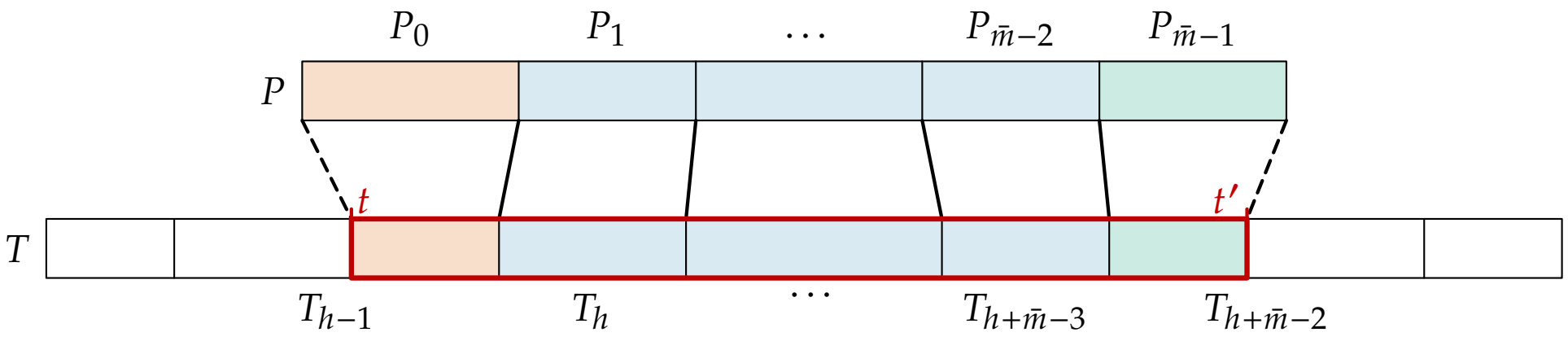
\begin{figure}[!htb]
    \centering
\begin{tikzpicture}[x=.8cm, y=.8cm, font=\small, line cap=round, line join=round]
    \fill[decfirst!20] (0,1.6) rectangle (2.2,2.2);
    \fill[decmid!15] (2.2,1.6) rectangle (8.1,2.2);
    \fill[declast!20] (8.1,1.6) rectangle (10,2.2);
    \fill[decfirst!20] (.5,0) rectangle (2,.6);
    \fill[decmid!15] (2,0) rectangle (8.2,.6);
    \fill[declast!20] (8.2,0) rectangle (9.6,.6);
    \draw (0,1.6) rectangle (10,2.2);
    \foreach \c in {2.2,4,6.3,8.1} \draw (\c,1.6) -- (\c,2.2);
    \draw (-2.6,0) rectangle (12.8,.6);
    \foreach \c in {-1.3,2,3.9,6.5,8.2,11.4} \draw (\c,0) -- (\c,.6);
    \foreach \a/\b in {2.2/2,4/3.9,6.3/6.5,8.1/8.2} \draw[thick] (\a,1.6) -- (\b,.6);
    \draw[thick,densely dashed] (0,1.6) -- (.5,.6);
    \draw[thick,densely dashed] (10,1.6) -- (9.6,.6);
    \draw[decocc,very thick] (.5,0) rectangle (9.6,.6);
    \draw[decocc,thick] (.5,0) -- (.5,.7);
    \draw[decocc,thick] (9.6,0) -- (9.6,.7);
    \node[above right,inner sep=1pt,text=decocc] at (.5,.6) {$t$};
    \node[above left,inner sep=1pt,text=decocc] at (9.6,.6) {$t'$};
    \node[left] at (0,1.9) {$P$};
    \node[left] at (-2.6,.3) {$T$};
    \foreach \x/\l in {1.1/P_0,3.1/P_1,5.15/\cdots,7.2/P_{\bar m-2},9.05/P_{\bar m-1}}
        \node[above] at (\x,2.2) {$\l$};
    \foreach \x/\l in {.35/T_{h-1},2.95/T_h,5.2/\cdots,7.35/T_{h+\bar m-3},9.8/T_{h+\bar m-2}}
        \node[below] at (\x,0) {$\l$};
\end{tikzpicture}
    \caption{The block decomposition of \cref{lem:cut_simplified} (schematic). The edit distance can be decomposed coherently with the blocks into a \cfirst{beginning}, a \cmid{middle}, and an \clast{end} part.}
    \label{fig:decomposition}
\end{figure}

In words, \cref{lem:cut_simplified} partitions $P$ into blocks $P_0,\ldots,P_{\bar{m}-1}$ and $T$ into blocks $T_0,\ldots,T_{\bar{n}-1}$, where $T$ has only a constant factor more blocks than $P$, such that every fixed approximate occurrence $T\fragmentco{t}{t'}$ respects the partition with constant probability.
That is, an optimal alignment\footnote{An \emph{alignment} of a string $X$ onto a string $Y$ describes a way of transforming $X$ into $Y$ by edits: every character of $X$ is either deleted or aligned to a character of $Y$, which it matches or is substituted with, the aligned characters appear in the same order in both strings, and the remaining characters of $Y$ are inserted. An alignment is \emph{optimal} if it makes $\ed(X,Y)$ edits. For further reference, see \cref{sec:preliminaries}.} of $P$ onto $T\fragmentco{t}{t'}$ maps the internal block boundaries of $P$ to consecutive block boundaries of $T$; see \cref{fig:decomposition}.
Thus, the occurrence consists of \cfirst{a suffix of some block $T_{h-1}$}, \cmid{the full blocks $T_h,\ldots,T_{h+\bar{m}-3}$}, and \clast{a prefix of $T_{h+\bar{m}-2}$}.
By \cref{eq:cut_simplified}, its cost is the sum of the costs of three kinds of alignments: of $P_0$ onto this suffix, of each $P_i$ with $i\in\fragment{1}{\bar{m}-2}$ onto the full block $T_{h+i-1}$, and of $P_{\bar{m}-1}$ onto this prefix.

Block decompositions that preserve the edit distance in this way were introduced by Bhattacharya and Kouck{\'{y}}~\cite{BK23stoc}. Based on locally consistent parsing, they partition every string into blocks generated by grammars of size $\Ohtilde(k)$ so that, for any two strings at edit distance at most $k$, with constant probability, the edit distance is the sum of the edit distances between the corresponding blocks~\cite[Theorem~1.1]{BK23stoc}.
In~\cite{BK23}, they use a variant where the first pattern block is aligned to a suffix of a text block to reduce streaming pattern matching with edits to pattern matching with mismatches, with blocks as characters.
For small $\delta(P)$, where our decomposition does not apply, theirs may consist of a single block. The main advantage of theirs is that it can be computed in $\Ohtilde(k)$ streaming space, whereas ours is simpler: the blocks are delimited by exact occurrences of a single sampled substring.

\Cref{eq:cut_simplified} is really helpful because it decouples the computation of $\OccE_k(P,T)$ into two problems, one for the \cmid{middle term} and one for the \cfirst{first} and the \clast{last term}, which take as input the blocks $P_0,\ldots,P_{\bar{m}-1}$ and $T_0,\ldots,T_{\bar{n}-1}$ of \cref{lem:cut_simplified} and are defined as follows.

\defproblem{\WHPM}
{The blocks of \cref{lem:cut_simplified} and a threshold $k$.}
{The set $H$ of positions $h\in\fragment{1}{\bar{n}-\bar{m}+1}$ with $\mathrm{mid}(h)\coloneqq\sum_{i=1}^{\bar{m}-2}\ed(P_i,T_{h+i-1})\leq k$, together with $\mathrm{mid}(h)$ for every $h\in H$.}

If we view every block $P_i$ and $T_j$ as a single character, where equal blocks give equal characters, and weight every pair of characters by the edit distance of the corresponding blocks, then $\mathrm{mid}(h)$ is the weighted Hamming distance between the string of the blocks $P_1,\ldots,P_{\bar{m}-2}$ and the string of the blocks $T_h,\ldots,T_{h+\bar{m}-3}$, hence the name of the problem.

\defproblem{\BED}
{The blocks of \cref{lem:cut_simplified}, a threshold $k$, and the set $H\subseteq\fragment{1}{\bar{n}-\bar{m}+1}$ from \WHPM{}.}
{For every $h\in H$, the sets $L_h\coloneqq\{(x,d) \mid d=\ed(P_0,T_{h-1}\fragmentco{x}{|T_{h-1}|})\leq k\}$ and\newline $R_h\coloneqq\{(y,d) \mid d=\ed(P_{\bar{m}-1},T_{h+\bar{m}-2}\fragmentco{0}{y})\leq k\}$.}

In the remainder of this section, we explain:
\begin{enumerate}[(1)]
    \item how a simple sampling algorithm yields \cref{lem:cut_simplified} (\cref{sec:ov_blocks});
    \item how we solve \WHPM{} in $\Ohtilde(m+k^2)$ time (\cref{sec:ov_weights,sec:ov_lemmas});
    \item how we solve \BED{} in $\Ohtilde(k^2)$ time for the set $H$ output by \WHPM{} (\cref{sec:ov_boundary}).
\end{enumerate}
The full problem can then be solved by combining the outputs of both problems for the same set $H$.
Consider $h\in H$ and $(x,d)\in L_h$ with $d+\mathrm{mid}(h)+\min\{d' \mid (y,d')\in R_h\}\leq k$.
As the edit distance is subadditive under concatenation, $t_{h-1}+x\in\OccE_k(P,T)$.
Conversely, by \cref{lem:cut_simplified}, every fixed $t\in\OccE_k(P,T)$ arises this way with probability at least $1/4$, so $\Oh(\log n)$ independent repetitions yield $\OccE_k(P,T)$ with high probability.

\subsection{Computing the Blocks}\label{sec:ov_blocks}

The blocks of \cref{lem:cut_simplified} are computed by the simple \cref{alg:cut_simplified}.
For $\ell\in\fragment{1}{m}$, let $d_\ell(P)$ denote the number of distinct length-$\ell$ substrings of $P$, so that $\delta(P)=\max_\ell d_\ell(P)/\ell$.
For strings $S$ and $X$, let $\Occ(S,X)\coloneqq\{x \mid S=X\fragmentco{x}{x+|S|}\}$ denote the set of exact occurrences of $S$ in $X$, which the Knuth--Morris--Pratt algorithm~\cite{KMP77} computes in $\Oh(|S|+|X|)$ time.

\begin{algorithm}[htb]
    \KwInput{Strings $P \in \Sigma^m$ and $T \in \Sigma^n$ with $n\leq 3m/2$.}
    \KwOutput{Indices $0=p_0<\cdots<p_{\bar{m}}=m$ and $0=t_0<\cdots<t_{\bar{n}}=n$.}

    Choose $\ell^*\in\fragment{1}{m}$ with $d_{\ell^*}(P)/\ell^*=\delta(P)$\;
    Sample $S$ uniformly among the distinct length-$\ell^*$ substrings of $P$\;
    Let $0=p_0<\cdots<p_{\bar{m}}=m$ be the sorted elements of $\Occ(S,P)\cup\{0,m\}$\;
    Let $0=c_0<\cdots<c_{n'}=n$ be the sorted elements of $\Occ(S,T)\cup\{0,n\}$, and let $z$ be such that $c_z\leq n/2<c_{z+1}$\;
    Let $0=t_0<\cdots<t_{\bar{n}}=n$ be the elements $c_j$ with $j\in\{0,n'\}\cup\fragment{z-\bar{m}+1}{z+\bar{m}}$\;
    \textbf{return} $p_0,\ldots,p_{\bar{m}}$ and $t_0,\ldots,t_{\bar{n}}$\;
    \caption{A simplified version of \cref{alg:cut}.}
    \label{alg:cut_simplified}
\end{algorithm}

We now give the very simple proof that \cref{alg:cut_simplified} satisfies \cref{lem:cut_simplified}.
Consider $\cocc{T\fragmentco{t}{t'}}$ with $d\coloneqq\ed(P,\cocc{T\fragmentco{t}{t'}})\leq k$ and an optimal alignment of $P$ onto it.
The \emph{breakpoints} of the alignment, which intuitively are its $d$ edits and its two endpoints, are formally the at most $d+2$ pairs $(x,y)$ of the alignment that are one of its endpoints $(0,t)$ and $(m,t')$ or at which it does not match $P\position{x}$ with $T\position{y}$; apart from them, the alignment matches characters of $P$ and $T$.
Call the sampled substring $S$ \emph{bad} if, for some breakpoint $(x,y)$, an occurrence of $S$ in $P$ starts in $\fragmentoc{x-\ell^*}{x}$ or an occurrence of $S$ in $T$ starts in $\fragmentoc{y-\ell^*}{y}$.
For a fixed breakpoint $(x,y)$, at most $\ell^*$ distinct length-$\ell^*$ strings start in $\fragmentoc{x-\ell^*}{x}$ in $P$, and at most $\ell^*$ start in $\fragmentoc{y-\ell^*}{y}$ in $T$.
As $S$ is uniform among the $d_{\ell^*}(P)=\ell^*\cdot\delta(P)$ distinct length-$\ell^*$ substrings of $P$, a union bound over the breakpoints shows that $S$ is bad with probability at most $(d+2)\cdot 2\ell^*/(\ell^*\cdot\delta(P))=2(d+2)/\delta(P)\leq 2(k+2)/(3k)\leq 3/4$.
If $S$ is not bad, then every occurrence of $S$ in $P$ is matched exactly to an occurrence of $S$ in $\cocc{T\fragmentco{t}{t'}}$, and vice versa.
Thus, the alignment maps the internal cuts $p_1,\ldots,p_{\bar{m}-1}$ of $P$ to the starting positions of the occurrences of $S$ in $\cocc{T\fragmentco{t}{t'}}$, which are consecutive cuts $c_{x+1},\ldots,c_{x+\bar{m}-1}$ of $T$. This yields \cref{eq:cut_simplified}.
Finally, $t'-t\geq m-k>3m/4\geq n/2$, so $t<n/2<t'$, and hence $x\leq z<x+\bar{m}$.
Therefore, the cuts $c_x,\ldots,c_{x+\bar{m}}$ are among the cuts kept by \cref{alg:cut_simplified}, and $\bar{n}\leq 2\bar{m}+1$.

We remark that the analysis of \cref{alg:cut_simplified} is the only place where we use that $P$ is incompressible, that is, that $\delta(P)\geq 3k$; the remaining steps work for arbitrary patterns. Moreover, $\delta(P)\geq(2+\theta)k$ for any constant $\theta>0$ suffices: the same argument then succeeds with probability $\Omega(\theta)$ instead of $1/4$, which only increases the number of repetitions to $\Oh(\theta^{-1}\log n)$.

\subsection{Weighted Hamming Distance: Learning the Weights}\label{sec:ov_weights}

We now turn to \WHPM{}, which handles the \cmid{middle term} of \cref{eq:cut_simplified}: given the blocks of \cref{lem:cut_simplified}, we want the set $H$ of positions $h\in\fragment{1}{\bar{n}-\bar{m}+1}$ with $\mathrm{mid}(h)=\sum_{i=1}^{\bar{m}-2}\ed(P_i,T_{h+i-1})\leq k$, together with $\mathrm{mid}(h)$ for every $h\in H$.
We first recast this task as pattern matching under a weighted Hamming distance whose characters are blocks.

\subparagraph*{Setup.}
We view the blocks as characters.
Let $\bar{\Sigma}$ contain one character $\sigma$ for each distinct string $X_\sigma$ among $P_1,\ldots,P_{\bar{m}-2}$ and $T_0,\ldots,T_{\bar{n}-1}$, so that equal blocks are represented by the same character.
Let $\bar{P}\in\bar{\Sigma}^{\bar{m}-2}$ and $\bar{T}\in\bar{\Sigma}^{\bar{n}}$ satisfy $X_{\bar{P}\position{i}}=P_{i+1}$ and $X_{\bar{T}\position{j}}=T_j$, and weight two characters by the edit distance of the strings they represent, that is, $\hdw(\sigma,\sigma')\coloneqq\ed(X_\sigma,X_{\sigma'})$.
For strings $X,Y\in\bar{\Sigma}^r$, the weighted Hamming distance is $\hd^{\hdw}(X,Y)\coloneqq\sum_{i=0}^{r-1}\hdw(X\position{i},Y\position{i})$.
Then, $\mathrm{mid}(h)=\hd^{\hdw}(\bar{P},\bar{T}\fragmentco{h}{h+\bar{m}-2})$, so \WHPM{} asks for the positions $h\in\fragment{1}{\bar{n}-\bar{m}+1}$ at which $\bar{P}$ occurs in $\bar{T}$ with weighted Hamming distance at most $k$.

After constructing $\bar{P}$ and $\bar{T}$ and a linear-time preprocessing, we can perform the so-called \PILLAR operations of Charalampopoulos, Kociumaka, and Wellnitz~\cite{CKW20} on $P$, $T$, $\bar{P}$, and $\bar{T}$ in constant time.
These are essentially the main operations on strings, such as accessing a character, extracting a fragment, and computing the longest common prefix of two fragments, so that we can conveniently use algorithms designed for the \PILLAR model; on strings subject to edits, \PILLAR operations take $\Ohtilde(1)$ time.
All running times in the remainder of this subsection and in \cref{sec:ov_lemmas} refer to the \PILLAR model, on top of this preprocessing.

\subparagraph*{An easy solution in a simplified setting.}
For $X,Y\in\bar{\Sigma}^r$, let $\Mis(X,Y)\coloneqq\{i\in\fragmentco{0}{r} \mid X\position{i}\neq Y\position{i}\}$ be the set of mismatches and $\hd(X,Y)\coloneqq|\Mis(X,Y)|$ the unweighted Hamming distance.
Since $\hdw(\sigma,\sigma)=0$ and distinct blocks have edit distance at least $1$, we have
\[
    \hd^{\hdw}(X,Y)=\sum_{i\in\Mis(X,Y)}\hdw(X\position{i},Y\position{i})\geq\hd(X,Y).
\]
Hence, $H\subseteq\OccH_k(\bar{P},\bar{T})\coloneqq\{h \mid \hd(\bar{P},\bar{T}\fragmentco{h}{h+|\bar{P}|})\leq k\}$, the set of $k$-mismatch occurrences of $\bar{P}$ in $\bar{T}$.
For this set, we use the following structural result of Charalampopoulos, Kociumaka, and Wellnitz.

\begin{theorem}[{\cite[Theorem 3.1]{CKW20}}]\label{thm:ckw20_overview}
    Let $\bar{P}$ and $\bar{T}$ be strings with $|\bar{T}|=\Oh(|\bar{P}|)$, and let $k$ be a positive integer. Then, at least one of the following holds:
    \begin{enumerate}[(1)]
        \item \emph{Few occurrences:} $|\OccH_k(\bar{P},\bar{T})|=\Oh(k)$.
        \item \emph{Periodic case:} there is a primitive string $\bar{Q}$ with $|\bar{Q}|\leq|\bar{P}|/(128k)$ such that $\hd(\bar{P},\bar{Q}^*)<2k$.\footnote{A non-empty string is \emph{primitive} if it is not a power of a shorter string, and $\bar{Q}^*$ denotes the infinite repetition of $\bar{Q}$; here, $\bar{P}$ is compared with the length-$|\bar{P}|$ prefix of $\bar{Q}^*$. See \cref{sec:preliminaries} for these notions.} \lipicsEnd
    \end{enumerate}
\end{theorem}

Moreover, using~\cite[Lemmas~3.14 and~4.4 and Main Theorem~8]{CKW20}, we can decide in $\Ohtilde(k^2)$ time in the \PILLAR model which case holds and, in the first case, compute $\OccH_k(\bar{P},\bar{T})$ together with $\Mis(\bar{P},\bar{T}\fragmentco{h}{h+|\bar{P}|})$ for every $h\in\OccH_k(\bar{P},\bar{T})$.
In the first case, \WHPM{} is easy if we can evaluate $\hdw$: by the identity above, $H$ consists of the positions $h\in\OccH_k(\bar{P},\bar{T})\cap\fragment{1}{\bar{n}-\bar{m}+1}$ with $\mathrm{mid}(h)=\sum_{i\in\Mis(\bar{P},\bar{T}\fragmentco{h}{h+|\bar{P}|})}\hdw(\bar{P}\position{i},\bar{T}\position{h+i})\leq k$, which we check with $\Oh(k)\cdot k=\Oh(k^2)$ evaluations of $\hdw$ in total.
This simplified setting ignores two difficulties:
\begin{enumerate}[(a)]
    \item \label{it:whpm:weights} \textbf{We do not know $\boldsymbol{\hdw}$:} evaluating it requires edit distance computations between possibly long blocks, and computing all required values independently is too slow for our time budget. Addressing this is the main task of this subsection. Intuitively, we construct the weights progressively, learning larger values of $\hdw$ only for the pairs of blocks that remain relevant.
    \item \label{it:whpm:periodic} \textbf{There is still the second case:} in the periodic case, $\bar{P}$ may have $\Theta(|\bar{T}|)$ occurrences. This case is more cumbersome but can be handled using the periodic structure, so we ignore it and assume the first case from now on.
\end{enumerate}

\subparagraph*{Addressing~\ref{it:whpm:weights}: learning the weights progressively.}
We use an inductive approach that refines the set of candidate positions while learning the weights.
More specifically, for a positive integer $\kappa$, let $\hdw_\kappa(\sigma,\sigma')\coloneqq\min\{\hdw(\sigma,\sigma'),\kappa\}$ be the weights truncated at $\kappa$, and consider the set
\[
    O_\kappa\coloneqq\{h \mid \hd^{\hdw_\kappa}(\bar{P},\bar{T}\fragmentco{h}{h+|\bar{P}|})\leq k\}.
\]
For a set $O$ of positions, let $E(O)\coloneqq\{(\bar{P}\position{i},\bar{T}\position{h+i}) \mid h\in O,\ i\in\Mis(\bar{P},\bar{T}\fragmentco{h}{h+|\bar{P}|})\}$ be the pairs of characters aligned at the mismatches of the positions in $O$.
Suppose that we know $O_\kappa$ and $\hdw_\kappa$ on $E(O_\kappa)$.

Then, it boils down to computing $\hdw_{2\kappa}$ on $E(O_\kappa)$, and in fact only on the known set $E_{\geq\kappa}(O_\kappa)\coloneqq\{(\sigma,\sigma')\in E(O_\kappa) \mid \hdw_\kappa(\sigma,\sigma')=\kappa\}$, because $\hdw_{2\kappa}=\hdw_\kappa$ on all other pairs.
Indeed, as $O_{2\kappa}\subseteq O_\kappa$, we then compute $O_{2\kappa}$ and $\hdw_{2\kappa}$ on $E(O_{2\kappa})$ with the same approach as in the simplified setting and in the same time: for each $h\in O_\kappa$, we sum $\hdw_{2\kappa}$ over the mismatches of $h$ and keep $h$ if the sum is at most $k$.

Taking $\kappa=1,2,4,\ldots$ is sufficient: we start with $O_1=\OccH_k(\bar{P},\bar{T})$ from \cref{thm:ckw20_overview}, as $\hdw_1$ is $1$ on every mismatch, and stop once $\kappa>k$, when every truncated term $\hdw_\kappa(\sigma,\sigma')=\kappa$ exceeds $k$, so that $O_\kappa\cap\fragment{1}{\bar{n}-\bar{m}+1}=H$ and $\hd^{\hdw_\kappa}$ yields $\mathrm{mid}(h)$.
This takes $\Oh(\log k)$ rounds, and we aim for $\Ohtilde(k^2)$ time per round in the \PILLAR model, which, together with the linear-time preprocessing, yields $\Ohtilde(m+k^2)$ time in total.

\subparagraph*{Computing $\boldsymbol{\hdw_{2\kappa}}$.}
It remains to compute $\hdw_{2\kappa}$ on $E_{\geq\kappa}(O_\kappa)$ in $\Ohtilde(k^2)$ time in the \PILLAR model, where we may assume $\kappa\leq k$, as otherwise $E_{\geq\kappa}(O_\kappa)=\emptyset$.
Let $\bG_\kappa$ be the graph on the characters $\bar{\Sigma}$ whose edges are the pairs in $E(O_\kappa)$, where an edge $\{\sigma,\sigma'\}$ has weight $\hdw(\sigma,\sigma')$.
We use two facts:
\begin{enumerate}[(1)]
    \item \label{it:facts:cover} few characters suffice to cover all pairs whose weight we need to learn;
    \item \label{it:facts:forest} the graph $\bG_\kappa$ has a cheap spanning forest.
\end{enumerate}
The first fact~\ref{it:facts:cover} reads as follows.

\begin{lemma}[Simplified version of \cref{cor:vertex_cover}]\label{lem:marker_overview}
    There is a set $C\subseteq\bar{\Sigma}$ of $\Ohtilde(k/\kappa)$ characters, computable in $\Oh(k^2)$ time, such that every pair in $E_{\geq\kappa}(O_\kappa)$ contains a character of $C$. \lipicsEnd
\end{lemma}

\Cref{lem:marker_overview} comes from our weighted marker lemma (\cref{thm:wmarkerlemma}), which neatly combines the unweighted marker lemma (mismatch container) of Jin and Kociumaka~\cite{JinKociumaka25} with random metric partitions in the spirit of~\cite{CKR05,FRT04}. We outline this combination in \cref{sec:ov_lemmas}.
The second fact~\ref{it:facts:forest} reads as follows.

\begin{lemma}[Simplified version of \cref{lem:cheap_forest}]\label{lem:forest_overview}
    There is a forest $\bF$ in $\bG_\kappa$ of total weight $\Ohtilde(k)$ that contains every character incident to an edge of $\bG_\kappa$, computable in $\Ohtilde(k^2)$ time together with an optimal alignment for each of its edges, such that every connected component of $\bG_\kappa$ contains at most $1+\Ohtilde(k/\kappa)$ trees of $\bF$. \lipicsEnd
\end{lemma}

\Cref{lem:forest_overview} builds on the insight of Kociumaka, Nogler, and Wellnitz~\cite{KNW24} on the communication complexity of approximate pattern matching, by which few positions of $O_\kappa$ already carry the connectivity of $\bG_\kappa$. We give more context in \cref{sec:ov_lemmas} as well.

Together, the two lemmas let us use the dynamic edit distance algorithm of Gorbachev and Kociumaka~\cite{GK25} (\cref{thm:dynamic_ed}), which maintains $\min\{\ed(X,Y),2\kappa\}$ under edits in $X$ and $Y$ with $\Ohtilde(\kappa^2)$ initialization time and $\Ohtilde(\kappa)$ time per edit in the \PILLAR model.
Fix $\sigma\in C$ and a tree of $\bF$ in the connected component of $\sigma$ in $\bG_\kappa$.
We initialize the algorithm with $X_\sigma$ and $X_{\sigma'}$ for a character $\sigma'$ of the tree, and we walk along an Euler tour of the tree: when moving along an edge $\{\sigma',\sigma''\}$, we turn $X_{\sigma'}$ into $X_{\sigma''}$ by applying the $\hdw(\sigma',\sigma'')$ edits of its optimal alignment.
This yields $\hdw_{2\kappa}(\sigma,\sigma'')$ for every character $\sigma''$ of the tree.
Every pair of $E_{\geq\kappa}(O_\kappa)$ is an edge of $\bG_\kappa$, so its two characters lie in the same connected component, and one of them lies in $C$ by \cref{lem:marker_overview}; hence, we obtain all required weights.
As the trees in one connected component have total weight $\Ohtilde(k)$, \cref{lem:marker_overview,lem:forest_overview} bound the running time by
\[
    \Ohtilde\Big(|C|\cdot\big((1+k/\kappa)\cdot\kappa^2+\kappa\cdot k\big)\Big)=\Ohtilde(k/\kappa\cdot k\kappa)=\Ohtilde(k^2).
\]

\subparagraph*{A slower alternative without the marker lemma.}
Without \cref{lem:marker_overview}, we could still compute the required weights in $\Ohtilde(k^{2.5})$ time.
Instead of the characters of $C$, we would use \emph{anchors} placed every $\sqrt{k}$ edits along the Euler tours, so that every character is within $\sqrt{k}$ edits of an anchor.
It suffices to consider the trees of $\bF$ in connected components with a pair of $E_{\geq\kappa}(O_\kappa)$; by \cref{lem:cheap_forest} and the triangle inequality, there are only $\Ohtilde(k/\kappa)$ of them, so we get $\Ohtilde(\sqrt{k}+k/\kappa)$ anchors.
Walking along the tours for each of them takes $\Ohtilde((\sqrt{k}+k/\kappa)\cdot k\kappa)=\Ohtilde(k^{2.5})$ time.
To obtain the weight of a pair $(\sigma,\sigma')\in E_{\geq\kappa}(O_\kappa)$, we make a detour: when the walk for an anchor within $\sqrt{k}$ edits of $\sigma$ reaches $\sigma'$, we temporarily turn the anchor into $\sigma$.
As each of the $\Oh(k)$ positions of $O_\kappa$ contributes at most $k/\kappa$ pairs, the detours take $\Ohtilde(k^2/\kappa\cdot\sqrt{k}\cdot\kappa)=\Ohtilde(k^{2.5})$ time in total.
The characters of $C$ are better anchors: there are only $\Ohtilde(k/\kappa)$ of them, and no detours are needed because every pair contains one.

\subsection{Marker Lemma and Modular Structure}\label{sec:ov_lemmas}

We now outline how \cref{lem:marker_overview,lem:forest_overview} are proved.

\subparagraph*{Where \cref{lem:marker_overview} comes from: clustering and the unweighted marker lemma.}
To prove \cref{lem:marker_overview}, we use the following marker lemma of Jin and Kociumaka, stated in our notation (see also \cref{lem:unweighted-container}).

\begin{theorem}[{Unweighted marker lemma, \cite[Corollary 4.6]{JinKociumaka25}}]\label{thm:jk_overview}
    Let $\bar{P}$ and $\bar{T}$ be strings with $|\bar{P}|\leq|\bar{T}|=\Oh(|\bar{P}|)$, and let $K$ be a positive integer. Then, there is a set $M\subseteq\fragmentco{0}{|\bar{T}|}$ of $\Ohtilde(K)$ positions such that, for every $h\in\OccH_K(\bar{P},\bar{T})$ and every $i\in\Mis(\bar{P},\bar{T}\fragmentco{h}{h+|\bar{P}|})$, we have $i\in M$ or $h+i\in M$. \lipicsEnd
\end{theorem}

That is, few positions cover the mismatches of all $K$-mismatch occurrences at once.
To transfer this to weights, we cluster the characters.
As $\hdw$ is the edit distance of the blocks, $\hdw_\kappa$ is a metric on $\bar{\Sigma}$.
By standard random metric partitions~\cite{CKR05,FRT04} (see \cref{lem:metric-partition}), there is a random partition of $(\bar{\Sigma},\hdw_\kappa)$ into clusters such that:
\begin{enumerate}[(i)]
    \item \label{it:partition:diam} every cluster has diameter at most $\kappa/2$;
    \item \label{it:partition:sep} every two characters $\sigma,\sigma'$ lie in different clusters with probability $\Oh(\log n\cdot\hdw_\kappa(\sigma,\sigma')/\kappa)$.
\end{enumerate}
Given such a partition, we construct strings $\bar{P}'$ and $\bar{T}'$ as follows: $\bar{P}'\position{i}$ is the cluster of $\bar{P}\position{i}$ for every $i\in\fragmentco{0}{|\bar{P}|}$, and $\bar{T}'\position{j}$ is the cluster of $\bar{T}\position{j}$ for every $j\in\fragmentco{0}{|\bar{T}|}$.
For a single partition, these strings satisfy the following claim.

\begin{claim}\label{clm:partition_overview}
    Let $K\coloneqq\ceil{c\cdot k\log n/\kappa}$ for a sufficiently large constant $c$, and let $M'$ be the set of $\Ohtilde(K)=\Ohtilde(k/\kappa)$ positions given by \cref{thm:jk_overview} for $\bar{P}'$ and $\bar{T}'$.
    Then, for every fixed $h\in O_\kappa$, with probability at least $1/2$, every $i$ with $\hdw_\kappa(\bar{P}\position{i},\bar{T}\position{h+i})=\kappa$ satisfies $i\in M'$ or $h+i\in M'$.
\end{claim}
\begin{claimproof}
    Fix $h\in O_\kappa$, so that $\sum_{i}\hdw_\kappa(\bar{P}\position{i},\bar{T}\position{h+i})\leq k$.
    By~\ref{it:partition:sep} and linearity of expectation, $\hd(\bar{P}',\bar{T}'\fragmentco{h}{h+|\bar{P}|})$ is $\Oh(k\log n/\kappa)$ in expectation.
    Hence, for $c$ large enough, Markov's inequality shows that $h\in\OccH_K(\bar{P}',\bar{T}')$ holds with probability at least $1/2$.
    By~\ref{it:partition:diam}, every $i$ with $\hdw_\kappa(\bar{P}\position{i},\bar{T}\position{h+i})=\kappa>\kappa/2$ satisfies $i\in\Mis(\bar{P}',\bar{T}'\fragmentco{h}{h+|\bar{P}|})$.
    Thus, whenever $h\in\OccH_K(\bar{P}',\bar{T}')$, \cref{thm:jk_overview} yields $i\in M'$ or $h+i\in M'$ for every such $i$.
\end{claimproof}

\Cref{lem:marker_overview} follows directly from \cref{clm:partition_overview} with more partitions.
We sample $r\coloneqq\ceil{\log_2(2n)}$ partitions independently and let $M$ be the union of the resulting sets $M'$, so that $|M|=\Ohtilde(k/\kappa)$.
For a fixed $h\in O_\kappa$, the guarantee of \cref{clm:partition_overview} fails for all $r$ partitions with probability at most $2^{-r}\leq 1/(2n)$.
By a union bound over the at most $n$ positions $h$, with positive probability, $i\in M$ or $h+i\in M$ holds for all $h\in O_\kappa$ and $i$ with $\hdw_\kappa(\bar{P}\position{i},\bar{T}\position{h+i})=\kappa$; this is our weighted marker lemma (\cref{thm:wmarkerlemma}).
Every pair of $E_{\geq\kappa}(O_\kappa)$ is of the form $(\bar{P}\position{i},\bar{T}\position{h+i})$ for such $h$ and $i$, so the characters $\bar{P}\position{i}$ with $i\in M\cap\fragmentco{0}{|\bar{P}|}$ and $\bar{T}\position{j}$ with $j\in M$ form a vertex cover of size $\Ohtilde(k/\kappa)$ of the graph on $\bar{\Sigma}$ with edge set $E_{\geq\kappa}(O_\kappa)$.
Notably, the clustering serves only the analysis, which shows that such a small vertex cover exists.
We know this edge set explicitly, and it has $\Oh(k^2)$ edges, as $|O_\kappa|\leq|\OccH_k(\bar{P},\bar{T})|=\Oh(k)$ and every position has at most $k$ mismatches.
Hence, the greedy $2$-approximation of a minimum vertex cover computes a set $C$ as in \cref{lem:marker_overview} in $\Oh(k^2)$ time.

\subparagraph*{Where \cref{lem:forest_overview} comes from: the modular structure.}
We describe the structure that gives \cref{lem:forest_overview}.
For a set $O$ of positions of $\bar{P}$ in $\bar{T}$, let $\bG[E(O)]$ be the graph on $\bar{\Sigma}$ with edge set $E(O)$, and let $\ell\coloneqq\min O$, $r\coloneqq\max O$, and $g\coloneqq\gcd(O-\ell)$.
For every $h\in O$ and $p$, the characters $\bar{P}\position{p}$ and $\bar{T}\position{h+p}$ are either equal or joined by an edge of $E(h)$, so they lie in the same connected component.
As $h\equiv\ell\pmod{g}$ for all $h\in O$, a periodicity argument yields the following modular structure (\cref{lem:cc_gs}):\footnote{The periodicity argument works if $r-\ell\leq|\bar{P}|$, which we assume here for simplicity. In general, we split $O$ into $\Oh(1)$ subsets with this property and construct the set $S$ described below for each of them. The union of these sets still consists of $\Oh(\log n)$ positions and yields the same connected components as $O$.}
\begin{itemize}
    \item \emph{for every residue $c\in\fragmentco{0}{g}$, the characters $\bar{P}\position{p}$ with $p\equiv c\pmod{g}$ and $\bar{T}\position{t}$ with $t\in\fragmentco{\ell}{r+|\bar{P}|}$ and $t-\ell\equiv c\pmod{g}$ form a class that lies in a single connected component;}
    \item \emph{every edge of $E(O)$ joins two characters of the same class.}
\end{itemize}
Thus, the connected components of $\bG[E(O)]$ depend only on $\ell$, $r$, and $g$, so we may replace $O$ by a \emph{succinct representation}: a set $S\subseteq O$ of $\Oh(\log n)$ positions with $\min S=\ell$, $\max S=r$, and $\gcd(S-\ell)=g$.
We obtain $S$ greedily: starting from $S=\{\ell,r\}$, as long as $\gcd(S-\ell)\neq g$, we add to $S$ a position $h\in O$ such that $h-\ell$ is not a multiple of $\gcd(S-\ell)$.
Every such addition replaces $\gcd(S-\ell)$ by a proper divisor, and thus at least halves it, so $\Oh(\log n)$ additions suffice.
Then, $\bG[E(S)]$ has the same connected components as $\bG[E(O)]$, and spanning trees of these components consist of edges of $E(S)$.
If $\hd^{\hdw}(\bar{P},\bar{T}\fragmentco{h}{h+|\bar{P}|})\leq k$ holds for every $h\in S$, these trees have total weight at most $k|S|=\Oh(k\log n)$, and the optimal alignments of their edges are computed by the static edit distance algorithm (\cref{fct:static_ed}) in $\Ohtilde(k^2)$ time.

For \cref{lem:forest_overview}, we apply this to $O\coloneqq O_\kappa$, where the bound holds with $\hdw_\kappa$ in place of $\hdw$.
As we know the weights only up to $\kappa$, we use only the edges of $E(S)$ of weight less than $\kappa$; omitting the at most $k/\kappa$ remaining edges per position of $S$ splits the spanning trees into $\Ohtilde(k/\kappa)$ additional trees.

\subsection{Boundary Edit Distances}\label{sec:ov_boundary}

We now turn to \BED{}, which handles the \cfirst{first} and the \clast{last} term of \cref{eq:cut_simplified}.
Recall that, for every $h\in H$, the set $L_h$ lists the suffixes of the block $T_{h-1}$ that are within edit distance $k$ of $P_0$, and the set $R_h$ lists the prefixes of the block $T_{h+\bar{m}-2}$ that are within edit distance $k$ of $P_{\bar{m}-1}$, each together with its distance.
As we are still in the first case of \cref{thm:ckw20_overview}, we have $|H|=\Oh(k)$, so these sets have total size $\Oh(k^2)$.
However, computing them from scratch for every $h\in H$ would be too slow.
Instead, we use the modular structure from \cref{sec:ov_lemmas} with $O\coloneqq H$, for which every $h\in H$ satisfies $\hd^{\hdw}(\bar{P},\bar{T}\fragmentco{h}{h+|\bar{P}|})\leq k$.
As $(h-1)-\ell\equiv g-1\pmod{g}$ for all $h\in H$, the blocks $T_{h-1}=X_{\bar{T}\position{h-1}}$ with $h\in H\setminus\{\ell\}$ lie in a single class, and hence in a single connected component of $\bG[E(H)]$, which is spanned by a tree of total weight $\Ohtilde(k)$ whose edges come with optimal alignments.
Symmetrically, the blocks $T_{h+\bar{m}-2}=X_{\bar{T}\position{h+|\bar{P}|}}$ with $h\in H\setminus\{r\}$ lie in a single connected component; the blocks for $h=\ell$ and $h=r$ are handled separately.
Along an Euler tour of such a tree, consecutive blocks differ by the edits of the alignments, which are $\Ohtilde(k)$ in total.
Hence, we want a dynamic edit distance algorithm that provides the edit distances between a fixed string and a whole range of suffixes of a string subject to edits.

\defproblem{\DPED}
{Strings $X,Y\in\Sigma^*$ and a threshold $k$, followed by a sequence of edits to $X$ and $Y$.}
{After the initialization and after every edit, the set $\mathrm{Pref}_k(X,Y)\coloneqq\{(x,d) \mid d=\ed(X\fragmentco{x}{|X|},Y)\leq k\}$.}

With $Y\coloneqq P_0$ and $X$ the current block of the Euler tour, \DPED{} yields $L_h$ for every block $T_{h-1}$ on the tour.
With the reversed strings $Y\coloneqq P_{\bar{m}-1}^R$ and $X$ the reversal of the current block, it yields $R_h$, as reversing turns suffixes into prefixes: $(x,d)\in\mathrm{Pref}_k(X,Y)$ if and only if $(|X|-x,d)\in R_h$.
We solve \DPED{} by adapting the dynamic edit distance algorithm of Gorbachev and Kociumaka~\cite{GK25} (\cref{lem:prefixdyned}): after $\Ohtilde(k^2)$ initialization time, every edit takes $\Ohtilde(k)$ amortized time and every query takes $\Oh(k)$ time in the \PILLAR model.
As the Euler tours make $\Ohtilde(k)$ edits and visit $\Ohtilde(k)$ blocks, \BED{} takes $\Ohtilde(k^2)$ time in total.

\section{Preliminaries}
\label{sec:preliminaries}

Our notation and conventions mostly follow those of Gorbachev and Kociumaka~\cite{GK25}.

\subparagraph*{Sets.}
For integers \(i, j \in \mathbb{Z}\), we use the interval \(\fragment{i}{j}\) to represent the set \(\{i, \ldots, j\}\), and \(\fragmentco{i}{j}\) to represent the set \(\{i, \ldots, j - 1\}\).
We define \(\fragmentoc{i}{j}\) and \(\fragmentoo{i}{j}\) similarly.
Moreover, for a set $S \subseteq \mathbb{Z}$ and $x \in \mathbb{Z}$ we define $S + x \coloneqq \{s + x \mid s \in S\}$.

\subparagraph*{Strings.}

For $0\leq i\leq j\leq |S|$, the \emph{fragment} $S\fragmentco{i}{j}$ of a string $S$ is the occurrence of $S\position{i}S\position{i+1}\cdots S\position{j-1}$ that starts at position $i$; a \emph{substring} of $S$ is a string that occurs in $S$ as some fragment.
Given a string $S \in \Sigma^{n}$, we denote by $d_{\ell}(S)$ the number of distinct length-$\ell$ substrings of $S$.
We define the \emph{substring complexity $\delta(S)$} of $S$ as
\[
    \delta(S) \coloneqq \max \{ \ d_{\ell}(S) / \ell \mid \ell \in \fragment{1}{n} \ \}.
\]

\subparagraph*{Alignments.} We start with the crucial notion of an \emph{alignment}, which gives us a formal way to
describe a sequence of edits to transform one string into another.

\begin{definition}[Alignment,~{\cite[Definition 2.3]{DGHKS23}}]
    A sequence $\mA = (x_t, y_t)_{t=0}^m$ is an \emph{alignment} of $X\fragmentco{x}{x'}$ onto
    $Y\fragmentco{y}{y'}$, denoted by $\mA: X\fragmentco{x}{x'} \onto Y\fragmentco{y}{y'}$, if
    $(x_0, y_0) = (x, y)$, $(x_m, y_m) = (x', y')$, and $(x_{t+1}, y_{t+1}) \in \{(x_t+1, y_t), (x_t, y_t+1), (x_t+1, y_t+1)\}$ for all $t \in \fragmentco{0}{m}$.
\end{definition}

For an alignment $\mA = (x_t, y_t)_{t=0}^m$ of $X\fragmentco{x}{x'}$ onto $Y\fragmentco{y}{y'}$ and an index $t \in \fragmentco{0}{m}$, we say that
\begin{itemize}
    \item $\mA$ \emph{deletes} $X\position{x_t}$ if $(x_{t+1}, y_{t+1}) = (x_t+1, y_t)$;
    \item $\mA$ \emph{inserts} $Y\position{y_t}$ if $(x_{t+1}, y_{t+1}) = (x_t, y_t+1)$;
    \item $\mA$ \emph{aligns} $X\position{x_t}$ to $Y\position{y_t}$
    if $(x_{t+1}, y_{t+1}) = (x_t+1, y_t+1)$;
    \item $\mA$ \emph{matches} $X\position{x_t}$ with $Y\position{y_t}$
    if $\mA$ aligns $X\position{x_t}$ to $Y\position{y_t}$ and
    $X\position{x_t} = Y\position{y_t}$;
    \item $\mA$ \emph{substitutes} $X\position{x_t}$ if $\mA$ aligns $X\position{x_t}$ to $Y\position{y_t}$ but
    $X\position{x_t} \neq Y\position{y_t}$.
\end{itemize}
Insertions, deletions, and substitutions are jointly called (character) \emph{edits}.
The \emph{inverse alignment} $\mA^{-1} \coloneqq (y_t, x_t)_{t=0}^m$ is an alignment of $Y\fragmentco{y}{y'}$ onto $X\fragmentco{x}{x'}$ that makes the same number of edits as $\mA$.

Given an alignment $\mA = (x_t, y_t)_{t=0}^m$ of $X\fragmentco{x}{x'}$ onto $Y\fragmentco{y}{y'}$, for every $\ell, r \in
\fragment{0}{m}$ with $\ell \leq r$
we say that $\mA$ aligns $X\fragmentco{x_\ell}{x_r}$ onto $Y\fragmentco{y_\ell}{y_r}$, and we call $(x_t, y_t)_{t=\ell}^{r}$ the \emph{induced alignment} of $X\fragmentco{x_\ell}{x_r}$ onto $Y\fragmentco{y_\ell}{y_r}$.

Given $\mA: X \onto Y$ and a fragment $X\fragmentco{x_\ell}{x_r}$ of $X$, we write $\mA(X\fragmentco{x_\ell}{x_r})$ for the fragment
$Y\fragmentco{y_\ell}{y_r}$ of $Y$ where
\[
    y_\ell \coloneqq \min\{y \mid (x_\ell, y) \in \mA\} \quad \text{ and } \quad
        y_r \coloneqq \begin{cases} |Y| & \text{if } x_r = |X|, \\ \min\{y \mid (x_r, y) \in \mA\} &\text{otherwise.}\end{cases}
\]
Intuitively, $\mA(X\fragmentco{x_\ell}{x_r})$ is the fragment that
$\mA$ aligns $X\fragmentco{x_\ell}{x_r}$ onto.

\subparagraph*{Weight Functions.}
Given an alphabet $\Sigma$, we set $\Esigma \coloneqq \Sigma \cup \{\varepsilon\}$.

\begin{definition}[Weight function]\label{def:weight}
    A \emph{weight function} is a function $w : \Esigma \times \Esigma \to \mathbb{R}_{\geq 0}$ such that, for all $a, b \in \Esigma$, we have $w(a,b) = 0$ if and only if $a = b$.
    We say that a weight function $w$
    \begin{itemize}
        \item is \emph{normalized} if $w(a,b) \geq 1$ holds for all $a, b \in \Esigma$ with $a \neq b$;
        \item is \emph{symmetric} if $w(a,b) = w(b,a)$ holds for all $a, b \in \Esigma$;
        \item satisfies the \emph{triangle inequality} if $w(a,b) \leq w(a,c) + w(c,b)$ holds for all $a, b, c \in \Esigma$;
        \item is a \emph{metric} on $\Esigma$ if it is symmetric and satisfies the triangle inequality. \qedhere
    \end{itemize}
\end{definition}

For an integer $W \geq 1$, we write $w : \Esigma^2 \to \fragmentcc{0}{W}$ to indicate that $w$ takes integer values not exceeding $W$.
Algorithms access weight functions through an oracle that evaluates $w(a,b)$ in constant time.

\subparagraph*{Weighted Edit Distance.}
For an alignment $\mA = (x_t, y_t)_{t=0}^m$ of $X\fragmentco{x}{x'}$ onto $Y\fragmentco{y}{y'}$ and a weight function $w$, we write $\wed_\mA(X\fragmentco{x}{x'}, Y\fragmentco{y}{y'})$ for
the \emph{cost} of $\mA$ with respect to $w$, that is, for the total cost of edits made by $\mA$, where
\begin{itemize}
    \item the cost of deleting $X\position{x_t}$ is $w(X\position{x_t},\varepsilon)$,
    \item the cost of inserting $Y\position{y_t}$ is $w(\varepsilon,Y\position{y_t})$,
    \item the cost of aligning $X\position{x_t}$ with $Y\position{y_t}$ is $w(X\position{x_t}, Y\position{y_t})$.
\end{itemize}
Accordingly, for $\ell, r \in \fragment{0}{m}$ with $\ell \leq r$, $\wed_\mA(X\fragmentco{x_\ell}{x_r}, Y\fragmentco{y_\ell}{y_r})$ denotes the cost of the induced alignment $(x_t, y_t)_{t=\ell}^{r}$ of $X\fragmentco{x_\ell}{x_r}$ onto $Y\fragmentco{y_\ell}{y_r}$.

We define the \emph{weighted edit distance} $\wed(X, Y)$ of strings $X, Y \in \Sigma^*$
with respect to a weight function $w$ as
the minimum $\wed_\mA(X, Y)$ achieved by any alignment $\mA$ of $X$ onto $Y$; an alignment attaining this minimum is called \emph{$w$-optimal}.
For a threshold $k \geq 0$, we also define a capped version
\[
    \wed_{\leq k}(X, Y) \coloneqq
        \begin{cases}
            \wed(X, Y) & \text{if } \wed(X, Y) \leq k,\\
            \infty & \text{otherwise}.
        \end{cases}
\]
If for every $a, b \in \Esigma$ we have that $w(a,b) = 1$ if $a \neq b$
and $w(a,b) = 0$ otherwise, then $\wed(X, Y)$ corresponds
to the standard \emph{unweighted} edit distance (also known as Levenshtein distance~\cite{Levenshtein66}), which we denote by $\ed(X,Y)$; accordingly, $\ed_\mA(X,Y)$ is the number of edits made by $\mA$, and an alignment $\mA$ with $\ed_\mA(X,Y)=\ed(X,Y)$ is called an \emph{optimal unweighted alignment}.

If $w$ is normalized, then every edit costs at least one, so $\ed_\mA(X,Y)\leq \wed_\mA(X,Y)$ holds for every alignment $\mA$ of $X$ onto $Y$, and $\ed(X,Y)\leq \wed(X,Y)$.
For every weight function $w$, reversing alignments shows that $\wed(X^R,Y^R)=\wed(X,Y)$, where $X^R$ denotes the reverse of $X$.
If $w$ is symmetric, then $\wed_{\mA^{-1}}(Y,X)=\wed_{\mA}(X,Y)$ holds for every alignment $\mA$ of $X$ onto $Y$, so $\wed(X,Y)=\wed(Y,X)$; if $w$ is a metric, then $\wed$ is a metric on $\Sigma^*$ by \cref{fct:triangle} below.

\begin{fact}[{\cite[Lemma 3.7]{CKW23}}] \label{fct:split-alignment}
    Let $X, Y \in \Sigma^*$ denote strings and let $\mA$ denote an alignment of $X$ onto $Y$.
    For every $(x,y)\in \mA$, we have
    \[\wed(X,Y)\le \wed(X\fragmentco{0}{x}, Y\fragmentco{0}{y}) +
    \wed(X\fragmentco{x}{|X|}, Y\fragmentco{y}{|Y|})\le \wed_{\mA}(X,Y). \qedhere\]
\end{fact}

\subparagraph{Breakpoint Representations.}
The \emph{breakpoint representation} of an alignment $\mA=(x_t,y_t)_{t=0}^m$ of $X\fragmentco{x}{x'}$ onto $Y\fragmentco{y}{y'}$
is the subsequence of $\mA$ consisting of pairs $(x_t,y_t)$ such that $t\in \{0,m\}$ or
$\mA$ does not match $X\position{x_t}$ with $Y\position{y_t}$.
Note that the size of the breakpoint representation is at most $2+\ed_\mA(X,Y)$ and that it
can be used to retrieve the entire alignment:
for any two consecutive elements $(x',y'),(x,y)$ of the breakpoint representation, it
suffices to add $(x-\delta,y-\delta)$ for $\delta \in \fragmentoo{0}{\max(x-x',y-y')}$.

\begin{fact}[{\cite[Fact 2.5]{DGHKS23}}]\label{fct:triangle}
    Consider strings $X,Y,Z\in \Sigma^*$ as well as alignments $\mA : X\onto Y$ and $\mB : Y\onto Z$.
    There exists a \emph{composition alignment} $\mB \circ \mA : X \onto Z$ satisfying the following properties for all $x\in \fragmentco{0}{|X|}$ and $z\in\fragmentco{0}{|Z|}$:
    \begin{itemize}
        \item $\mB\circ \mA$ aligns $X\position{x}$ to $Z\position{z}$ if and only if there exists $y\in \fragmentco{0}{|Y|}$ such that $\mA$ aligns $X\position{x}$ to $Y\position{y}$ and $\mB$ aligns $Y\position{y}$ to $Z\position{z}$.
        \item $\mB\circ \mA$ deletes $X\position{x}$ if and only if $\mA$ deletes $X\position{x}$ or there exists $y\in \fragmentco{0}{|Y|}$ such that $\mA$ aligns $X\position{x}$ to $Y\position{y}$ and $\mB$ deletes $Y\position{y}$.
        \item $\mB\circ \mA$ inserts $Z\position{z}$ if and only if $\mB$ inserts $Z\position{z}$ or there exists $y\in \fragmentco{0}{|Y|}$ such that $\mA$ inserts $Y\position{y}$ and $\mB$ aligns $Y\position{y}$ to $Z\position{z}$.
    \end{itemize}

    If a weight function $w$ satisfies the triangle inequality, then $\wed_{\mB \circ \mA}(X, Z) \leq \wed_{\mA}(X, Y) + \wed_{\mB}(Y, Z)$.
\end{fact}

\begin{fact}[{\cite[Corollary 8.2]{GK25}}]\label{cor:alignment-composition-algorithm}
    There is an algorithm that given strings $X, Y, Z \in \Sigma^*$ as well as the breakpoint representations of alignments $\mA : X \onto Y$ and $\mB : Y \onto Z$, in time $\Oh(\ed_{\mA}(X, Y) + \ed_{\mB}(Y, Z) + 1)$ builds the breakpoint representation of $\mB \circ \mA$. 
\end{fact}

\begin{lemma}[{\cite[Lemma 8.3]{GK25}}]\label{lem:triw}
    Consider strings $X,Y,Z\in \Sigma^*$, alignments $\mA : X \onto Y$ and $\mB : Y\onto Z$, and a weight function $w:\Esigma^2 \to \mathbb{R}_{\ge 0}$ such that $w(a,b) \le W$ for all $a, b \in \Esigma$ for some value $W$. 
    The composition alignment $\mC=\mB\circ \mA$ satisfies $\wed_{\mC}(X,Z)\le \wed_{\mA}(X,Y)+W\cdot \ed_{\mB}(Y,Z)$ and $\wed_{\mC}(X,Z)\le W \cdot \ed_{\mA}(X,Y) + \wed_{\mB}(Y,Z)$. \lipicsEnd
\end{lemma}

\begin{lemma}[{\cite[Corollary 8.4]{GK25}}]\label{lem:triw-cor}
    Consider strings $X,Y,X',Y' \in \Sigma^*$, alignments $\mA : X \onto Y$, $\mB : X \onto X'$, and $\mC : Y \onto Y'$, and a weight function $w : \Esigma^2 \to \mathbb{R}_{\ge 0}$ such that $w(a,b) \le W$ for all $a, b \in \Esigma$ for some value $W$.
    The composition alignment $\mD = \mC \circ (\mA \circ \mB^{-1})$ satisfies $\wed_{\mD}(X', Y') \le \wed_{\mA}(X, Y) + W \cdot (\ed_{\mB}(X, X') + \ed_{\mC}(Y, Y'))$. \lipicsEnd
\end{lemma}

\subparagraph{Exact and Approximate Pattern Matching.}

For a pattern $P \in \Sigma^m$ and a text $T \in \Sigma^n$, we denote the set of starting positions of \emph{exact occurrences} of $P$ in $T$ by
\(
    \Occ(P,T) \coloneqq \{t \in \fragment{0}{n-m} \mid P = T\fragmentco{t}{t+m}\}.
\)
In one of our proofs we use the following relationship between exact matches and periodicity.
\begin{lemma}[{\cite[Lemma 3.2]{KNW24}}]\label{fct:periodicity}
    Consider a non-empty pattern $P$ and a text $T$ with $|P|<|T|\le 2|P|+1$.
    If $\{0,|T|-|P|\}\subseteq \Occ(P,T)$, that is, $P$ occurs both as a prefix and as a suffix of $T$, then $\gcd(\Occ(P,T))$ is a period of $T$. \lipicsEnd
\end{lemma}

For strings $X,Y \in \Sigma^\ell$, we define the set of \emph{mismatch positions} by
\(
    \Mis(X,Y) \coloneqq \{i \in \fragmentco{0}{\ell} \mid X\position{i} \neq Y\position{i}\}.
\)
Given a function $\hdw : \Sigma \times \Sigma \to \mathbb{R}_{\geq 0}$, we define the \emph{weighted Hamming distance} of $X$ and $Y$ as
\(
    \hd^{\hdw}(X,Y) \coloneqq \sum_{i \in \fragmentco{0}{\ell}} \hdw(X\position{i},Y\position{i}).
\)
For a threshold $k \geq 0$, a pattern $P\in\Sigma^m$, and a text $T\in\Sigma^n$, the sets of starting positions of occurrences of $P$ in $T$ with \emph{weighted Hamming distance} at most $k$ and with \emph{weighted edit distance} (with respect to a weight function $w$) at most $k$ are, respectively,
\begin{align*}
    \OccH_{k,\hdw}(P,T) &\coloneqq \{t \in \fragment{0}{n-m} \mid \hd^{\hdw}(P,T\fragmentco{t}{t+m}) \leq k\},\\
    \OccE_{k,w}(P,T) &\coloneqq \{t \in \fragment{0}{n} \mid \exists_{t' \in \fragment{t}{n}}\,\wed(P,T\fragmentco{t}{t'}) \leq k\}.
\end{align*}
If $\hdw(a,b) = 1$ holds for all $a \neq b$ and $\hdw(a,a) = 0$ holds for all $a$, we omit $\hdw$ and write $\hd$ and $\OccH_k$; in particular, $\hd(X,Y)=|\Mis(X,Y)|$.
A positive integer $q$ is a \emph{period} of a string $X$ if $X\position{i}=X\position{i+q}$ for every $i \in \fragmentco{0}{|X|-q}$.
A non-empty string $Q$ is \emph{primitive} if it is not a power of a shorter string.
We write $Q^*$ for the infinite repetition of $Q$ and use $\Mis(X,Q^*)$, $\hd(X,Q^*)$, and $\hd^{\hdw}(X,Q^*)$ to mean comparison with the length-$|X|$ prefix of $Q^*$.

Finally, we use the so-called \emph{Standard Trick} to reduce the length of the text.

\begin{proposition}[Standard Trick]\label{prp:standard}
    Let $P \in \Sigma^m$, $T \in \Sigma^n$, and $k \in \mathbb{Z}_{\geq 0}$. For integers $\alpha \geq 1$ and $\beta \geq 0$, set
    \(
        T_c \coloneqq T\fragmentco{c\alpha}{\min\{n,c\alpha+m+\beta\}}
    \)
    for $c \in \fragment{0}{\floor{n/\alpha}}$.
    Then,
    \begin{enumerate}
        \item If $\beta \geq \alpha-1$, then
        \(
            \OccH_{k,\hdw}(P,T) = \bigcup_{c=0}^{\floor{n/\alpha}} (\OccH_{k,\hdw}(P,T_c) + c\alpha)
        \)
        for any function $\hdw : \Sigma \times \Sigma \to \mathbb{R}_{\geq 0}$.
        \label{prp:standard:a}
        \item If $\beta \geq \alpha+k-1$, then
        \(
            \OccE_{k,w}(P,T) = \bigcup_{c=0}^{\floor{n/\alpha}} (\OccE_{k,w}(P,T_c) + c\alpha)
        \)
        for any normalized weight function $w$.
        \label{prp:standard:b}
    \end{enumerate}
\end{proposition}
\begin{proof}
    Every occurrence in $T_c$ gives an occurrence in $T$ after shifting its starting position by $c\alpha$, proving the right-to-left inclusions.
    Conversely, consider an occurrence starting at $t$, witnessed by a fragment $T\fragmentco{t}{t'}$.
    In the Hamming case, $t'-t=m$. In the edit case, $t'-t \leq m+k$, since a witnessing alignment has at most $k$ insertions by normalization of $w$.
    Set $c \coloneqq \floor{t/\alpha}$. Then $c \in \fragment{0}{\floor{n/\alpha}}$ and $c\alpha \leq t \leq c\alpha+\alpha-1$.
    In either case, the respective bound on $\beta$ gives
    \(
        t' \leq c\alpha+\alpha-1+(t'-t) \leq c\alpha+m+\beta.
    \)
    Together with $t' \leq n$, this shows that $T\fragmentco{t}{t'}$ is contained in $T_c$, so $t-c\alpha$ belongs to the corresponding occurrence set in $T_c$.
\end{proof}

\subparagraph*{The \PILLAR Model.}
In the \PILLAR model of Charalampopoulos, Kociumaka, and Wellnitz~\cite{CKW20}, algorithms access a family $\mathcal{X}$ of strings only through fragments $X\fragmentco{\ell}{r}$ of strings $X\in\mathcal{X}$ and the following operations on fragments $S$ and $S'$:
\begin{itemize}
    \item $\extractOpName(S,\ell,r)$: retrieve the fragment $S\fragmentco{\ell}{r}$;
    \item $\lceOp{S}{S'}$: compute the length of the longest common prefix of $S$ and $S'$;
    \item $\lcbOp{S}{S'}$: compute the length of the longest common suffix of $S$ and $S'$;
    \item $\accOpName(S,i)$: retrieve the character $S\position{i}$;
    \item $\lenOpName(S)$: retrieve the length $|S|$;
    \item $\ipmOp{S}{S'}$: assuming $|S'|\leq 2|S|$, compute $\Occ(S,S')$, represented as an arithmetic progression.
\end{itemize}
We call \lceOpName and \lcbOpName operations \emph{LCE queries}.
In the \emph{standard setting}, where the strings of $\mathcal{X}$ are given explicitly, every \PILLAR operation takes $\Oh(1)$ time after $\Oh(n)$-time preprocessing, where $n$ is the total length of the strings in $\mathcal{X}$~\cite[Section 7.1]{CKW20}; in the \emph{dynamic setting}, where these strings are subject to edits, every \PILLAR operation takes polylogarithmic time after $\Ohtilde(n)$-time preprocessing~\cite[Section 8]{KK22},~\cite[Section 7.2]{CKW22}.
Hence, a bound of time $X$ plus $Y$ \PILLAR operations yields $\Oh(X+Y)$ time in the standard setting and $\Ohtilde(X+Y)$ time in the dynamic setting.
Unless stated otherwise, we work in the standard setting (in the word-RAM model, with integer alphabets), where $\mathcal{X}$ consists of $P$, $T$, and the strings $\bar{P}$ and $\bar{T}$ over the block alphabet in \cref{thm:whpm}; only the strings maintained by \cref{thm:dynamic_ed} and \cref{lem:prefixdyned} are subject to edits.
These strings are initialized as fragments of $P$, $T$, $P^R$, and $T^R$: we keep these four strings in a persistent collection of dynamic strings~\cite[Section 7.2]{CKW22},~\cite[Section 8]{KK22}, in which an edit creates a new string while keeping the old one, and from which a fragment is split off as a new string in polylogarithmic time; this persistence is also used by the algorithms of~\cite{GK25} behind \cref{thm:dynamic_ed}, which operate on earlier versions of the maintained strings.

We use the following static and dynamic algorithms for bounded weighted edit distance of Gorbachev and Kociumaka~\cite{GK25}.\footnote{Theorem, lemma, and section numbers of~\cite{GK25} refer to its full version, arXiv:2404.06401v3.}

\begin{fact}[{Threshold version of \cite[Theorem 7.6]{GK25}}]\label{fct:static_ed}
    There is a deterministic algorithm that, given oracle access to a normalized weight function $w : \Esigma^2 \to \fragmentcc{0}{W}$, strings $X,Y \in \Sigma^*$ with $|X|+|Y|\leq n$, and a positive threshold $k$, computes $\wed_{\leq k}(X,Y)$ in $\Oh(W\cdot d^2\log^2 n)$ time plus $\Oh(d^2\log(W+1))$ \PILLAR operations, where $d \coloneqq \max\{1, \min\{\wed(X,Y), k\}\}$.
    Whenever $\wed(X,Y) \leq k$, the algorithm also returns the breakpoint representation of a $w$-optimal alignment of $X$ onto $Y$.\footnote{\cite[Theorem 7.6]{GK25} computes $\wed(X,Y)$ and a $w$-optimal alignment within these bounds for $d\coloneqq \max\{1,\wed(X,Y)\}$, without a threshold. As in the proof of \cite[Corollary 8.12]{GK25}, we obtain the threshold version by terminating the algorithm, and returning $\infty$, as soon as it exceeds the time or the number of \PILLAR operations that the bounds allow for $\wed(X,Y)=k$.}
\end{fact}

\begin{theorem}[{\cite[Lemma 8.9 and Corollary 8.12]{GK25}}]\label{thm:dynamic_ed}
    There is a deterministic dynamic algorithm that, given an integer $n\geq 2$, a positive threshold $k$, oracle access to a normalized weight function $w : \Esigma^2 \to \fragmentcc{0}{W}$, and strings $X,Y\in\Sigma^*$ with $|X|+|Y|\leq n$ throughout its lifetime, maintains $\wed_{\leq k}(X,Y)$ and, whenever $\wed(X,Y)\leq k$, the breakpoint representation of a $w$-optimal alignment of $X$ onto $Y$, subject to edits in $X$ and $Y$.
    The initialization takes $\Oh(W\cdot d^2\log^2 (n+W))$ time plus $\Oh(d^2\log(W+1))$ \PILLAR operations, and each update takes $\Oh(W^2\cdot d\log^2 (n+W))$ time plus $\Oh(W\cdot d\log(W+1))$ \PILLAR operations, where $d\coloneqq\max\{1,\min\{\wed(X,Y),k\}\}$ after the operation.\footnote{\cite[Lemma 8.9]{GK25} maintains a $w$-optimal alignment in the \PILLAR model without a threshold, within these bounds for $d\coloneqq\max\{1,\wed(X,Y)\}$; it assumes $W\leq n$, which we guarantee by replacing $n$ with $\max\{n,W\}$. The threshold version \cite[Corollary 8.12]{GK25} is stated for explicitly given strings. Its proof caps $w$ at $k+1$ and uses, as black boxes, the dynamic algorithm of \cite[Theorem 8.11]{GK25}, a time-bounded version of \cite[Theorem 7.6]{GK25} with threshold $10k$, and a dynamic implementation of the \PILLAR model. In the \PILLAR model, the first two are replaced by \cite[Lemma 8.9]{GK25} and \cref{fct:static_ed}, respectively, and the third one is not needed; the remaining argument, which, like the proof of \cite[Lemma 8.9]{GK25}, distributes the cost of these subroutines over $\floor{2k/W}$ subsequent updates (for the capped value of $W$), applies analogously to both the running time and the number of \PILLAR operations.} \lipicsEnd
\end{theorem}


\section{A Marker Lemma for Weighted Hamming Distance}

The purpose of this section is to establish \cref{thm:wmarkerlemma}.
Before we do so, we present two lemmas that we will combine in a careful way to derive the result. The first is the following pairwise-window variant of the mismatch-container lemma of Jin and Kociumaka \cite{JinKociumaka25}.

\begin{lemma}[Unweighted mismatch container {\cite[Corollary~4.6]{JinKociumaka25}}]
\label{lem:unweighted-container}
Let \(S \in \Sigma^{N}\), let \(\ell \in \fragment{1}{N}\), and let $K \in \mathbb{Z}_{>0}$.
There exists a set \(C\subseteq\fragmentco{0}{N}\) with $|C|=\Oh(N/\ell \cdot K\log^3(2N))$
such that, for any \(a,b\in\fragment{0}{N-\ell}\) satisfying
\(\hd(S\fragmentco{a}{a+\ell},S\fragmentco{b}{b+\ell})\le K\), every mismatch
offset \(j\in\Mis(S\fragmentco{a}{a+\ell},S\fragmentco{b}{b+\ell})\) fulfills \(a+j\in C\) or \(b+j\in C\). \lipicsEnd
\end{lemma}

The second ingredient is the following standard random metric partition guarantee, which is implicit in the CKR and FRT metric decomposition frameworks \cite{CKR05,FRT04}. We provide its proof in \cref{sec:appendix}.

\begin{restatable*}{lemma}{metricpartition}\label{lem:metric-partition}
    Let \((X,d)\) be a finite metric space with \(|X|=N\ge2\), and let \(\Delta>0\).
    Additionally, for a partition $\cP$ of $X$, let $\cP(x)$ be the cluster containing $x \in X$.
    Then there is a distribution over partitions \(\cP\) of \(X\) such that:
    \begin{enumerate}
      \item each cluster \(C\in\cP\) satisfies \(\diam(C)\le\Delta\); and
      \item for all \(x,y\in X\),
      $\Pr_{\cP}[\cP(x)\ne\cP(y)] \le 8\log(2N)\cdot d(x,y) / \Delta$. \qedhere
    \end{enumerate}
\end{restatable*}

With these tools, we can now prove \cref{thm:wmarkerlemma}.

\begin{theorem}[Weighted Marker Lemma] \label{thm:wmarkerlemma}
    Let $\bar{\Sigma}$ be an alphabet, let $P \in \bar{\Sigma}^m$ and $T \in \bar{\Sigma}^n$ with $1 \leq m \leq n \leq 2m$, let $\hdw$ be a metric on $\bar{\Sigma}$, and let $k>0$ and $0<\tau\leq k$ be thresholds.
    There exists a set $M \subseteq \fragmentco{0}{n}$ of size $|M|=\Oh(k/\tau \cdot \log^5(2n))$ such that, for every $t \in \OccH_{k,\hdw}(P,T)$ and every $p \in \fragmentco{0}{m}$, we have
    \[
        \hdw(P\position{p},T\position{t+p}) > \tau
        \quad \Longrightarrow \quad
        p \in M \ \text{or} \ t+p \in M.
    \]
\end{theorem}

\begin{proof}
    Let $X$ be the set of characters occurring in $P$ or $T$, and write $N \coloneqq |X| \leq m+n \leq 2n$.
    If $N=1$, then $M=\emptyset$ suffices. Otherwise, independently sample $r \coloneqq \ceil{\log_2(2n)}$ partitions $\cP_1,\ldots,\cP_r$ of $(X,\hdw)$ using \cref{lem:metric-partition} with $\Delta=\tau$.
    For each $s \in \fragment{1}{r}$, replace every character by the identifier of its cluster in $\cP_s$, obtaining strings $P_s,T_s$.

    Fix $t \in \OccH_{k,\hdw}(P,T)$. By \cref{lem:metric-partition} and linearity of expectation,
    \[
        \E\bigl[\hd(P_s,T_s\fragmentco{t}{t+m})\bigr]
        \leq \textstyle \sum_{p \in \fragmentco{0}{m}} \frac{8\log(2N)}{\tau}\,\hdw(P\position{p},T\position{t+p})
        \leq \frac{8k\log(2N)}{\tau}.
    \]
    Set $K \coloneqq \ceil{16k\log(2N)/\tau}$ and call $\cP_s$ \emph{good for $t$} if $\hd(P_s,T_s\fragmentco{t}{t+m}) \leq K$.
    By Markov's inequality, each partition is good for $t$ with probability at least $1/2$.
    Independence and a union bound over at most $n-m+1\leq n$ occurrences show that the probability that some occurrence has no good partition is at most $n2^{-r}\leq 1/2$.
    Fix a family in which every occurrence has a good partition.

    For each $s \in \fragment{1}{r}$, apply \cref{lem:unweighted-container} to $S_s \coloneqq P_sT_s$ with window length $m$ and threshold $K$, obtaining a set $C_s$.
    Define
    \(
        M_s \coloneqq (C_s \cap \fragmentco{0}{m})
        \cup \{z-m \mid z \in C_s \cap \fragmentco{m}{m+n}\}
    \)
    and $M \coloneqq \bigcup_{s=1}^r M_s$.
    Since $m+n \leq 3m$, $N \leq 2n$, and $k/\tau \geq 1$, we have
    $|M_s| \leq |C_s| = \Oh(K\log^3(2n)) = \Oh(k/\tau \cdot \log^4(2n))$,
    and hence $M \subseteq \fragmentco{0}{n}$ has size $\Oh(k/\tau \cdot \log^5(2n))$.

    Finally, fix $t \in \OccH_{k,\hdw}(P,T)$ and $p \in \fragmentco{0}{m}$ with $\hdw(P\position{p},T\position{t+p})>\tau$, and choose a partition $\cP_s$ that is good for $t$.
    Its clusters have diameter at most $\tau$, so $p \in \Mis(P_s,T_s\fragmentco{t}{t+m})$.
    Applying \cref{lem:unweighted-container} to the windows of $S_s$ starting at $0$ and $m+t$ gives $p \in C_s$ or $m+t+p \in C_s$.
    Thus, $p \in M_s$ or $t+p \in M_s$, proving the claim.
\end{proof}

When applying \cref{thm:wmarkerlemma}, we will use the following corollary of it.

\begin{corollary}\label{cor:vertex_cover}
    Let $\bar{\Sigma}$ be an alphabet, let $P \in \bar{\Sigma}^m$ and $T \in \bar{\Sigma}^n$ with $1 \leq m \leq n \leq 2m$, let $\hdw$ be a metric on $\bar{\Sigma}$, and let $k>0$ and $0<\tau\leq k$ be thresholds.
    Construct the graph $\bH=(\bar{\Sigma},E)$, where
    \[
        E \coloneqq \bigl\{\{P\position{p},T\position{t+p}\} \mid
        t \in \OccH_{k,\hdw}(P,T),\ p \in \fragmentco{0}{m},\ \hdw(P\position{p},T\position{t+p})>\tau\bigr\}.
    \]
    Then, $\bH$ has a vertex cover of size $\Oh(k/\tau \cdot \log^5(2n))$.
\end{corollary}
\begin{proof}
    Take $M$ from \cref{thm:wmarkerlemma} and set
    $C \coloneqq \{P\position{p} \mid p \in M \cap \fragmentco{0}{m}\}
        \cup \{T\position{t} \mid t \in M\}$.
    Every edge is witnessed by positions $t,p$ with $p \in M$ or $t+p \in M$, so $C$ contains at least one of its endpoints.
    Thus, $C$ is a vertex cover of size $|C| \leq 2|M| = \Oh(k/\tau \cdot \log^5(2n))$.
\end{proof}


\section{Main Proof}

In this section, we prove \cref{thm:pmwe}. We first state three ingredients, proving the first one here and the other two in \cref{sec:blockmatch,sec:prefixdyned}, and then combine them.

\subsubsection*{Ingredient One: A Block Decomposition of the Pattern and the Text}

\Cref{lem:cut} partitions $P$ and $T$ into blocks such that, with good probability, a fixed approximate occurrence aligns the internal block boundaries of $P$ with consecutive block boundaries of $T$, so that its cost is a sum of weighted edit distances between blocks; see \cref{eq:cut}.
Its algorithm (\cref{alg:cut}) splits $P$ and $T$ at the exact occurrences of a substring $S$ sampled uniformly among the distinct length-$\ell^*$ substrings of $P$, where $\ell^*$ attains $\delta(P)$, keeping in $T$ only the occurrences around the positions $qn/4$ for $q\in\{1,2,3\}$.

\begin{algorithm}[!t]
    \KwInput{Strings $P \in \Sigma^m$ and $T \in \Sigma^n$ with $1 \leq n \leq 2m$.}
    \KwOutput{Indices $0=p_0<\cdots<p_{\bar{m}}=m$ and $0=t_0<\cdots<t_{\bar{n}}=n$.}

    \lIf{$n<m/2$}{\textbf{return} $p_0=0,\ p_1=m$ and $t_0=0,\ t_1=n$}
    Choose $\ell^* \in \argmax_{\ell \in \fragment{1}{m}} d_\ell(P)/\ell$\;
    Sample $S$ uniformly among the distinct length-$\ell^*$ substrings of $P$\;
    Compute $\Occ(S,P)$ and $\Occ(S,T)$\;
    Let $0=p_0<\cdots<p_{\bar{m}}=m$ and $0=c_0<\cdots<c_{n'}=n$ be the sorted elements of $\Occ(S,P)\cup\{0,m\}$ and $\Occ(S,T)\cup\{0,n\}$, respectively\;
    For $q\in\{1,2,3\}$, let $z_q\in\fragmentco{0}{n'}$ satisfy $c_{z_q}\leq qn/4<c_{z_q+1}$\;
    Let $0=t_0<\cdots<t_{\bar{n}}=n$ be the elements $c_j$ with $j\in\{0,n'\}\cup\big(\fragment{0}{n'}\cap\bigcup_{q=1}^{3}\fragment{z_q-\bar{m}+1}{z_q+\bar{m}}\big)$\;
    \textbf{return} $p_0,\ldots,p_{\bar{m}}$ and $t_0,\ldots,t_{\bar{n}}$\;
    \caption{An algorithm partitioning a pattern $P$ and a text $T$ into blocks.}
    \label{alg:cut}
\end{algorithm}

\begin{lemma}\label{lem:cut}
    There is a randomized $\Oh(n)$-time algorithm that, given $P \in \Sigma^m$ and $T \in \Sigma^n$ with $1 \leq n \leq 2m$, constructs $0=p_0<\cdots<p_{\bar{m}}=m$ and $0=t_0<\cdots<t_{\bar{n}}=n$ with $\bar{n}\leq 6\bar{m}+1$ such that the following holds for every normalized weight function $w$, fixed fragment $T\fragmentco{t}{t'}$, and $d \coloneqq \wed(P,T\fragmentco{t}{t'})$:
    with probability at least $1-2(d+2)/\delta(P)$, we have $\bar{m}\geq 2$ and there exists $\hx\in\fragment{0}{\bar{n}-\bar{m}}$ with $t_{\hx}\leq t<t_{\hx+1}$ and $t_{\hx+\bar{m}-1}<t'\leq t_{\hx+\bar{m}}$ such that
    \begin{align}
        d ={}& \wed(P\fragmentco{p_0}{p_1},T\fragmentco{t}{t_{\hx+1}})
        + \sum_{i=1}^{\bar{m}-2} \wed(P\fragmentco{p_i}{p_{i+1}},T\fragmentco{t_{\hx+i}}{t_{\hx+i+1}}) \notag\\
        &+ \wed(P\fragmentco{p_{\bar{m}-1}}{p_{\bar{m}}},T\fragmentco{t_{\hx+\bar{m}-1}}{t'}).
        \label{eq:cut}
    \end{align}
\end{lemma}
\begin{proof}
    We use \cref{alg:cut}.
    When defining $t_0,\ldots,t_{\bar{n}}$, it selects at most $2+3\cdot 2\bar{m}$ indices $j$, so $\bar{n}\leq 6\bar{m}+1$; this also holds if it returns early, with $\bar{m}=\bar{n}=1$.
    Since $\delta(P)\leq m$, the claimed probability is negative if $d\geq m/2$, so we assume $d<m/2$.
    Then, $t'-t\geq m-d>m/2\geq n/4$ (as an alignment of cost $d$ makes at most $d$ deletions); in particular, $n>m/2$, so the algorithm does not return early.
    Fix a $w$-optimal alignment $\mA$ of $P$ onto $T\fragmentco{t}{t'}$ before sampling $S$, and let $\mB$ be its breakpoint representation, so $|\mB|\leq 2+\ed_{\mA}(P,T\fragmentco{t}{t'})\leq 2+\wed_{\mA}(P,T\fragmentco{t}{t'})=d+2$.
    Let $E$ be the event that, for every $(x,y)\in\mB$, we have $\fragmentoc{x-\ell^*}{x}\cap\Occ(S,P)=\emptyset$ and $\fragmentoc{y-\ell^*}{y}\cap\Occ(S,T)=\emptyset$.

    \begin{claim}\label{clm:cut:1}
        We have $\Pr[E]\geq 1-2(d+2)/\delta(P)$.
    \end{claim}
    \begin{claimproof}
        Fix $(x,y)\in\mB$. At most $\ell^*$ distinct length-$\ell^*$ substrings of $P$ start in $\fragmentoc{x-\ell^*}{x}$.
        By the uniform choice of $S$, we have $\Pr[\fragmentoc{x-\ell^*}{x}\cap\Occ(S,P)\neq\emptyset]\leq\ell^*/d_{\ell^*}(P)=1/\delta(P)$.
        Similarly, $\Pr[\fragmentoc{y-\ell^*}{y}\cap\Occ(S,T)\neq\emptyset]\leq 1/\delta(P)$.
        A union bound over $(x,y)\in\mB$ gives $\Pr[\neg E]\leq 2|\mB|/\delta(P)\leq 2(d+2)/\delta(P)$.
    \end{claimproof}

    Assume henceforth that $E$ holds.
    \begin{claim}
        For every $(x,y)\in\mA$, we have $x\in\Occ(S,P)$ if and only if $y\in\Occ(S,T)$.
    \end{claim}
    \begin{claimproof}
        If $(x,y)\in\mB$, then $E$ implies $x\notin\Occ(S,P)$ and $y\notin\Occ(S,T)$.
        For $(x,y)\in\mA\setminus\mB$, let $(x',y')$ be the next breakpoint along $\mA$, which exists because $(m,t')\in\mB$.
        All steps of $\mA$ from $(x,y)$ to $(x',y')$ are matches, so $x'-x=y'-y$ and $P\fragmentco{x}{x'}=T\fragmentco{y}{y'}$.
        If $x\in\Occ(S,P)$, then $E$ gives $x\notin\fragmentoc{x'-\ell^*}{x'}$, hence $x+\ell^*\leq x'$ and $S=P\fragmentco{x}{x+\ell^*}=T\fragmentco{y}{y+\ell^*}$.
        Thus, $y\in\Occ(S,T)$. The converse follows by interchanging $(P,x,x')$ and $(T,y,y')$.
    \end{claimproof}

    For every $(x,y)\in\mB$, we have $x\notin\Occ(S,P)$ and $y\notin\Occ(S,T)$ by $E$.
    Thus, $\mA$ matches every $P\position{x}$ with $x\in\Occ(S,P)$ and every $T\position{y}$ with $y\in\Occ(S,T)\cap\fragmentco{t}{t'}$.
    The preceding claim and the monotonicity of $\mA$ give an order-preserving bijection between $\Occ(S,P)$ and $\Occ(S,T)\cap\fragmentco{t}{t'}$.
    Since $(0,t)\in\mB$, we also have $0\notin\Occ(S,P)$ and $t\notin\Occ(S,T)$.
    Consequently, $|\Occ(S,P)|=|\Occ(S,T)\cap\fragmentco{t}{t'}|=\bar{m}-1\geq 1$.

    Moreover, as $t\notin\Occ(S,T)$ and $0\leq t<t'\leq n$, the values $c_j\in\fragmentoo{t}{t'}$ are exactly the elements of $\Occ(S,T)\cap\fragmentco{t}{t'}$.
    Hence, the index $x$ with $c_x\leq t<c_{x+1}$ satisfies $c_{x+\bar{m}-1}<t'\leq c_{x+\bar{m}}$, and the bijection yields $(p_i,c_{x+i})\in\mA$ for $i\in\fragment{1}{\bar{m}-1}$.
    As $t'-t>n/4$, there is $q\in\{1,2,3\}$ with $t\leq qn/4<t'$, so $c_x\leq qn/4<c_{x+\bar{m}}$ yields $x\leq z_q<x+\bar{m}$, that is, $\fragment{x}{x+\bar{m}}\subseteq\fragment{z_q-\bar{m}+1}{z_q+\bar{m}}$.
    Thus, $c_x,\ldots,c_{x+\bar{m}}$ all appear among $t_0,\ldots,t_{\bar{n}}$, so there is $\hx\in\fragment{0}{\bar{n}-\bar{m}}$ with $t_{\hx+i}=c_{x+i}$ for $i\in\fragment{0}{\bar{m}}$; in particular, $t_{\hx}\leq t<t_{\hx+1}$ and $t_{\hx+\bar{m}-1}<t'\leq t_{\hx+\bar{m}}$.
    Splitting $\mA$ at $(p_i,t_{\hx+i})$ for $i\in\fragment{1}{\bar{m}-1}$ and applying \cref{fct:split-alignment} gives \cref{eq:cut}.

    \subparagraph{Runtime.}
    The early return takes constant time; otherwise, $m\leq 2n$.
    We compute $\ell^*$ and sample $S$ in $\Oh(m)$ time using the suffix array of $P$ and its LCP array\footnote{The \emph{suffix array} of $P$ lists the suffixes of $P$ in lexicographic order, and the \emph{LCP array} stores, for every two suffixes that are adjacent in this order, the length of their longest common prefix. For a string of length $m$ over a polynomially bounded integer alphabet, both arrays can be constructed in $\Oh(m)$ time~\cite{KS03,KLAAP01}.}: $d_\ell(P)$ equals $m-\ell+1$ minus the number of LCP values that are at least $\ell$, so all values $d_\ell(P)$ follow from prefix sums, and the distinct length-$\ell^*$ substrings correspond to the maximal runs of suffixes of length at least $\ell^*$ whose consecutive LCP values are at least $\ell^*$, one of which we pick uniformly at random.
    The KMP algorithm~\cite{KMP77} computes $\Occ(S,P)$ and $\Occ(S,T)$ in $\Oh(n+m)$ time, and a scan over $c_0,\ldots,c_{n'}$ yields $z_1,z_2,z_3$ and $t_0,\ldots,t_{\bar{n}}$ in $\Oh(n)$ time.
    Overall, the algorithm takes $\Oh(n+m)=\Oh(n)$ time.
\end{proof}

\subsubsection*{Ingredient Two: Weighted Hamming Distance between Block-Divided Pattern and Text}

Suppose for a moment that we ignore the first and the last term of \cref{eq:cut}.
What remains is a sum of weighted edit distances between consecutive blocks of $P$ and consecutive blocks of $T$.
Hence, if we view the blocks as the characters of two strings $\bar{P}$ and $\bar{T}$, and if we weight every pair of blocks by their weighted edit distance, we are left with a pattern matching problem under the \emph{weighted Hamming distance}; our second ingredient, \cref{thm:whpm}, solves this problem. The following definition formalizes, first, how \cref{thm:whpm} reports the occurrences of this pattern matching problem under the weighted Hamming distance, in a form that we call a compact representation. Together with the occurrences, we also obtain two objects, which we define as the \emph{prefix traversal tree} and the \emph{suffix traversal tree} and which we need for the first and the last term of \cref{eq:cut}.

\begin{definition}
    Let $\bar{P} \in \bar{\Sigma}^{\bar{m}}, \bar{T} \in \bar{\Sigma}^{\bar{n}}$, $k \in \mathbb{Z}_{> 0}$, and $\hdw : \bar{\Sigma} \times \bar{\Sigma} \rightarrow \mathbb{Z}_{\geq 0}$.
    Then, we say that:
    \begin{itemize}
        \item a \emph{compact representation of $O^* \coloneqq \OccH_{k,\hdw}(\bar{P}, \bar{T})$ with respect to $\hdw$} is a set of pairwise disjoint arithmetic progressions with a common difference $q$ whose union is $O^*$ and such that every progression $x, x + q, \ldots, x + rq$ with $r \geq 1$ satisfies $\{x, x+rq\} \cap \{\min O^*, \max O^*\} = \emptyset$ and, for all $i \in \fragment{0}{r}$,
        \begin{gather*}
            \hd^{\hdw}(\bar{P}, \bar{T}\fragmentco{x+iq}{x+iq+\bar{m}}) = \hd^{\hdw}(\bar{P}, \bar{T}\fragmentco{x}{x+\bar{m}}), \\
            \bar{T}\position{x+iq-1} = \bar{T}\position{x-1}, \quad\text{and}\quad
            \bar{T}\position{x+iq+\bar{m}} = \bar{T}\position{x+\bar{m}}.
        \end{gather*}
        The \emph{size} of this representation is the number of progressions.
        \item a tree $\bT = (V,E)$ with oriented edges is a \emph{prefix traversal tree} if
        \[
            \{\bar{T}\position{t-1} \mid t \in O^* \setminus \{\min O^*\}\} \subseteq V \subseteq \bar{\Sigma} \quad \text{and} \quad E \subseteq \{(\bar{P}\position{i}, \bar{T}\position{j}) \mid i \in \fragmentco{0}{\bar{m}}, j \in \fragmentco{0}{\bar{n}}\}.
        \]
        If the former condition is instead replaced by $\{\bar{T}\position{t+\bar{m}} \mid t \in O^* \setminus \{\max O^*\}\} \subseteq V \subseteq \bar{\Sigma}$, then $\bT$ is a \emph{suffix traversal tree}. The \emph{weight} of an edge $(\sigma, \sigma') \in E$ is $\hdw(\sigma, \sigma')$ and the \emph{total weight} of $\bT$ is the sum of the weights of its edges. \qedhere
    \end{itemize}
\end{definition}

\begin{restatable*}{theorem}{whpm}
    \label{thm:whpm}
    Let $P \in \Sigma^{m}$, $T \in \Sigma^{n}$, $k \in \mathbb{Z}_{>0}$, let $w : \Esigma^2 \to \fragmentcc{0}{W}$ be a normalized weight function with $W \leq k+1$, and let $p_0 = 0 < p_1 < \ldots < p_{\bar{m}-1} < p_{\bar{m}} = m$ and $t_0 = 0 < t_1 < \ldots < t_{\bar{n}-1} < t_{\bar{n}} = n$ be such that $\bar{m}\geq 1$ and $1\leq\bar{n}\leq 3/2\cdot\bar{m}$. Moreover, let $\bar{P} \in \bar{\Sigma}^{\bar{m}}$ and $\bar{T} \in \bar{\Sigma}^{\bar{n}}$ be such that each $\sigma \in \bar{\Sigma}$ represents a string $X_\sigma$, distinct symbols represent distinct strings, $X_{\bar{P}\position{i}} = P\fragmentco{p_i}{p_{i+1}}$, and $X_{\bar{T}\position{j}} = T\fragmentco{t_j}{t_{j+1}}$, and let $\hdw(\sigma,\sigma') \coloneqq \wed(X_\sigma, X_{\sigma'})$ for $\sigma,\sigma' \in \bar{\Sigma}$.

    Then, there is an algorithm that, given $P$, $T$, $k$, the two partitions, and oracle access to $w$, computes:
    \begin{enumerate}[(a)]
        \item a compact representation of $\OccH_{k,\hdw}(\bar{P}, \bar{T})$ with respect to $\hdw$ of size $\Oh(k^2)$, together with, for every progression with first element $x$, the value $\hd^{\hdw}(\bar{P}, \bar{T}\fragmentco{x}{x+\bar{m}})$ shared by all its elements;
        \label{it:whpm:a}
        \item a prefix and a suffix traversal tree $\bT_{\mathsf{pre}}, \bT_{\mathsf{suf}}$, each of total weight $\Ohtilde(k)$, with every vertex specified by a position of $\bar{P}$ or $\bar{T}$ where it occurs.
            Together with each edge $(\bar{P}\position{i}, \bar{T}\position{j})$ in each of the two trees, the breakpoint representation of a $w$-optimal alignment of $P\fragmentco{p_i}{p_{i+1}}$ onto $T\fragmentco{t_j}{t_{j+1}}$ is also returned.
        \label{it:whpm:b}
    \end{enumerate}
    The algorithm takes $\Ohtilde(m+n+W^3k^2)$ time and is deterministic.
\end{restatable*}

\subsubsection*{Ingredient Three: Dynamic Edit Distance between Prefixes}

The first and the last term of \cref{eq:cut} are handled using the following extension of the dynamic edit distance algorithm of Gorbachev and Kociumaka~\cite{GK25}, proved in \cref{sec:prefixdyned}. We state it in the \PILLAR model, as the strings it maintains are subject to edits.

\begin{restatable*}{lemma}{prefixdyned}
    \label{lem:prefixdyned}
    Let $X,Y \in \Sigma^{*}$, let $k \in \mathbb{Z}_{>0}$, let $w : \Esigma^2 \to \fragmentcc{0}{W}$ be a normalized weight function, and let $n \geq 2$ be an integer such that $|X|+|Y| \leq n$ holds throughout.
    Then, there is a dynamic algorithm that, given oracle access to $w$ and access to $X,Y$, supports updates on $X$ and $Y$, and supports the following queries: output the set
    \[
        \mathrm{Pref}_k(X,Y) \coloneqq \{(x, d) \mid d = \wed(X\fragmentco{x}{|X|}, Y) \leq k\}.
    \]
    The algorithm can be initialized in time $\Oh(W^3 k^2 \log^2 (n+W))$ plus $\Oh(W^2 k^2 \log (W+1))$ \PILLAR operations, and supports updates in amortized time $\Oh(W^3 k \log^2 (n+W))$ plus $\Oh(W^2 k \log(W+1))$ amortized \PILLAR operations, and queries in time $\Oh(k)$.
\end{restatable*}
\subsubsection*{Putting All Ingredients Together}

We now combine the three ingredients to prove our main result, which we restate here for convenience.

\pmwe
\begin{proof}
    Without loss of generality, we assume $W\leq k+1$; otherwise, we replace $w$ by $\min(w,k+1)$ and $W$ by $k+1$.
    This preserves normalization and does not affect $\OccE_{k,w}(P,T)$, because an alignment of cost at most $k$ under either weight function contains no edit of cost above $k$.

    Given partitions $0=p_0<\cdots<p_{\bar{m}}=m$ with $\bar{m}\geq 2$ and $0=t_0<\cdots<t_{\bar{n}}=n$, let $P_i\coloneqq P\fragmentco{p_i}{p_{i+1}}$, $T_j\coloneqq T\fragmentco{t_j}{t_{j+1}}$, and $r\coloneqq\bar{m}-2$.
    For a string $X$, let $L(X)$ be the list of pairs $(\lambda,d')$ with $\lambda\in\fragment{1}{|X|}$ and $d'=\wed(P_0,X\fragmentco{|X|-\lambda}{|X|})\leq k$, sorted by $d'$, and let $\rho(X)\coloneqq\min_{u\in\fragment{0}{|X|}}\wed(P_{\bar{m}-1},X\fragmentco{0}{u})$.
    Clearly, $L(X)$ and $\min\{\rho(X),k+1\}$ are obtained in $\Oh(k)$ time from $\mathrm{Pref}_k(X,P_0)$ and $\mathrm{Pref}_k(X^R,P_{\bar{m}-1}^R)$, respectively (recall that $\wed$ is invariant under reversal), which are of size at most $2k+1$ (we sort by bucket sort, as the values $d'\in\fragment{0}{k}$ are integers); here and below, we apply \cref{lem:prefixdyned} with the normalized weight function $(a,b)\mapsto w(b,a)$ in place of $w$, which swaps the two arguments of $\wed$.

    For $h\in\fragment{1}{\bar{n}-r-1}$, let $\mathrm{mid}(h)\coloneqq\sum_{i=1}^{r}\wed(P_i,T_{h+i-1})$ and
    \[
        \Occ_h\coloneqq\{t_h-\lambda \mid (\lambda,d')\in L(T_{h-1}),\ d'+\mathrm{mid}(h)+\rho(T_{h+r})\leq k\}.
    \]
    The following claim is a direct consequence of \cref{fct:split-alignment} and \cref{eq:cut}.

    \begin{claim}\label{clm:pmwe:out}
        Every $h\in\fragment{1}{\bar{n}-r-1}$ satisfies $\Occ_h\subseteq\OccE_{k,w}(P,T)$.
        Moreover, if $T\fragmentco{t}{t'}$ with $d\coloneqq\wed(P,T\fragmentco{t}{t'})\leq k$ and $\hx$ satisfy the conclusion of \cref{lem:cut}, then $t\in\Occ_{\hx+1}$. \lipicsClaimEnd
    \end{claim}
    The next claim collects the routine steps that reduce the computation of $\OccE_{k,w}(P,T)$ to the computation of the sets $\Occ_h$ for a pattern and a text that have comparable lengths and are already partitioned into blocks.

    \begin{claim}\label{clm:pmwe:reduction}
        It suffices to solve the following problem in $\Ohtilde(n+W^3k^2)$ time:
        given $P\in\Sigma^m$ and $T\in\Sigma^n$ with $m/2<n<2m$, a threshold $k\in\mathbb{Z}_{>0}$, and partitions $0=p_0<\cdots<p_{\bar{m}}=m$ and $0=t_0<\cdots<t_{\bar{n}}=n$ with $2\leq\bar{m}$ and $\bar{n}\leq 6\bar{m}+1$, output a list consisting of the elements of $\bigcup_{h\in\fragment{1}{\bar{n}-r-1}}\Occ_h$, in which every element appears $\Oh(1)$ times.
    \end{claim}
    \begin{claimproof}
        We compute $\OccE_{k,w}(P,T)$ using an algorithm for the problem above as a subroutine, as follows.
        As $\delta(P)\leq m$, we have $k<m/2$.
        Moreover, we assume $n\geq m-k>m/2$; otherwise, $\OccE_{k,w}(P,T)=\emptyset$ because an alignment of cost at most $k$ makes at most $k$ deletions.
        If $k<6/\theta$, we compute $\OccE_{k,w}(P,T)$ directly using the algorithm of Charalampopoulos, Kociumaka, and Wellnitz~\cite[Main Theorem 1]{CKW25} for pattern matching under weighted edit distance, which works for every normalized weight function and takes $\Oh((n\log m+m\log^2 m)\cdot k)=\Ohtilde(n)$ time, as $k=\Oh(1)$.

        Otherwise, we apply the Standard Trick (\cref{prp:standard}\eqref{prp:standard:b}) with $\alpha\coloneqq\floor{m/2}\geq 1$ and $\beta\coloneqq\alpha+k$, which yields $\OccE_{k,w}(P,T)=\bigcup_{c}(\OccE_{k,w}(P,T^{(c)})+c\alpha)$ for $\Oh(n/m)$ fragments of $T$, which we denote by $T^{(c)}$.
        Each fragment $T^{(c)}$ is of length $|T^{(c)}|\leq m+\beta<2m$, and every position of $T$ lies in $\Oh(1)$ fragments $T^{(c)}$.
        We skip the fragments with $|T^{(c)}|\leq m/2$, which contain no occurrences because $m-k>m/2$.

        For each remaining fragment $T^{(c)}$, we apply \cref{lem:cut} to $P$ and $T^{(c)}$, skip $T^{(c)}$ if $\bar{m}<2$, and solve the problem above for $P$, $T^{(c)}$, and the resulting partitions.
        By \cref{clm:pmwe:out}, the output is a subset of $\OccE_{k,w}(P,T^{(c)})$ that contains any fixed $t\in\OccE_{k,w}(P,T^{(c)})$ whenever the conclusion of \cref{lem:cut} holds for a fixed fragment $T^{(c)}\fragmentco{t}{t'}$ with $d\coloneqq\wed(P,T^{(c)}\fragmentco{t}{t'})\leq k$; as $k\geq 6/\theta$ and $\theta\leq 1$, this happens with probability at least
        \[
            1-\frac{2(d+2)}{\delta(P)} \geq 1-\frac{2(k+2)}{(2+\theta)k} = 1-\frac{1+2/k}{1+\theta/2} \geq 1-\frac{1+\theta/3}{1+\theta/2} = \frac{\theta/6}{1+\theta/2} \geq \frac{\theta}{9}.
        \]
        We repeat this process $\eta\coloneqq\ceil{9(\gamma+1)\theta^{-1}\ln(n+1)}$ times independently, for an arbitrary constant $\gamma>0$, and let $R$ be the set of all positions $t+c\alpha$ such that $t$ is output for $T^{(c)}$ in some repetition; we obtain $R$ by removing duplicates using a bit array.
        Then, $R\subseteq\OccE_{k,w}(P,T)$, and every $t\in\OccE_{k,w}(P,T)$ satisfies $\Pr[t\notin R]\leq(1-\theta/9)^\eta\leq(n+1)^{-\gamma-1}$.
        By the union bound over the at most $n+1$ elements of $\OccE_{k,w}(P,T)$, we conclude that $\Pr[R=\OccE_{k,w}(P,T)]\geq 1-n^{-\gamma}$.
        Over $\eta=\Oh(\log n)$ repetitions and $\Oh(n/m)$ fragments $T^{(c)}$ of total length $\Oh(n)$, the calls to \cref{lem:cut} and to the algorithm for the problem above take $\Ohtilde(n+n/m\cdot W^3k^2)$ time in total.
    \end{claimproof}

    \subparagraph{Algorithm.}
    We solve the problem of \cref{clm:pmwe:reduction}.
    If $\bar{m}\leq 5$, then $\bar{n}\leq 31$, and, for each $h$, we compute $\min\{\mathrm{mid}(h),k+1\}$ with at most three calls to \cref{fct:static_ed} (with threshold $k+1$) as well as $L(T_{h-1})$ and $\min\{\rho(T_{h+r}),k+1\}$ with two instances of \cref{lem:prefixdyned}, and output $\Occ_h$.

    Otherwise, $r\geq 4$.
    Let $\bar{\Sigma}$ contain one symbol $\sigma$ per distinct string $X_\sigma$ among $P_1,\ldots,P_r,T_0,\ldots,T_{\bar{n}-1}$, let $\bar{P}\in\bar{\Sigma}^r$ and $\bar{T}\in\bar{\Sigma}^{\bar{n}}$ satisfy $X_{\bar{P}\position{i}}=P_{i+1}$ and $X_{\bar{T}\position{j}}=T_j$, and let $\hdw(\sigma,\sigma')\coloneqq\wed(X_\sigma,X_{\sigma'})$, so that $\mathrm{mid}(h)=\hd^{\hdw}(\bar{P},\bar{T}\fragmentco{h}{h+r})$.

    To reduce the length of $\bar{T}$, we use the Standard Trick once more: by \cref{prp:standard}\eqref{prp:standard:a} with $\alpha\coloneqq\floor{r/4}$ and $\beta\coloneqq\alpha-1$, we have $\OccH_{k,\hdw}(\bar{P},\bar{T})=\bigcup_c(O^*_c+c\alpha)$ for $O^*_c\coloneqq\OccH_{k,\hdw}(\bar{P},\bar{T}_c)$, where the $\Oh(1)$ fragments $\bar{T}_c\coloneqq\bar{T}\fragmentco{c\alpha}{c\alpha+\bar{n}_c}$ have length $\bar{n}_c\coloneqq\min\{\bar{n}-c\alpha,r+\beta\}\leq 5r/4$ (recall that $\bar{n}\leq 6r+13$).
    Recall that $\bar{T}_c\position{j}=\bar{T}\position{c\alpha+j}$ represents the block $T_{c\alpha+j}$ for $j\in\fragmentco{0}{\bar{n}_c}$, so every $x\in O^*_c$ corresponds to $h\coloneqq c\alpha+x$ with $\hd^{\hdw}(\bar{P},\bar{T}\fragmentco{h}{h+r})\leq k$.
    For each $c$ with $\bar{n}_c\geq r$, we proceed as follows.
    \begin{enumerate}[label=(\roman*), widest=iii, leftmargin=*]
        \item We apply \cref{thm:whpm} with threshold $k$ to $P\fragmentco{p_1}{p_{\bar{m}-1}}$ and $T\fragmentco{t_{c\alpha}}{t_{c\alpha+\bar{n}_c}}$ with the induced partitions, whose block strings are $\bar{P}$ and $\bar{T}_c$. We obtain a compact representation of $O^*_c$ with the common value of each progression, and traversal trees $\bT_{\mathsf{pre}}$ and $\bT_{\mathsf{suf}}$ with the $w$-optimal alignments of their edges. If $O^*_c=\emptyset$, we skip $\bar{T}_c$.
        \label{step:pmwe:whpm}
        \item We compute $L(X_\sigma)$ for all vertices $\sigma$ of $\bT_{\mathsf{pre}}$ with one instance of \cref{lem:prefixdyned}, initialized with $(X_{\sigma_0},P_0)$ for a root $\sigma_0$ (if the tree is non-empty) and updated along an Euler tour of the tree by applying the edits of the edge alignments. Symmetrically, we compute $\min\{\rho(X_\sigma),k+1\}$ for all vertices $\sigma$ of $\bT_{\mathsf{suf}}$, starting from $(X_{\sigma_0}^R,P_{\bar{m}-1}^R)$.
        Two further instances yield $L(T_{h-1})$ for $h\coloneqq c\alpha+\min O^*_c$ and $\min\{\rho(T_{h+r}),k+1\}$ for $h\coloneqq c\alpha+\max O^*_c$ (if these blocks exist).
        \label{step:pmwe:bound}
        \item For each progression $x,x+q,\ldots,x+r'q$ with common value $\mu$ and $h_0\coloneqq c\alpha+x\in\fragment{1}{\bar{n}-r-1}$, let $\sigma\coloneqq\bar{T}\position{h_0-1}$ and $\sigma'\coloneqq\bar{T}\position{h_0+r}$; for each element $h=h_0+iq$, we list $t_h-\lambda$ for all pairs $(\lambda,d')\in L(X_\sigma)$ such that $d'+\mu+\rho(X_{\sigma'})\leq k$. Since $L(X_\sigma)$ is sorted by $d'$, these pairs form a prefix of $L(X_\sigma)$, which we list by scanning $L(X_\sigma)$ until the first pair violating the condition, checked using $\min\{\rho(X_{\sigma'}),k+1\}$.
        \label{step:pmwe:out}
    \end{enumerate}

    \subparagraph{Correctness.}
    It suffices to show that the positions listed for each $h$ form $\Occ_h$ and that every $h\in\fragment{1}{\bar{n}-r-1}$ with $\Occ_h\neq\emptyset$ is processed; this is clear if $\bar{m}\leq 5$.
    Otherwise, consider a progression as in Step~\ref{step:pmwe:out}.
    If $r'\geq 1$, then $x,x+r'q\notin\{\min O^*_c,\max O^*_c\}$, so, by the definition of a compact representation, every element $h$ lies in $\fragment{1}{\bar{n}-r-1}$ and satisfies $\mathrm{mid}(h)=\mu$, $\bar{T}\position{h-1}=\sigma$, and $\bar{T}\position{h+r}=\sigma'$; this holds trivially if $r'=0$.
    Moreover, $\sigma$ is a vertex of $\bT_{\mathsf{pre}}$ unless $x=\min O^*_c$, and $\sigma'$ is a vertex of $\bT_{\mathsf{suf}}$ unless $x=\max O^*_c$, so the required lists and values are available; hence, exactly $\Occ_h$ is listed for $h$.
    Finally, if $\Occ_h\neq\emptyset$, then $\mathrm{mid}(h)\leq k$, so $h-c\alpha\in O^*_c$ for some $c$, and $h$ is an element of a progression with $h_0\in\fragment{1}{\bar{n}-r-1}$.

    \subparagraph{Runtime.}
    The \PILLAR preprocessing (see \cref{sec:preliminaries}) and the construction of $\bar{P}$ and $\bar{T}$ (as in the proof of \cref{thm:whpm}) take $\Ohtilde(n)$ time.
    If $\bar{m}\leq 5$, the algorithm makes $\Oh(1)$ calls to \cref{fct:static_ed} and initializes and queries $\Oh(1)$ instances of \cref{lem:prefixdyned}, which takes $\Ohtilde(W^3k^2)$ time in total.
    Otherwise, for each of the $\Oh(1)$ fragments $\bar{T}_c$, the running time is as follows:
    \begin{itemize}
        \item Step~\ref{step:pmwe:whpm} takes $\Ohtilde(n+W^3k^2)$ time for the call to \cref{thm:whpm}.
        \item Step~\ref{step:pmwe:bound} takes $\Ohtilde(W^3k^2)$ time for $\Oh(1)$ initializations of \cref{lem:prefixdyned} and
        $\Ohtilde(W^3\Lambda k)=\Ohtilde(W^3k^2)$ time for at most $2\Lambda$ updates and $\Lambda+\Oh(1)$ queries to \cref{lem:prefixdyned}, where $\Lambda=\Ohtilde(k)$ is the total weight of the traversal trees (which thus have at most $\Lambda+2$ vertices, and whose edge alignments make at most $\Lambda$ edits in total because every edit costs at least one).
        \item Step~\ref{step:pmwe:out} takes $\Oh(k^2)$ time for the progressions and $\Oh(1)$ time per listed position (a progression with an empty prefix, detected by checking the first pair of $L(X_\sigma)$, is skipped; otherwise, every scan lists at least one position).
    \end{itemize}
    A position $p$ is listed only for the $h$ with $t_{h-1}\leq p<t_h$, which lies in $\Oh(1)$ fragments $\bar{T}_c$ and in at most one progression of each; hence, every position is listed $\Oh(1)$ times, and the total time is $\Ohtilde(n+W^3k^2)$.
\end{proof}

\subsection{Weighted Hamming Distance between Block Strings}
\label{sec:blockmatch}

In this subsection, we prove \cref{thm:whpm}; throughout, we fix a normalized weight function $w : \Esigma^2 \to \fragmentcc{0}{W}$ with $W\leq k+1$ together with the remaining input of \cref{thm:whpm}.
Moreover, we assume that $P$, $T$, $\bar{P}$, and $\bar{T}$ are available and that \PILLAR operations on these strings take $\Oh(1)$ time; this is guaranteed by the preprocessing in the proof of \cref{thm:whpm}.
The only other strings on which we perform \PILLAR operations are those maintained by instances of \cref{thm:dynamic_ed}; they are subject to edits, so \PILLAR operations on them take $\Ohtilde(1)$ time (see \cref{sec:preliminaries}).
We write $P_i\coloneqq P\fragmentco{p_i}{p_{i+1}}$ and $T_j\coloneqq T\fragmentco{t_j}{t_{j+1}}$, so that $\hdw(\bar{P}\position{p},\bar{T}\position{t})=\wed(P_p,T_t)$; note that $\hdw$ is integer-valued and that $\ed(X_\sigma,X_{\sigma'})\leq\hdw(\sigma,\sigma')\leq W\cdot\ed(X_\sigma,X_{\sigma'})$ holds for all $\sigma,\sigma'\in\bar{\Sigma}$; in particular, $\hdw(\sigma,\sigma')\geq 1$ holds for $\sigma\neq\sigma'$.
We seek $O^*=\OccH_{k,\hdw}(\bar{P},\bar{T})$, the set of positions $t\in\fragment{0}{\bar{n}-\bar{m}}$ with
\[
    \hd^{\hdw}(\bar{P}, \bar{T}\fragmentco{t}{t+\bar{m}}) = \textstyle \sum_{p \in \fragmentco{0}{\bar{m}}}  \wed(P_p, T_{t+p}) \leq k.
\]
To this end, we compute supersets $O_{\kappa}$ of $O^*$, obtained by truncating $\hdw$ at increasing thresholds $\kappa$.

\begin{definition}
    For a positive integer $\kappa$, define $O_{\kappa}$ as the set of all positions $t \in \fragment{0}{\bar{n}-\bar{m}}$ such that $\hd^{\hdw_{\kappa}}(\bar{P}, \bar{T}\fragmentco{t}{t+\bar{m}}) \leq k$, where $\hdw_{\kappa}(\sigma,\sigma') \coloneqq \min(\hdw(\sigma, \sigma'), \kappa)$ for every $(\sigma, \sigma') \in \bar{\Sigma} \times \bar{\Sigma}$.
\end{definition}

It is immediate that $O^* \subseteq O_{\kappa'} \subseteq O_{\kappa}$ whenever $1 \leq \kappa \leq \kappa'$.
Since $O_{\kappa}$ can be too large to handle explicitly, our algorithm will instead operate on \emph{succinct representations} of these sets.
This notion and its key property (\cref{lem:cc_gs} below) are adapted from the encoding of $k$-mismatch occurrences by Kociumaka, Nogler, and Wellnitz~\cite[Section~2.1]{KNW24}, \cite[Section~5.2.1]{KNW25}, which simplifies an earlier encoding of Clifford, Kociumaka, and Porat~\cite{CKP19}.
The main differences are that our sets $O_{\kappa}$ are defined in terms of truncated weights and that the vertices of our graphs are characters rather than positions.

\begin{definition}\label{def:succinct}
    Let $O \subseteq \fragment{0}{\bar{n}-\bar{m}}$. We say that a set $S \subseteq O$ is \emph{a succinct representation of $O$} if $|S| = \Oh(\log n)$, $\{\ell, r\} \subseteq S$, and $\gcd(S - \ell) = \gcd(O - \ell)$, where $\ell = \min O$ and $r = \max O$.
\end{definition}

\begin{remark}\label{rem:succinct}
Observe that every set $O \subseteq \fragment{0}{\bar{n}-\bar{m}}$ admits a succinct representation. One can build such an $S$ by starting with $S=\{\ell,r\}$ and then repeatedly inserting elements of $O$ into $S$. While $\gcd(O-\ell) \neq \gcd(S-\ell)$, there exists some $t \in O$ such that $\gcd(S-\ell) \nmid t - \ell$; we add such a $t$ to $S$. This guarantees that $\gcd((S\cup\{t\})-\ell) \leq \gcd(S-\ell)/2$, and therefore $\Oh(\log n)$ additions suffice.

The same construction applies if $O$ is given as the union of arithmetic progressions with a common difference $q$: for each progression $x, x+q, \ldots, x+rq$, it suffices to add the elements $x$ and, if $r \geq 1$, also $x+q$ (each of them only if $\gcd(S-\ell)$ does not divide its difference to $\ell$), because $\gcd(S-\ell)$ then divides both $x - \ell$ and $q$, and thus every $x+iq-\ell$.
If $|O|\leq 1$, we simply set $S\coloneqq O$. Otherwise, given $s$ elements or progressions, we compute $\ell$ and $r$ and then perform a single scan, maintaining $g\coloneqq\gcd(S-\ell)$ and testing each difference modulo $g$; each strict decrease of $g$ to some $g'$ takes $\Oh(1+\log(g/g'))$ steps of the Euclidean algorithm, so the construction takes $\Oh(s+\log n)$ time.
\end{remark}

We also introduce one additional definition, which specifies which domain points of $\hdw$ must be known in order to evaluate $\hd^{\hdw}(\bar{P}, \bar{T}\fragmentco{t}{t+\bar{m}})$ for every $t \in S$, for a given set $S$.

\begin{definition}\label{def:edges}
    For $t \in \fragment{0}{\bar{n}-\bar{m}}$, define $E(t) \subseteq \bar{\Sigma} \times \bar{\Sigma}$ by
    \[
        E(t) \coloneqq \{(\bar{P}\position{p}, \bar{T}\position{t+p}) \mid p \in \fragmentco{0}{\bar{m}}, \hdw(\bar{P}\position{p}, \bar{T}\position{t+p}) > 0\}.
    \]
    Furthermore, for a positive integer $\kappa$, let $E_{< \kappa }(t) \coloneqq \{(\sigma, \sigma') \in E(t) \mid \hdw(\sigma, \sigma') < \kappa\}$, and let $E_{\geq \kappa}(t) = E(t) \setminus E_{<\kappa}(t)$.
    Finally, for $O \subseteq \fragment{0}{\bar{n}-\bar{m}}$, set $E(O) \coloneqq \bigcup_{t \in O} E(t)$ and define $E_{<\kappa}(O)$ and $E_{\geq \kappa}(O)$ analogously.
\end{definition}

Clearly, given a set $S \subseteq \fragment{0}{\bar{n}-\bar{m}}$, one can derive $E(S)$ from $S$ together with $\Mis(\bar{P}, \bar{T}\fragmentco{t}{t+\bar{m}})$ for each $t \in S$.
We see the sets of the form $E(\cdot)$ from \cref{def:edges} as edge sets of graphs whose vertex set is $\bar{\Sigma}$ and where an edge $\{\sigma, \sigma'\}$ is weighted by $\hdw(\sigma, \sigma')$. Since $\hdw$ need not be symmetric, the edges are, formally, ordered pairs $(\sigma,\sigma')\in E(\cdot)$, where $\sigma$ stems from $\bar{P}$ and $\sigma'$ from $\bar{T}$, and all weights are taken in this order (in particular, in the sets $E_{<\kappa}(\cdot)$ and $E_{\geq\kappa}(\cdot)$ and for the keys of dictionaries); the orientation is ignored only by connected components, spanning forests, and vertex covers.

\begin{definition}
    Given a set of edges $E \subseteq \bar{\Sigma} \times \bar{\Sigma}$, we let $\bG[E]$ be the graph with node set $\bar{\Sigma}$ and edge set $E$.
    We call nodes \emph{relevant} that are not the only nodes in their connected components.
\end{definition}

\subparagraph{The three key lemmas.} The proof of \cref{thm:whpm} is obtained almost directly by combining the next three lemmas, which we state here and prove in \cref{subsect:cc_gs}, \cref{subsec:doublelambda}, and \cref{subsec:uptocc}, respectively.
The first key lemma shows that a succinct representation $S$ of $O$ captures the connected components of $\bG[E(O)]$.

\begin{restatable*}{lemma}{ccgs}\label{lem:cc_gs}
    Let $O \subseteq \fragment{0}{\bar{n}-\bar{m}}$ and let $S$ be a succinct representation of $O$. Then, $\bG[E(O)]$ and $\bG[E(S)]$ have the same connected components.

    Moreover, setting $\ell \coloneqq \min O$, $r \coloneqq \max O$, and $g \coloneqq \gcd(O - \ell)$, for each $c \in \fragmentco{0}{g}$, all nodes of $C_c\coloneqq\{\bar{T}\position{t} \mid t \in \fragmentco{\ell}{r+\bar{m}}, t - \ell \equiv_{g} c \} \cup \{ \bar{P}\position{p} \mid p \in \fragmentco{0}{\bar{m}}, p \equiv_{g} c \}$ lie in a single connected component of $\bG[E(S)]$.
\end{restatable*}

The following observations about \cref{lem:cc_gs} will be crucial.

\begin{remark}
    We observe that:
    \begin{enumerate}
        \item The relevant nodes in $\bG[E(O)]$ are exactly those that are in connected components with at least two nodes in $\bG[E(O)]$, or equivalently by \cref{lem:cc_gs}, in $\bG[E(S)]$.

        \item Assuming $O \subseteq O_1$, we observe that $\bG[E(O)]$ contains at most $\Oh(k \cdot \log n)$ relevant nodes. Indeed, each relevant node must be incident to at least one edge of $E(S)$, and because $S \subseteq O \subseteq O_1$, we get $|E(S)| \leq |S| \cdot k = \Oh(k \log n)$, meaning that there are at most twice as many relevant nodes.
        \qedhere
    \end{enumerate}
\end{remark}

The remaining two key lemmas read as follows.

\begin{restatable*}{lemma}{doublelambda}\label{lem:doublelambda}
    Let $\kappa$ be a positive integer.
    Then there is an algorithm which, given as input a succinct representation $S$ of $O_{\kappa}$, the set $\Mis(\bar{P}, \bar{T}\fragmentco{t}{t+\bar{m}})$ for every $t \in S$, and $E_{\geq \kappa}(O_{\kappa})$, computes in $\Ohtilde(W^3k^2)$ time the weight $\hdw_{2\kappa}(\sigma, \sigma')$ for each $\{\sigma, \sigma'\} \in E_{\geq \kappa}(O_{\kappa})$.
\end{restatable*}

\begin{restatable*}{lemma}{uptocc}\label{lem:uptocc}
    There is an algorithm that can be initialized in $\Oh(k^2 \log \log k)$ time and that supports the following query in $\Oh(k^2 + k \log n)$ time:
    \begin{itemize}
        \item it receives as input a positive integer $\kappa$, and, whenever $\kappa > 1$, additionally the value $\hdw_{\kappa}(\sigma, \sigma')$ for each $\{\sigma, \sigma'\} \in E$, for some set $E \supseteq E(O_{\kappa})$, from which we can retrieve the value for a pair in $\Oh(1)$ time, and
        \item it outputs a succinct representation $S_{\kappa}$ of $O_{\kappa}$, the set $\Mis(\bar{P}, \bar{T}\fragmentco{t}{t+\bar{m}})$ for every $t \in S_{\kappa}$, and the sets $E(O_{\kappa})$ and $E_{\geq \kappa}(O_{\kappa})$, where $|E(O_{\kappa})|=\Oh(k^2)$. Upon request, it also returns a compact representation of $O_{\kappa}$ with respect to $\hdw_{\kappa}$ of size $\Oh(k^2)$, together with, for every progression with first element $x$, the value $\hd^{\hdw_{\kappa}}(\bar{P}, \bar{T}\fragmentco{x}{x+\bar{m}})$ shared by all its elements. \qedhere
    \end{itemize}
\end{restatable*}

We next prove \cref{thm:whpm} using only \cref{lem:cc_gs}, \cref{lem:doublelambda}, and \cref{lem:uptocc}.

\whpm

\begin{proof}
    After a preprocessing step, we describe the algorithm for \ref{it:whpm:a}. The algorithm for \ref{it:whpm:b} then follows easily: the succinct representation of $\OccH_{k,\hdw}(\bar{P},\bar{T})$ and the mismatch sets computed in the last round of the algorithm for \ref{it:whpm:a} yield, by \cref{lem:cc_gs}, the two traversal trees.

    \subparagraph*{Preprocessing.}
    In $\Ohtilde(m+n)$ time, we construct $\bar{P}$ and $\bar{T}$ by assigning equal integer identifiers to equal blocks\footnote{For example, sort the blocks, which are fragments of $PT$, by their lengths and then by the ranks of their starting positions in the suffix array of $PT$; equal blocks become consecutive, and consecutive blocks are compared using an LCE query.} and preprocess $P$, $T$, $\bar{P}$, and $\bar{T}$ for \PILLAR operations, both in the standard and in the dynamic setting (see \cref{sec:preliminaries}).

    \subparagraph*{Algorithm for \ref{it:whpm:a}.}
    We initialize \cref{lem:uptocc} and query it with $\kappa=1$.
    Then, in rounds $i=1,\ldots,\ceil{\log(k+1)}$, we set $\kappa\coloneqq 2^i$ and maintain the invariant that, at the start of the round, we know
    \begin{enumerate*}[(1), mode=unboxed]
        \item $\hdw_{\kappa/2}(\sigma,\sigma')$ for every $\{\sigma,\sigma'\}\in E(O_{\kappa/2})$, stored in a dictionary with key set $E(O_{\kappa/2})$; \label{inv:whpm:1}
        \item a succinct representation $S_{\kappa/2}$ of $O_{\kappa/2}$; \label{inv:whpm:2}
        \item $\Mis(\bar{P},\bar{T}\fragmentco{t}{t+\bar{m}})$ for all $t\in S_{\kappa/2}$; and \label{inv:whpm:3}
        \item $E(O_{\kappa/2})$ and $E_{\geq\kappa/2}(O_{\kappa/2})$. \label{inv:whpm:4}
    \end{enumerate*}

    For $i=1$, Invariants~\ref{inv:whpm:2}--\ref{inv:whpm:4} follow from the initial query, and Invariant~\ref{inv:whpm:1} holds as $\hdw_1(\sigma,\sigma')=1$ for $\sigma\neq\sigma'$.

    In round $i$, \cref{lem:doublelambda} with threshold $\kappa/2$ yields $\hdw_{\kappa}$ on $E_{\geq\kappa/2}(O_{\kappa/2})$, whereas $\hdw_{\kappa}=\hdw_{\kappa/2}$ on $E_{<\kappa/2}(O_{\kappa/2})$.
    Thus, we obtain a dictionary storing $\hdw_{\kappa}$ on exactly the keys $E(O_{\kappa/2})\supseteq E(O_{\kappa})$, with which we query \cref{lem:uptocc} for $\kappa$; this yields Invariants~\ref{inv:whpm:2}--\ref{inv:whpm:4}, and restricting the dictionary to the keys $E(O_{\kappa})$ yields Invariant~\ref{inv:whpm:1} for the next round.

    We implement all dictionaries deterministically with $\Oh(1)$-time lookups and $\Oh(s\log s)$ construction time for $s$ keys~\cite{HMP01}; as $|E(O_{\kappa/2})|=\Oh(k^2)$, this takes $\Oh(k^2\log k)$ time per round.
    In the last round, $\kappa>k$, so $O_{\kappa}=O^*$ and $\hd^{\hdw_{\kappa}}=\hd^{\hdw}$ on $O^*$; hence, the compact representation of $O_{\kappa}$ with respect to $\hdw_{\kappa}$ returned by \cref{lem:uptocc}, together with its values, is as required.
    The running time is $\Ohtilde(W^3k^2)$, dominated by $\Oh(\log k)$ calls to \cref{lem:doublelambda}; the initialization of \cref{lem:uptocc} and the $\Oh(\log k)$ queries to it take $\Oh(k^2\log\log k + k^2\log k + k \log^2 n)$ time.

    \subparagraph*{Algorithm for \ref{it:whpm:b}.}
    If $|O^*|\leq 1$, empty trees suffice.
    Otherwise, let $S\coloneqq S_{\kappa}$ be the succinct representation of $O_{\kappa}=O^*$ from the last round, and let $\ell\coloneqq\min S=\min O^*$, $r\coloneqq\max S=\max O^*$, and $g\coloneqq\gcd(S-\ell)=\gcd(O^*-\ell)$.
    We build $\bG[E(S)]$ from the sets $\Mis(\bar{P},\bar{T}\fragmentco{t}{t+\bar{m}})$ for $t\in S$.
    The nodes $\bar{T}\position{t-1}$ for $t\in O^*\setminus\{\ell\}$ belong to the set $C_{g-1}$ of \cref{lem:cc_gs}, as $t-1-\ell\equiv_g g-1$, and the nodes $\bar{T}\position{t+\bar{m}}$ for $t\in O^*\setminus\{r\}$ belong to $C_{\bar{m}\bmod g}$; by \cref{lem:cc_gs}, each of these two sets lies in a single connected component of $\bG[E(S)]$, which we identify via $\bar{T}\position{r-1}$ and $\bar{T}\position{\ell+\bar{m}}$, respectively (a node without incident edges in $E(S)$ forms a one-vertex component).
    We return spanning trees $\bT_{\mathsf{pre}}$ and $\bT_{\mathsf{suf}}$ of these two components, and, for each tree edge $\{\bar{P}\position{p},\bar{T}\position{t+p}\}\in E(t)$ with $t\in S$, the breakpoint representation of a $w$-optimal alignment computed by \cref{fct:static_ed} with threshold $k$, which suffices as $\hdw(\bar{P}\position{p},\bar{T}\position{t+p})\leq\hd^{\hdw}(\bar{P},\bar{T}\fragmentco{t}{t+\bar{m}})\leq k$.
    As the trees consist of edges of $E(S)$, their total weight is at most $\sum_{t\in S}\hd^{\hdw}(\bar{P},\bar{T}\fragmentco{t}{t+\bar{m}})\leq k|S|=\Oh(k\log n)$.
    Since every edge has weight at least one, we have $|E(t)|\leq k$ for $t\in S$, so the trees are built in $\Oh(k\log n)$ time, and the calls to \cref{fct:static_ed} take $\Oh(\sum_{t\in S}\sum_{e\in E(t)}W\hdw(e)^2\log^2 n)=\Oh(Wk^2\log^{3} n)$ time (including $\Oh(k^2 \log n \log(W+1))$ \PILLAR operations on $P$ and $T$), as $\sum_{e\in E(t)}\hdw(e)^2\leq k^2$ holds for each $t\in S$.
    Overall, including the preprocessing, the algorithm takes $\Ohtilde(m+n+W^3k^2)$ time.
\end{proof}

We next prove the three key lemmas.

\subsubsection{Structural Lemma for Succinct Representations: Proof of \cref{lem:cc_gs}}\label{subsect:cc_gs}

Here, we give the proof of the first key lemma, which closely follows the proof of the analogous statement in~\cite[Section~5.2.1]{KNW25}.

\ccgs

\begin{proof}
    If $|O|\leq 1$, then $S=O$ and $g=0$, so there is nothing to prove; hence, we assume $|O|\geq 2$, so that $g\geq 1$.
    First, we prove the first part of the statement by proving both inclusions.
    Clearly, because $E(S) \subseteq E(O)$, each connected component of $\bG[E(S)]$ is a subset of a unique connected component of $\bG[E(O)]$.

    For the converse direction, let us label each connected component of $\bG[E(S)]$ with a unique identifier. For a vertex \(\sigma\), we use \(\$(\sigma)\) to denote the label of the connected component it belongs to.
    Now, consider strings \(P^\$\) of length \(\bar{m}\) and \(T^\$\) of length \(r-\ell+\bar{m}\), where
    \[
        P^\$\position{p} \coloneqq \$(\bar{P}\position{p}) \ \text{for $p \in \fragmentco{0}{\bar{m}}$} \qquad\text{and}\qquad T^\$\position{t} \coloneqq \$(\bar{T}\position{\ell+t}) \ \text{for $t \in \fragmentco{0}{r-\ell+\bar{m}}$}.
    \]
    Observe that for each \(t \in S\) and each \(p \in
    \fragmentco{0}{\bar{m}}\), the vertices $\bar{P}\position{p}$ and $\bar{T}\position{t+p}$ belong to the same
    connected component: when $\{\bar{P}\position{p},\bar{T}\position{t+p}\} \in E(S)$ this holds because there is an edge, and when $\{\bar{P}\position{p},\bar{T}\position{t+p}\} \notin E(S)$, then $\bar{P}\position{p} = \bar{T}\position{t+p}$.
    Thus, \(P^\$\position{p}=T^\$\position{t-\ell+p}\).
    In particular, we obtain that \(\{0, r - \ell\} \subseteq S-\ell \subseteq \Occ(P^\$, T^\$)\), and therefore $g =
    \gcd(S-\ell) = \gcd(O-\ell)$ is an integer multiple of $\gcd(\Occ(P^\$,T^\$))$.
    As $|T^\$|=r-\ell+\bar{m}\leq\bar{n}\leq 3/2\cdot\bar{m}\leq 2\bar{m}+1$ and $\{0,r-\ell\}=\{0,|T^\$|-|P^\$|\}\subseteq\Occ(P^\$,T^\$)$, \cref{fct:periodicity} shows that $\gcd(\Occ(P^\$,T^\$))$ and its multiple \(g\) are periods of \(T^\$\) and hence
    also of \(P^\$ = T^\$\fragmentco{0}{\bar{m}}\).

    Now, take $t \in O$ and $p \in \fragmentco{0}{\bar{m}}$ such that $\{\bar{P}\position{p}, \bar{T}\position{t+p}\}$ is an edge of $\bG[E(O)]$. Note that $g \mathrel{|} t-\ell$ because $g = \gcd(O-\ell)$. From the common period $g$ of $P^\$$ and $T^\$$ follows $P^\$\position{p} = T^\$\position{p} = T^\$\position{t-\ell+p}$, and we derive that every edge in $\bG[E(O)]$ connects vertices in the same connected component of $\bG[E(S)]$. We conclude that each connected component of $\bG[E(O)]$ is a subset of a unique connected component of $\bG[E(S)]$, thereby proving the converse direction.

    For the second part, fix $c\in\fragmentco{0}{g}$.
    As $g$ is a period of $T^\$$, all positions $t\equiv_g c$ of $T^\$$ carry the same label, and so do the positions $p\equiv_g c$ of $P^\$=T^\$\fragmentco{0}{\bar{m}}$.
    Hence, all nodes of $C_c$ have the same label, that is, they lie in a single connected component of $\bG[E(S)]$.
\end{proof}

For the proof of the second key lemma, we will use the following corollary of \cref{lem:cc_gs}.

\begin{corollary}\label{lem:cheap_forest}
    Let $\kappa$ be a positive integer, let $S$ be a succinct representation of $O_{\kappa}$, and let $\bF$ be a spanning forest of the subgraph of $\bG[E_{<\kappa}(S)]$ induced by the relevant nodes of $\bG[E(S)]$.
    Then, each tree of $\bF$ is contained in a connected component of $\bG[E(O_{\kappa})]$, and at most $\Oh(k/\kappa\cdot\log n)$ trees of $\bF$ do not span a connected component of $\bG[E(O_{\kappa})]$.
\end{corollary}
\begin{proof}
    Each $t\in S\subseteq O_{\kappa}$ satisfies $\sum_{p\in\fragmentco{0}{\bar{m}}}\hdw_{\kappa}(\bar{P}\position{p},\bar{T}\position{t+p})\leq k$, so $|E_{\geq\kappa}(t)|\leq k/\kappa$ and $r\coloneqq|E_{\geq\kappa}(S)|\leq k/\kappa\cdot|S|=\Oh(k/\kappa\cdot\log n)$.
    Adding at most $r$ edges of $E(S)\setminus E_{<\kappa}(S)=E_{\geq\kappa}(S)$ extends $\bF$ to a spanning forest $\bF'$ of the subgraph of $\bG[E(S)]$ induced by its relevant nodes; by \cref{lem:cc_gs}, the trees of $\bF'$ span exactly the connected components of $\bG[E(O_{\kappa})]$ with at least two nodes.
    Removing these at most $r$ edges from $\bF'$ yields $\bF$; hence, every tree of $\bF$ lies in a tree of $\bF'$, and a tree of $\bF'$ that loses $j\geq 1$ edges splits into $j+1$ trees of $\bF$, so at most $2r$ trees of $\bF$ do not span a connected component of $\bG[E(O_{\kappa})]$.
\end{proof}

\subsubsection{Extending the Weight Function: Proof of \cref{lem:doublelambda}}
\label{subsec:doublelambda}

Next, we give the proof of the second key lemma.

\doublelambda
\begin{proof}
    If $\bar{m}>\bar{n}$, then $O_{\kappa}=\emptyset$; if $\kappa>k$, then $E_{\geq\kappa}(O_{\kappa})=\emptyset$, as a term $\hdw_{\kappa}(\sigma,\sigma')=\kappa>k$ would exceed $k$. In both cases, there is nothing to do, so we assume $\bar{m}\leq\bar{n}$ and $\kappa\leq k$.

    The algorithm does the following:
    \begin{enumerate}
        \item It first retrieves for all $\{\sigma, \sigma'\} \in E(S)$ the value $\hdw_{\kappa}(\sigma, \sigma') = \min(\wed(X_{\sigma}, X_{\sigma'}), \kappa)$ by using the (static) weighted edit distance algorithm of \cref{fct:static_ed} with threshold $\kappa$. 
        Whenever $\hdw(\sigma, \sigma') < \kappa$, or equivalently $\{\sigma, \sigma'\} \in E_{<\kappa}(S)$, we remember the returned $w$-optimal alignment of $X_{\sigma}$ onto $X_{\sigma'}$.
        \label{step:doublelambda:1}

        \item It then constructs $\bG[E(S)]$, and nodes in connected components of at least two nodes in $\bG[E(S)]$ are marked as the relevant nodes $R \subseteq \bar{\Sigma}$.
        Through Step~\ref{step:doublelambda:1} it also isolates $E_{\geq \kappa}(S) \subseteq E(S)$ and constructs $\bG[E_{<\kappa}(S)]$, which yields the spanning forest $\bF$ from \cref{lem:cheap_forest}.
        \label{step:doublelambda:2}

        \item It considers the graph $\bH = (R, E_{\geq \kappa}(O_{\kappa}))$, where $E_{\geq \kappa}(O_{\kappa})$ is taken from the input. It then computes a 2-approximation of a vertex cover $C \subseteq R$.\footnote{It is well known that a 2-approximate vertex cover can be constructed greedily in linear time by iteratively
picking an arbitrary edge, adding both of its endpoints to the cover, and removing all incident edges.}
        Note that $|C| = \Oh(Wk / \kappa \cdot \log^5 n)$. Indeed, as $\hdw$ need not satisfy the triangle inequality, consider the metric $d(\sigma,\sigma')\coloneqq\ed(X_\sigma,X_{\sigma'})$ on $\bar{\Sigma}$, which satisfies $\hdw/W\leq d\leq\hdw$. Then, $O_{\kappa}\subseteq\OccH_{k,d_\kappa}(\bar{P},\bar{T})$ holds for $d_\kappa\coloneqq\min(d,\kappa)\leq\hdw_\kappa$, and $d_\kappa(\sigma,\sigma')\geq\kappa/W$ holds for all $\{\sigma,\sigma'\}\in E_{\geq\kappa}(O_{\kappa})$. Hence, \cref{cor:vertex_cover} with $\bar{P}$, $\bar{T}$, $k$, $d_\kappa$, and $\tau\coloneqq\kappa/(2W)$ (applicable as $\bar{m}\leq\bar{n}\leq 2\bar{m}$ and $0<\tau\leq k$) yields a vertex cover of this size of a graph containing all edges of $\bH$.
        \label{step:doublelambda:3}

        \item Next, it computes $\hdw_{2\kappa}(\sigma, \sigma')$ for each $\{\sigma, \sigma'\} \in E_{\geq \kappa}(O_{\kappa})$ as follows.
        Because $C$ is a vertex cover of $\bH$ it suffices to compute the following more general quantities (see also the correctness analysis): for each $\sigma \in C$ it computes $\hdw_{2\kappa}(\sigma, \sigma')$ and $\hdw_{2\kappa}(\sigma', \sigma)$ for each $\sigma'$ in the same connected component of $\bG[E(O_{\kappa})]$ as $\sigma$. Fix $\sigma \in C$ and let $\bT_{1}^\sigma, \ldots, \bT_{s(\sigma)}^{\sigma}$ be the trees of $\bF$ that are in the same connected component of $\bG[E(O_{\kappa})]$ as $\sigma$, where $s(\sigma)$ is the number of such trees.
        Fix also $i \in \fragment{1}{s(\sigma)}$. We choose $\sigma' \in \bT_{i}^\sigma$ as follows: if $\sigma \notin \bT_{i}^{\sigma}$, then $\sigma'$ can be arbitrary, otherwise $\sigma' = \sigma$. We initialize the dynamic edit distance algorithm of \cref{thm:dynamic_ed} with strings $X_{\sigma}$ and $X_{\sigma'}$ and threshold $2\kappa$, and then perform an Euler-traversal of $\bT_i^{\sigma}$: when moving from $\sigma'$ to $\sigma''$ along an edge $\{\sigma', \sigma''\} \in \bT_i^{\sigma}$, we update $X_{\sigma'}$ to $X_{\sigma''}$ by applying the edits of the $w$-optimal alignment collected in the first step (or of its inverse). By doing so, we obtain $\hdw_{2\kappa}(\sigma, \sigma') = \min(\wed(X_{\sigma}, X_{\sigma'}), 2\kappa)$ for each $\sigma' \in \bT_i^{\sigma}$ by performing a number of updates which is at most twice the total weight of the edges of $\bT_i^{\sigma}$ (the alignment of an edge $\{\sigma', \sigma''\}$ makes at most $\hdw(\sigma', \sigma'')$ edits, as every edit costs at least one). A second instance, initialized with $X_{\sigma'}$ and $X_{\sigma}$, in which we update the first string in the same way, yields $\hdw_{2\kappa}(\sigma', \sigma) = \min(\wed(X_{\sigma'}, X_{\sigma}), 2\kappa)$ for each $\sigma' \in \bT_i^{\sigma}$.
        \label{step:doublelambda:4}
    \end{enumerate}

    \subparagraph{Correctness.}
    For correctness notice that for each $\{\sigma, \sigma'\} \in E_{\geq \kappa}(O_{\kappa})$ we either have $\sigma \in C$ or $\sigma' \in C$. If $\sigma \in C$, then, when we fix $\sigma$ and the $i \in \fragment{1}{s(\sigma)}$ such that $\sigma' \in \bT_{i}^{\sigma}$, we compute $\hdw_{2\kappa}(\sigma, \sigma') = \min(\wed(X_{\sigma}, X_{\sigma'}), 2\kappa)$ with the first instance; otherwise, when we fix $\sigma'$ and the $i \in \fragment{1}{s(\sigma')}$ such that $\sigma \in \bT_{i}^{\sigma'}$, we compute this value with the second instance.

    \subparagraph{Runtime.}
    We analyze the runtime step by step:
    \begin{itemize}
        \item Similarly to \cref{thm:whpm}, Step~\ref{step:doublelambda:1} takes $\Oh(Wk^2 \log^{3} n)$ time: for each of the $|S| = \Oh(\log n)$ positions $t \in S$, the calls for the edges in $E(t)$ take $\Oh(\sum_{e \in E(t)} W \hdw_{\kappa}(e)^2 \log^2 n) = \Oh(Wk^2 \log^2 n)$ time (including $\Oh(k^2\log(W+1))$ \PILLAR operations on $P$ and $T$).

        \item In Step~\ref{step:doublelambda:2}, we construct $\bG[E(S)]$, $\bG[E_{<\kappa}(S)]$, and $\bF$ in $\Oh(|E(S)|) \leq \Oh(k \log n)$ time.

        \item Step~\ref{step:doublelambda:3} takes $\Oh(|E_{\geq\kappa}(O_{\kappa})|)\leq\Oh(|E(O_{\kappa})|)=\Oh(k^2)$ time by \cref{lem:uptocc}.

        \item For Step~\ref{step:doublelambda:4}, fix $\sigma \in C$ and $i \in \fragment{1}{s(\sigma)}$.
        The Euler tour of $\bT_i^{\sigma}$ traverses every edge twice, and the alignment of an edge $\{\sigma', \sigma''\}$ makes at most $\hdw(\sigma', \sigma'')$ edits, so each of the two instances of \cref{thm:dynamic_ed} receives at most $2\sum_{\{\sigma', \sigma''\} \in \bT_{i}^{\sigma}} \hdw(\sigma', \sigma'')$ updates.
        By \cref{thm:dynamic_ed} with threshold $2\kappa$ and length bound $2(m+n)$, each update takes $\Ohtilde(W^2\kappa)$ time, and the initialization takes $\Ohtilde(W\kappa^2)$ time, or just $\Ohtilde(W)$ time if $\sigma \in \bT_i^{\sigma}$, because then $\sigma' = \sigma$; here, we use $W\leq k+1$ and that \PILLAR operations on the maintained strings take $\Ohtilde(1)$ time.
        Over all $\sigma \in C$ and $i \in \fragment{1}{s(\sigma)}$, Step~\ref{step:doublelambda:4} thus takes time
        \begin{align*}
            \MoveEqLeft \Ohtilde\Big( \textstyle \sum_{\sigma \in C}
            \big(W + (s(\sigma) - 1) \cdot W\kappa^2 + W^2\kappa \cdot \textstyle \sum_{i \in \fragment{1}{s(\sigma)}} \sum_{\{\sigma', \sigma''\} \in \bT_{i}^{\sigma}} \hdw(\sigma', \sigma'') \big)\Big) \\
            &= \Ohtilde\big( |C| \cdot (W k/\kappa \cdot \kappa^2 + W^2 \kappa \cdot k)\big) = \Ohtilde(W^3 k^2),
        \end{align*}
        because $\bF$ has total weight at most $\sum_{\{\sigma, \sigma'\} \in E_{< \kappa}(S)} \hdw(\sigma, \sigma') \leq k|S| = \Oh(k \log n)$, every tree of $\bF$ that shares its connected component of $\bG[E(O_{\kappa})]$ with another tree does not span this component, so $s(\sigma) \leq 1 + \Oh(k/\kappa \cdot \log n)$ by \cref{lem:cheap_forest}, and $|C| = \Oh(Wk/\kappa \cdot \log^5 n)$ by Step~\ref{step:doublelambda:3}. \qedhere
    \end{itemize}
\end{proof}

\subsubsection{Refining Candidate Sets: Proof of \cref{lem:uptocc}}
\label{subsec:uptocc}

It remains to prove \cref{lem:uptocc}, which is our third key lemma.
For that we rely on the structural results on pattern matching with mismatches by Charalampopoulos, Kociumaka, and Wellnitz \cite{CKW20}, which read as follows\footnote{For consistency with the strings to which we apply these results, we add bars to the variables.}:

\begin{theorem}[{\cite[Theorem 3.1]{CKW20}}]\label{thm:pmwm_cases}
    Given a pattern $\bar{P} \in \bar{\Sigma}^{\bar{m}}$, a text $\bar{T} \in \bar{\Sigma}^{\bar{n}}$, and a positive threshold $k$, at least one of the following holds\footnote{We note that {\cite[Theorem 3.1]{CKW20}} is stated with the restriction that $k \in \fragment{1}{\bar{m}}$; however, whenever $k > \bar{m}$, Case~\ref{case:pmwm:a} holds trivially.}:
    \begin{enumerate}
        \item The number of $k$-mismatch occurrences of $\bar{P}$ in $\bar{T}$ is bounded by $|\OccH_{k}(\bar{P}, \bar{T})| \leq 576 \cdot \bar{n}/\bar{m} \cdot k$.
        \label{case:pmwm:a}
        \item There is a primitive string $\bar{Q}$ of length $|\bar{Q}| \leq \bar{m}/(128k)$ that satisfies $\hd(\bar{P}, \bar{Q}^*) < 2k$.
        \label{case:pmwm:b}
        \lipicsEnd
    \end{enumerate}
\end{theorem}

In the same work \cite{CKW20}, these structural insights were employed to design an algorithm for pattern matching with mismatches. We now present the algorithmic realization of this structural decomposition, which forms the backbone of the algorithm in \cite{CKW20}; in the standard setting, it takes $\Oh(k^2\log\log k)$ time.

\begin{theorem}\label{thm:pmwm_algo}
    Consider a pattern $\bar{P} \in \bar{\Sigma}^{\bar{m}}$ and a text $\bar{T} \in \bar{\Sigma}^{\bar{n}}$ such that $\bar{n} \leq 3/2 \cdot \bar{m}$, and let $k$ be a positive threshold.
Then, there is an algorithm that runs in $\Oh(k^2 \log \log k)$ time and reports either that Case~\ref{case:pmwm:a} of \cref{thm:pmwm_cases} holds or that the following relaxation of Case~\ref{case:pmwm:b} holds: there is a primitive string $\bar{Q}$ of length $|\bar{Q}| \leq \bar{m}/(128k)$ that satisfies $\hd(\bar{P}, \bar{Q}^*) < 8k$ {\cite[Lemma 4.4]{CKW20}}.\footnote{If $\bar{n}<\bar{m}$ or $k>\bar{m}$, the algorithm reports Case~\ref{case:pmwm:a} and returns the at most $\max\{0,\bar{n}-\bar{m}+1\}\leq k$ elements of $\OccH_k(\bar{P},\bar{T})$ directly; otherwise, \cite[Lemma 4.4]{CKW20} applies, and Case~\ref{case:pmwm:a} is reported if it returns breaks or repetitive regions.} Moreover, in each of the two cases:
\begin{itemize}
    \item If Case~\ref{case:pmwm:a} is reported, then the set $\OccH_k(\bar{P},\bar{T})$ is returned {\cite[Lemma 4.9 and Lemma 4.10]{CKW20}}.
    \item Otherwise, the algorithm returns a fragment $\bar{T}' = \bar{T}\fragmentco{\ell}{r}$ such that $\hd(\bar{T}', \bar{Q}^*) \leq 24k$ and the set $\OccH_{k}(\bar{P},\bar{T}') = \{t - \ell \mid t \in \OccH_{k}(\bar{P}, \bar{T})\}$ contains only multiples of $|\bar{Q}|$ {\cite[Lemma 4.6 with $d=8k$]{CKW20}}.
    Moreover, the string $\bar{Q}$ (as a fragment of $\bar{P}$) and the sets $\Mis(\bar{P}, \bar{Q}^*)$ and $\Mis(\bar{T}', \bar{Q}^*)$ are also returned {\cite[Corollary 4.2]{CKW20}}. \lipicsEnd
\end{itemize}
\end{theorem}

With the help of \cref{thm:pmwm_algo} we can now prove \cref{lem:uptocc}.

\uptocc

\begin{proof}
We first replace $\hdw_{\kappa}$ by a function $\hat{\hdw}$ that can be evaluated from the input. If $\kappa=1$, we set $\hat{\hdw}\coloneqq\hdw_1$, which is $0$ on equal and $1$ on distinct symbols. Otherwise, for $\sigma, \sigma' \in \bar{\Sigma}$, let
$\hat{\hdw}(\sigma, \sigma') \coloneqq \hdw_{\kappa}(\sigma, \sigma')$ if $\sigma = \sigma'$ or $\{\sigma, \sigma'\} \in E$, and $\hat{\hdw}(\sigma, \sigma') \coloneqq k+1$ otherwise.
Each value $\hat{\hdw}(\sigma, \sigma')$ is available in $\Oh(1)$ time, and, since $E(t) \subseteq E$ for all $t \in O_{\kappa}$ while a term $k+1$ exceeds $k$, we have $O_{\kappa} = \OccH_{k,\hat{\hdw}}(\bar{P}, \bar{T})$ and $\hat{\hdw} = \hdw_{\kappa}$ on $E(t)$ for every $t \in O_{\kappa}$.
Moreover, by \cref{rem:succinct}, a succinct representation of a non-empty set given as $s$ elements or progressions can be built in $\Oh(s + \log n)$ time (if $O_{\kappa} = \emptyset$, all outputs are empty).

Upon initialization, we first call \cref{thm:pmwm_algo} and then implement the algorithm differently depending on which of the two cases it reports.

\paragraph*{The Algorithm in Case~\ref{case:pmwm:a} of \cref{thm:pmwm_cases}}

\subparagraph{Initialization.}
From \cref{thm:pmwm_algo} we are given $O_1 = \OccH_k(\bar{P}, \bar{T})$ explicitly.
During initialization, for every $t \in O_1$, we additionally compute in $\Oh(k)$ time, using $\Oh(k)$ LCE queries, the set $\Mis(\bar{P}, \bar{T}\fragmentco{t}{t+\bar{m}})$ together with the symbols $\bar{P}\position{p}$ and $\bar{T}\position{t+p}$ for all $p$ in this set.

\subparagraph{Query.}
We first compute, for every $t \in O_1$, the value $\hd^{\hat{\hdw}}(\bar{P}, \bar{T}\fragmentco{t}{t+\bar{m}})$ by summing $\hat{\hdw}(\bar{P}\position{p}, \bar{T}\position{t+p})$ over all $p \in \Mis(\bar{P}, \bar{T}\fragmentco{t}{t+\bar{m}})$.
Since $O_{\kappa} \subseteq O_1$ and $O_{\kappa} = \OccH_{k,\hat{\hdw}}(\bar{P}, \bar{T})$, we have $O_{\kappa} = \{t \in O_1 \mid \hd^{\hat{\hdw}}(\bar{P}, \bar{T}\fragmentco{t}{t+\bar{m}}) \leq k\}$.
Then, we return a succinct representation $S_{\kappa}$ of $O_{\kappa}$ constructed as in \cref{rem:succinct}, the precomputed sets $\Mis(\bar{P}, \bar{T}\fragmentco{t}{t+\bar{m}})$ for $t \in S_{\kappa}$, the set $E(O_{\kappa})$ of all pairs $\{\bar{P}\position{p}, \bar{T}\position{t+p}\}$ with $t \in O_{\kappa}$ and $p \in \Mis(\bar{P}, \bar{T}\fragmentco{t}{t+\bar{m}})$, of size at most $k|O_1|=\Oh(k^2)$, and its subset $E_{\geq \kappa}(O_{\kappa})$ of pairs with $\hat{\hdw}(\bar{P}\position{p}, \bar{T}\position{t+p}) = \kappa$; the latter is correct because $\hat{\hdw} = \hdw_{\kappa}$ on $E(t)$ for every $t \in O_{\kappa}$.
Upon request, we return $O_{\kappa}$ as a compact representation consisting of $|O_{\kappa}|$ single-element progressions (with an arbitrary common difference $q$), each with its value $\hd^{\hat{\hdw}}(\bar{P}, \bar{T}\fragmentco{t}{t+\bar{m}}) = \hd^{\hdw_{\kappa}}(\bar{P}, \bar{T}\fragmentco{t}{t+\bar{m}})$ computed above.

\subparagraph{Runtime.}
Since $|O_1| = \Oh(k)$, and $|\Mis(\bar{P}, \bar{T}\fragmentco{t}{t+\bar{m}})| \leq k$ for every $t \in O_1$, it follows that the initialization takes $\Oh(k^2)$ time, on top of the cost of \cref{thm:pmwm_algo}.
A query evaluates $\Oh(k^2)$ terms, constructs $S_{\kappa}$ in $\Oh(k + \log n)$ time as described above, and outputs $|S_{\kappa}| \cdot \Oh(k) = \Oh(k \log n)$ mismatch positions; hence, it takes $\Oh(k^2 + k \log n)$ time.

\paragraph*{The Algorithm in Case~\ref{case:pmwm:b} of \cref{thm:pmwm_cases}}
Let $\bar{T}' = \bar{T}\fragmentco{\ell}{\ell+\bar{n}'}$ be the fragment returned by \cref{thm:pmwm_algo}, and set $q \coloneqq |\bar{Q}|$, $\MP \coloneqq \Mis(\bar{P}, \bar{Q}^*)$, and $\MT \coloneqq \Mis(\bar{T}', \bar{Q}^*)$; recall that $|\MP|, |\MT| = \Oh(k)$.
If $\bar{n}' < \bar{m}$, then $O_1 = \emptyset$, so we assume $\bar{n}' \geq \bar{m}$ and set $J \coloneqq \fragment{0}{\floor{(\bar{n}'-\bar{m})/q}}$.
By \cref{thm:pmwm_algo}, we have $O_{\kappa} \subseteq O_1 \subseteq \{\ell + jq \mid j \in J\}$, and $O_{\kappa} = \OccH_{k,\hat{\hdw}}(\bar{P}, \bar{T})$ shows that $\ell + jq \in O_{\kappa}$ holds if and only if $h_j \leq k$, where
$h_j \coloneqq \hd^{\hat{\hdw}}(\bar{P}, \bar{T}'\fragmentco{jq}{jq+\bar{m}})$ for $j \in J$.
In order to evaluate these values, for $j \in J$ we define
\[
    \MTw{j} \coloneqq \MT \cap \fragmentco{jq}{jq+\bar{m}} \qquad\text{and}\qquad \MPT{j} \coloneqq \{p \in \MP \mid jq + p \in \MT\} = \MP \cap (\MTw{j} - jq).
\]

We first relate the mismatches of each window $\bar{T}'\fragmentco{jq}{jq+\bar{m}}$ to $\MP$ and $\MT$.
Since $q \mathrel{|} jq$, we have $\bar{Q}^*\position{p} = \bar{Q}^*\position{jq+p}$ for every $p \in \fragmentco{0}{\bar{m}}$; moreover, $\bar{P}\position{p} = \bar{Q}^*\position{p}$ holds for $p \notin \MP$, and $\bar{T}'\position{jq+p} = \bar{Q}^*\position{jq+p}$ holds for $p \notin \MTw{j} - jq$.
Hence, for every $j \in J$:
\begin{enumerate}[(i)]
    \item $\Mis(\bar{P}, \bar{T}'\fragmentco{jq}{jq+\bar{m}}) \subseteq \MP \cup (\MTw{j} - jq)$, since $\bar{P}\position{p} = \bar{Q}^*\position{p} = \bar{Q}^*\position{jq+p} = \bar{T}'\position{jq+p}$ for all other $p \in \fragmentco{0}{\bar{m}}$;
    \label{it:uptocc:mis1}
    \item every $p \in \MP \setminus \MPT{j}$ satisfies $\bar{T}'\position{jq+p} = \bar{Q}^*\position{p} \neq \bar{P}\position{p}$, since $jq+p \notin \MT$ whereas $p \in \MP$;
    \label{it:uptocc:mis2}
    \item every $p \in (\MTw{j} - jq) \setminus \MP$ satisfies $\bar{P}\position{p} = \bar{Q}^*\position{jq+p} \neq \bar{T}'\position{jq+p}$, since $p \notin \MP$ whereas $jq+p \in \MT$.
    \label{it:uptocc:mis3}
\end{enumerate}
Next, we express $h_j$ through the following weights: for $p \in \MP$, $t \in \MT$, and $j \in J$ with $p \in \MPT{j}$, define
\[
    a_p \coloneqq \hat{\hdw}(\bar{P}\position{p}, \bar{Q}^*\position{p}), \
    b_t \coloneqq \hat{\hdw}(\bar{Q}^*\position{t}, \bar{T}'\position{t}), \
    c_{j,p} \coloneqq \hat{\hdw}(\bar{P}\position{p}, \bar{T}'\position{jq+p}), \ \mu_j \coloneqq \sum_{p \in \MPT{j}} (a_p + b_{jq+p} - c_{j,p}).
\]
By \cref{it:uptocc:mis1,it:uptocc:mis2,it:uptocc:mis3}, for every $j \in J$ we have
\begin{equation}
    h_j = \sum_{p \in \MP \setminus \MPT{j}} a_p + \sum_{t \in \MTw{j} \setminus (\MPT{j} + jq)} b_t + \sum_{p \in \MPT{j}} c_{j,p}
    = \sum_{p \in \MP} a_p + \sum_{t \in \MTw{j}} b_t - \mu_j.
    \label{eq:uptocc:2}
\end{equation}
This allows us to compute the values $h_j$ by sliding the \emph{window} $\bar{T}'\fragmentco{jq}{jq+\bar{m}}$, which is compared with $\bar{P}$, by $q$ positions at a time: when $j$ increases by one, \cref{eq:uptocc:2} changes only through the mismatches of $\MT$ that enter or leave the window and through the sets $\MPT{j}$.
This generalizes the sliding-window algorithm of~\cite[Lemma 4.7]{CKW20}, which handles the unweighted case, to the weights $\hat{\hdw}$.
Formally, for $j \in J \setminus \{\max J\}$, let $A_j \coloneqq \MT \cap \fragmentco{jq+\bar{m}}{(j+1)q+\bar{m}}$ and $B_j \coloneqq \MT \cap \fragmentco{jq}{(j+1)q}$ denote the mismatches entering and leaving the window, respectively.
Then $\MTw{j+1} = (\MTw{j} \setminus B_j) \cup A_j$, so \cref{eq:uptocc:2} yields
\begin{equation}
    h_{j+1} - h_j = \sum_{t \in A_j} b_t - \sum_{t \in B_j} b_t - \mu_{j+1} + \mu_j.
    \label{eq:uptocc:3}
\end{equation}
We call such an index $j$ \emph{stable} if $A_j = B_j = \MPT{j} = \MPT{j+1} = \emptyset$, $jq - 1 \notin \MT$, and $(j+1)q + \bar{m} \notin \MT$.
Finally, let $U \subseteq J$ consist of $\max J$ and of all $j \in J \setminus \{\max J\}$ that are not stable.

\begin{claim}\label{clm:uptocc:stable}
    If $j \in J \setminus \{\max J\}$ is stable, then $h_{j+1} = h_j$, $\bar{T}'\position{jq-1} = \bar{T}'\position{(j+1)q-1}$ whenever $j \geq 1$, and $\bar{T}'\position{jq+\bar{m}} = \bar{T}'\position{(j+1)q+\bar{m}}$ whenever $(j+1)q+\bar{m} < \bar{n}'$.
    Moreover, $|U| \leq 1 + 2|\MP||\MT| + 4|\MT| = \Oh(k^2)$.
\end{claim}
\begin{claimproof}
    The first part follows from \cref{eq:uptocc:3} and from the fact that $\bar{T}'$ agrees with $\bar{Q}^*$ on $\fragment{jq-1}{(j+1)q-1}$ and on $\fragment{jq+\bar{m}}{(j+1)q+\bar{m}}$ (within $\fragmentco{0}{\bar{n}'}$), while $\bar{Q}^*$ has period $q$.
    For the second part, note that each $(p, t) \in \MP \times \MT$ satisfies $p \in \MPT{j}$ for at most one $j \in J$ (namely, $j = (t-p)/q$), whereas each $t \in \MT$ belongs to $A_j \cup \{(j+1)q+\bar{m}\}$ for at most two indices $j$ and to $B_j \cup \{jq-1\}$ for at most two indices $j$.
\end{claimproof}

Now, the elements of $U$ split $J$ into intervals on which $h_j$ is constant.
Let $u_1<\cdots<u_s$ be the elements of $U$ (so that $u_s=\max J$), and set $u_0\coloneqq-1$.
The intervals $J_i\coloneqq\fragment{u_{i-1}+1}{u_i}$ for $i\in\fragment{1}{s}$ partition $J$, and all indices in $J_i\setminus\{u_i\}$ are stable, so $h_j=h_{u_{i-1}+1}$ for all $j\in J_i$ by \cref{clm:uptocc:stable}.
Hence, setting $I\coloneqq\{i\in\fragment{1}{s}\mid h_{u_{i-1}+1}\leq k\}$, we obtain
\[
    G\coloneqq\{j\in J\mid h_j\leq k\}=\textstyle\bigcup_{i\in I}J_i
    \qquad\text{and}\qquad
    O_{\kappa}=\textstyle\bigcup_{i\in I}\{\ell+jq\mid j\in J_i\}.
\]

\begin{claim}\label{clm:uptocc:compact}
    Splitting off $\min O_{\kappa}$ and $\max O_{\kappa}$ as single-element progressions from the progressions $\{\ell+jq\mid j\in J_i\}$ for $i\in I$ yields a compact representation of $O_{\kappa}$ with respect to $\hdw_{\kappa}$ of size at most $s+2=\Oh(k^2)$, in which every element $t=\ell+jq$ with $j\in J_i$ satisfies $\hd^{\hdw_{\kappa}}(\bar{P},\bar{T}\fragmentco{t}{t+\bar{m}})=h_{u_{i-1}+1}$.
\end{claim}
\begin{claimproof}
    As $\hat{\hdw}=\hdw_{\kappa}$ on $E(t)$ for $t\in O_{\kappa}$, we have $\hd^{\hdw_{\kappa}}(\bar{P},\bar{T}\fragmentco{\ell+jq}{\ell+jq+\bar{m}})=h_j=h_{u_{i-1}+1}$ for all $i\in I$ and $j\in J_i$.
    Consider a resulting progression $x,x+q,\ldots,x+rq$ with $r\geq 1$, and let $j_1\coloneqq(x-\ell)/q$.
    As $\{x,x+rq\}\cap\{\min O_{\kappa},\max O_{\kappa}\}=\emptyset$, we have $\ell+j_1q>\min O_{\kappa}\geq\ell$ and $\ell+(j_1+r)q<\max O_{\kappa}\leq\ell+q\max J$, so $j_1\geq 1$ and $(j_1+r)q+\bar{m}<\bar{n}'$.
    Since all indices in $\fragmentco{j_1}{j_1+r}$ are stable, \cref{clm:uptocc:stable} shows that $\bar{T}\position{\ell+jq-1}=\bar{T}'\position{jq-1}$ and $\bar{T}\position{\ell+jq+\bar{m}}=\bar{T}'\position{jq+\bar{m}}$ do not depend on $j\in\fragment{j_1}{j_1+r}$, as required.
\end{claimproof}

It remains to describe the other outputs.
For every $j\in J$ and $t=\ell+jq$, \cref{it:uptocc:mis1,it:uptocc:mis2,it:uptocc:mis3} yield
\begin{equation}
    \Mis(\bar{P},\bar{T}\fragmentco{t}{t+\bar{m}})=(\MP\setminus\MPT{j})\cup\big((\MTw{j}-jq)\setminus\MP\big)\cup\{p\in\MPT{j}\mid\bar{P}\position{p}\neq\bar{T}'\position{jq+p}\}.
    \label{eq:uptocc:mis}
\end{equation}
Finally, for $t\in\MT$, let $J_t\coloneqq\{j\in J\mid t\in\MTw{j}\}$, which is an interval of $J$.
By \cref{eq:uptocc:mis}, the set $E(O_{\kappa})$ consists of
\begin{enumerate}[(i)]
    \item the pairs $\{\bar{P}\position{p},\bar{T}'\position{jq+p}\}$ with $j\in G$, $p\in\MPT{j}$, and $\bar{P}\position{p}\neq\bar{T}'\position{jq+p}$;
    \item the pairs $\{\bar{P}\position{p},\bar{Q}^*\position{p}\}$ with $p\in\MP$ and $p\notin\MPT{j}$ for some $j\in G$, that is, $|\{j\in G\mid p\in\MPT{j}\}|<|G|$;
    \item the pairs $\{\bar{Q}^*\position{t},\bar{T}'\position{t}\}$ with $t\in\MT$ and $t-jq\notin\MP$ for some $j\in G\cap J_t$, that is, $|\{j\in G\mid t-jq\in\MPT{j}\}|<|G\cap J_t|$.
\end{enumerate}
In particular, $|E(O_{\kappa})|\leq|\MP||\MT|+|\MP|+|\MT|=\Oh(k^2)$.
Since $\hat{\hdw}=\hdw_{\kappa}$ on $E(t)$ for $t\in O_{\kappa}$ and $\hdw(\sigma,\sigma')\geq\kappa$ holds if and only if $\hdw_{\kappa}(\sigma,\sigma')=\kappa$, the subset $E_{\geq\kappa}(O_{\kappa})$ consists of the pairs of type (i) with $c_{j,p}=\kappa$, of type (ii) with $a_p=\kappa$, and of type (iii) with $b_t=\kappa$.
Note that every $j\in J$ with $\MPT{j}\neq\emptyset$ belongs to $U$.

\subparagraph{Initialization.}
The initialization precomputes everything needed to evaluate \cref{eq:uptocc:2,eq:uptocc:3}.
From \cref{thm:pmwm_algo}, we obtain $\ell$, $\bar{n}'$, $q$, $\MP$, $\MT$, and $\bar{Q}$.
In $\Oh(k)$ time, we retrieve and store the symbols $\bar{P}\position{p}$ and $\bar{Q}^*\position{p}$ for all $p \in \MP$ as well as $\bar{T}'\position{t}$ and $\bar{Q}^*\position{t}$ for all $t \in \MT$; moreover, we store $\MP$ and $\MT$ in dictionaries supporting membership queries in $\Oh(1)$ time~\cite{HMP01}.
Next, we compute $U$ in sorted order together with the sets $A_j$, $B_j$, $\MPT{j}$, and $\MPT{j+1}$ for every $j \in U$ (where $\MPT{j+1} \coloneqq \emptyset$ for $j = \max J$).
For this, we generate the following \emph{tagged pairs}: for every $t \in \MT$, the pair $(j, t)$ for the index $j$ with $t \in A_j$ and for the index $j$ with $t \in B_j$ (if any), as well as the index $j$ with $jq - 1 = t$ and the index $j$ with $(j+1)q+\bar{m} = t$ (if any); and, for every $(p, t) \in \MP \times \MT$ with $q \mathrel{|} t - p$ and $j \coloneqq (t-p)/q \in J$, the pair $(j, p)$ tagged with $p \in \MPT{j}$ and, if $j \geq 1$, the pair $(j-1, p)$ tagged with $p \in \MPT{u+1}$ for $u = j-1$.
We also generate the index $\max J$ without a tag, because it belongs to $U$ even if it occurs in no tagged pair.
There are $\Oh(|\MT| + |\MP||\MT|) = \Oh(k^2)$ such pairs; after sorting them, together with $\max J$, by their indices, the sets $U$, $A_j$, $B_j$, $\MPT{j}$, and $\MPT{j+1}$ can be read off directly.

\subparagraph{Query.}
A query first evaluates $h_j$ for $j\in U$ and then assembles the outputs.
We compute $h_0$ via \cref{eq:uptocc:2} and then, for $i=1,\ldots,s$, the values $h_{u_i}=h_{u_{i-1}+1}$ and, if $i<s$, $h_{u_i+1}$ via \cref{eq:uptocc:3}; this determines $I$.
Upon request, we return the compact representation of \cref{clm:uptocc:compact}, together with the value $h_{u_{i-1}+1}$ for each progression obtained from $J_i$.
Next, we construct $S_{\kappa}$ from the $|I|\leq s$ progressions $\{\ell+jq\mid j\in J_i\}$, $i\in I$, using \cref{rem:succinct}, and, for every $t=\ell+jq\in S_{\kappa}$, we compute $\Mis(\bar{P},\bar{T}\fragmentco{t}{t+\bar{m}})$ via \cref{eq:uptocc:mis} by scanning $\MP$ and $\MT$, using the dictionaries and the stored symbols.
Finally, for $E(O_{\kappa})$ and $E_{\geq\kappa}(O_{\kappa})$, a single scan over the sets $\MPT{j}$ for $j\in U$ (of total size at most $|\MP||\MT|$, with $h_j$ known for all $j\in U$) yields the pairs of type (i) together with the counts $|\{j\in G\mid p\in\MPT{j}\}|$ for all $p\in\MP$ and $|\{j\in G\mid t-jq\in\MPT{j}\}|$ for all $t\in\MT$; moreover, $|G|$ and each value $|G\cap J_t|$ are obtained in $\Oh(\log k)$ time by binary search over the endpoints of the intervals $J_i$ for $i\in I$, using the prefix sums of their sizes.

\subparagraph{Runtime.}
Apart from the call to \cref{thm:pmwm_algo}, the initialization takes $\Oh(k^2)$ time, except for sorting $\Oh(k^2)$ integers, which takes $\Oh(k^2 \log \log k)$ time using the deterministic integer sorting algorithm of Han~\cite{Han04}; this is within the claimed bounds.
A query computes $h_0$ in $\Oh(k)$ time and the remaining values $h_{u_i}$ and $h_{u_i+1}$ in $\Oh(|U| + \sum_{j \in U}(|A_j| + |B_j| + |\MPT{j}| + |\MPT{j+1}|)) = \Oh(k^2)$ time, because the sets $A_j$ are pairwise disjoint subsets of $\MT$, the same holds for the sets $B_j$, and the sets $\MPT{j}$ have total size at most $|\MP||\MT|$.
The compact representation and the sets $E(O_{\kappa})$ and $E_{\geq \kappa}(O_{\kappa})$ are then obtained in $\Oh(k^2 + |\MT| \log k) = \Oh(k^2)$ time, the succinct representation in $\Oh(k^2 + \log n)$ time as described above, and the mismatch sets in $\Oh(k \cdot |S_{\kappa}|) = \Oh(k \log n)$ time.
In both cases, a pair may be generated several times; to output every pair of $E(O_{\kappa})$ and $E_{\geq\kappa}(O_{\kappa})$ once, we assign, during the initialization, identifiers to the $\Oh(k^2)$ pairs that a query can generate (by sorting them), and, during a query, we mark the generated identifiers in an array.
Overall, a query takes $\Oh(k^2 + k \log n)$ time.
\end{proof}

\subsection{Dynamic Prefix Edit Distance}
\label{sec:prefixdyned}

In this section, we prove \cref{lem:prefixdyned} in the \PILLAR model. To do so, we combine the dynamic edit distance algorithm of Gorbachev and Kociumaka \cite{GK25} (\cref{thm:dynamic_ed}) with the techniques behind it. We begin by introducing what is arguably the key technical tool from \cite{GK25}: the \emph{self-edit distance} introduced by Cassis, Kociumaka, and Wellnitz \cite{CKW23}, that is, a variant of edit distance designed to serve as a measure of compressibility.
Among the \PILLAR operations, the algorithms of this section do not need \ipmOpName: we use it only through the algorithms of~\cite{CKW20} invoked in \cref{thm:pmwm_algo}, that is, on fragments of $\bar{P}$ and $\bar{T}$.

\subsubsection{Self-edit Distance} We start by stating the definition.

\begin{definition}[{\cite{CKW23}}] \label{def:self-ed}
    Say that an alignment $\mA : X \onto X$ is a \emph{self-alignment}
    if $\mA$ does not align any character $X\position{x}$ to itself.
    We define the \emph{self-edit distance} of $X$ as $\selfed(X) \coloneqq \min_\mA \ed_{\mA}(X, X)$,
    where the minimization ranges over all self-alignments $\mA : X \onto X$. In words,
    $\selfed(X)$ is the minimum (unweighted) cost of a self-alignment.
\end{definition}

Some fundamental properties of self-edit distance are the following.

\begin{lemma}[Properties of $\selfed$, see {\cite[Lemma 4.2]{CKW23}} and {\cite[Lemma 6.2]{GK25}}]\label{lem:selfed-properties}
    Let $X \in \Sigma^*$ denote a string. Then, all of the following hold:
    \begin{description}
        \item[Monotonicity.] For any $\ell' \le \ell \le r \le r'\in \fragment{0}{|X|}$, we have
            \(
                \selfed(X\fragmentco{\ell}{r}) \leq \selfed(X\fragmentco{\ell'}{r'}).
            \)
        \item[Triangle inequality.] For any $Y\in \Sigma^*$, we have
            \(
                \selfed(Y) \le \selfed(X)+2\cdot\ed(X,Y).
            \)
        \item[Continuity.] For any $i \in \fragmentoo{0}{|X|}$, we have
            \[
                \selfed(X\fragmentco{0}{i}) \le \selfed(X\fragmentco{0}{i + 1}) \le \selfed(X\fragmentco{0}{i}) + 1.
            \]
    \end{description}  \lipicsEnd
\end{lemma}

Next, we present the main combinatorial lemma from \cite{GK25}, which also indicates why self-edit distance is a useful notion. The lemma explains how to construct an optimal alignment of $X$ to $Y$ from optimal alignments of certain fragments of $X$ and $Y$, assuming these fragments overlap in portions whose self-edit distance is ``sufficiently large''.

\begin{lemma}[{\cite[Lemma 6.7]{GK25}}]\label{lem:selfed-lb}
    Consider a normalized weight function $w \mid \Esigma^{2} \rightarrow \mathbb{R}_{\geq 0}$, strings $X, Y \in \Sigma^{*}$, an alignment $(x_i, y_i)_{i=0}^{t} \eqqcolon \mA \mid X \onto Y$, and indices $0 \leq \ell \leq r \leq t$ satisfying at least one of the following conditions:
    \[
        \selfed(X\fragmentco{x_{\ell}}{x_{r}}) > 4 \cdot \ed_{\mA}^{w}(X, Y), \quad \ell = 0, \quad \text{or} \quad r = t.
    \]
    If $\mB_{L} \mid X\fragmentco{0}{x_r} \onto Y\fragmentco{0}{y_r}$ and $\mB_{R} \mid X\fragmentco{x_{\ell}}{|X|} \onto Y\fragmentco{y_{\ell}}{|Y|}$ are $w$-optimal alignments, then $\mB_L \cap \mB_{R} \neq \emptyset$ and every point $(x^*, y^*) \in \mB_{L} \cap \mB_{R}$ satisfies
    \[
        \ed^{w}(X,Y) = \ed^{w}_{\mB_{L}}(X\fragmentco{0}{x^*}, Y\fragmentco{0}{y^*}) + \ed_{\mB_{R}}^{w}(X\fragmentco{x^*}{|X|}, Y\fragmentco{y^*}{|Y|}).
    \] \lipicsEnd
\end{lemma}

Finally, we present a fact for a \PILLAR algorithm that computes $\selfed(X)$ when this quantity is bounded by $k$, in $\Oh(k^2)$ time. Such an algorithm can be viewed as an adaptation of the Landau–Vishkin algorithm \cite{LV88} for computing the self-edit distance.

\begin{fact}[{\cite[Lemma 4.5]{CKW23}} and {\cite[Fact 6.4]{GK25}}] \label{lm:selfed2}
    There is an algorithm that, given a string $X\in \Sigma^*$
    and an integer $k\in \mathbb{Z}_{> 0}$, computes the longest prefix $X\fragmentco{0}{i}$ and the longest suffix $X\fragmentco{j}{|X|}$ of $X$ such that $\selfed(X\fragmentco{0}{i}), \selfed(X\fragmentco{j}{|X|}) \le k$.
    Furthermore, the algorithm
    retrieves the breakpoint representations of some optimal self-alignments $\mA : X\fragmentco{0}{i} \onto X\fragmentco{0}{i}$ and $\mB : X\fragmentco{j}{|X|} \onto X\fragmentco{j}{|X|}$.
    The algorithm takes time $\Oh(k^2)$ plus $\Oh(k^2)$ \PILLAR operations.
\end{fact}

\subsubsection{Adapting the Algorithm}

We now adapt the dynamic algorithm of \cite{GK25} in three steps.
First, \cref{lem:bb_compded} extends \cite[Lemma 8.5]{GK25}, which maintains the edit distance of two strings subject to a bounded number of edits, so that it reports the weighted edit distance (capped at $k$) between any suffix of $X$ starting at one of the first $k+1$ positions and any prefix of $Y$ obtained by removing at most $k$ trailing characters.
Second, following the approach of~\cite[Lemma 8.7 and Claim 8.8]{GK25}, \cref{lem:dyn_prefix} combines \cref{lem:bb_compded} with \cref{thm:dynamic_ed} and the self-edit distance to report the weighted edit distances between $Y$ and all suffixes of $X$ that start within a short prefix $X_L$ of $X$, still subject to a bounded number of edits.
Finally, \cref{lem:prefixdyned} follows by locating such a short fragment $X_L$ and by rebuilding the data structure periodically.

\begin{restatable*}[Extension of {\cite[Lemma 8.5]{GK25}}]{lemma}{bbcompded}\label{lem:bb_compded}
    There exists a dynamic algorithm that, given positive integers $n \geq 2$ and $k$, oracle access to a normalized weight function $w : \Esigma^2 \to \fragmentcc{0}{W}$, and access to strings $X, Y \in \Sigma^*$ that initially satisfy $\selfed(X) \leq k$ and $\ed(X,Y) \leq k$, maintains, subject to $k$ edits in $X,Y$, a data structure that supports the following queries: given $x \in \fragment{0}{\min(k, |X|)}$ and $y \in \fragment{\max(0, |Y|-k)}{|Y|}$ output $\wed_{\leq k}(X\fragmentco{x}{|X|}, Y\fragmentco{0}{y})$.
    Here, $n$ bounds $|X|$ and $|Y|$ throughout the lifetime of the algorithm.
    The algorithm takes time $\Oh(Wk^2 \log ^2 n)$ plus $\Oh(k^2)$ \PILLAR operations for initialization, time $\Oh(Wk \log ^2 n)$ for each update, and time $\Oh(\log k)$ for each query.
\end{restatable*}
The proof appears in \cref{app:bb_compded}.

\begin{lemma}\label{lem:dyn_prefix}
    There exists a dynamic algorithm that, given positive integers $n \geq 2$ and $k$, oracle access to a normalized weight function $w : \Esigma^2 \to \fragmentcc{0}{W}$, and access to strings $X_L, X_R, Y \in \Sigma^*$ that initially satisfy $\wed(X, Y) \leq Wk$, and $|X_L| \leq k$, where $X \coloneqq X_L X_R$, maintains, subject to $k$ edits in $X_L, X_R, Y$, a data structure answering the following queries: given $s \in \fragment{0}{|X_L|}$, return $\wed(X\fragmentco{s}{|X|}, Y)$.
    Here, $n$ bounds $|X|$ and $|Y|$ throughout the lifetime of the algorithm.
    The algorithm takes time $\Oh(W^3k^2 \log ^2 (n+W))$ plus $\Oh(W^2k^2\log(W+1))$ \PILLAR operations for initialization, $\Oh(W^3k \log ^2 (n+W))$ time plus $\Oh(W^2k\log(W+1))$ \PILLAR operations for each update, and $\Oh(\log (Wk))$ for each query.
\end{lemma}

\begin{figure}[htbp]
    \centering
\begin{tikzpicture}[
    x=.82cm, y=.62cm, font=\small,
    line cap=round, line join=round
]
    \coordinate (query) at (1,0);
    \coordinate (rightstart) at (2.3,0);
    \coordinate (intersection) at (5.6,3.1);
    \coordinate (cut) at (7.6,5.2);
    \coordinate (finish) at (12,8);

    \fill[violet!7] (0,0) rectangle (7.6,6.7);
    \draw[gray!70] (0,0) rectangle (12,8);
    \draw[dashed,gray!60] (2.3,0) -- (2.3,8);
    \draw[dashed,violet!60] (7.6,0) -- (7.6,8);
    \draw[dashed,gray!60] (0,5.2) -- (12.5,5.2);
    \draw[dashed,violet!60] (0,6.7) -- (12.5,6.7);

    \draw[blue!55,line width=3.4pt]
        (rightstart) -- (2.3,.5) -- (3.6,1.8) -- (4.3,1.8)
        -- (intersection) -- (6.2,3.7) -- (6.2,4.5)
        -- (6.9,5.2) -- (cut) -- (8.6,6.2) -- (9.7,6.2)
        -- (10.3,6.8) -- (10.8,6.8) -- (finish);

    \draw[orange!80!black,line width=3.4pt]
        (query) -- (1.6,.6) -- (2.2,.6) -- (3.4,1.8)
        -- (3.4,2.2) -- (4.3,3.1) -- (intersection)
        -- (5.6,3.7) -- (6.1,4.2) -- (6.6,4.2) -- (cut);

    \draw[violet,densely dashed,line width=1.4pt]
        (query) -- (rightstart);

    \draw[green!45!black,line width=1.3pt]
        (query) -- (1.6,.6) -- (2.2,.6) -- (3.4,1.8)
        -- (3.4,2.2) -- (4.3,3.1) -- (intersection)
        -- (6.2,3.7) -- (6.2,4.5) -- (6.9,5.2) -- (cut)
        -- (8.6,6.2) -- (9.7,6.2) -- (10.3,6.8)
        -- (10.8,6.8) -- (finish);

    \fill[green!45!black] (query) circle[radius=2pt];
    \fill[blue!70!black] (rightstart) circle[radius=2pt];
    \fill[green!45!black] (intersection) circle[radius=2.5pt];
    \fill[violet] (cut) circle[radius=2.5pt];
    \fill[green!45!black] (finish) circle[radius=2pt];
    \node[above left=3pt] at (intersection) {$(x',y')$};
    \node[below right=3pt] at (cut) {$(x^*,y^*)$};

    \node[below left] at (0,0) {$0$};
    \node[below=4pt] at (query) {$s$};
    \node[below=4pt] at (rightstart) {$|X_L|$};
    \node[below=4pt] at (7.6,0) {$x^*$};
    \node[below=4pt] at (12,0) {$|X|$};
    \node[left] at (0,5.2) {$y^*$};
    \node[left] at (0,6.7) {$|Z|$};
    \node[left] at (0,8) {$|Y|$};
    \draw[black,decorate,decoration={brace,amplitude=4pt}]
        (-1.2,0) -- (-1.2,6.7) node[midway,left=7pt] {$Z$};
    \draw[black,decorate,decoration={brace,mirror,amplitude=4pt}]
        (0,-2.05) -- (2.3,-2.05) node[midway,below=7pt] {$X_L$};
    \draw[black,decorate,decoration={brace,mirror,amplitude=4pt}]
        (2.3,-.95) -- (7.6,-.95) node[midway,below=7pt] {$X_C$};
    \draw[black,decorate,decoration={brace,mirror,amplitude=4pt}]
        (2.3,-2.05) -- (12,-2.05) node[midway,below=7pt] {$X_R$};
    \draw[black,latex-latex] (12.4,5.2) -- (12.4,6.7)
        node[midway,right=3pt] {$\leq6K$};

    \draw[blue!55,line width=3.4pt] (0,-3.7) -- (.65,-3.7);
    \node[right,text=blue!70!black] at (.65,-3.7) {$\mO_R$};
    \draw[orange!80!black,line width=3.4pt] (2.6,-3.7) -- (3.25,-3.7);
    \node[right,text=orange!80!black] at (3.25,-3.7) {$\mO_L$};
    \draw[green!45!black,line width=1.3pt] (5.2,-3.7) -- (5.85,-3.7);
    \node[right,text=green!45!black] at (5.85,-3.7) {$\mO_s$};
    \draw[violet,densely dashed,line width=1.4pt] (7.8,-3.7) -- (8.45,-3.7);
    \node[right,text=violet] at (8.45,-3.7) {deletions of $\mA_s$};
\end{tikzpicture}
    \caption{The construction in \cref{lem:dyn_prefix} (schematic). The shaded rectangle represents the maintained instance $(X_LX_C,Z)$. The blue alignment $\mO_R$ and the orange optimal alignment $\mO_L \mid X\fragmentco{s}{x^*}\onto Y\fragmentco{0}{y^*}$ meet at $(x',y')$. The green optimal alignment $\mO_s$ follows $\mO_L$ up to this point and then $\mO_R$, passing through $(x^*,y^*)$. The dashed bottom segment followed by $\mO_R$ is $\mA_s$. In the illustrated case $X_C\neq X_R$, we have $\selfed(X_C)\geq17K>16K\geq4\wed_{\mA_s}(X\fragmentco{s}{|X|},Y)$, where $K\coloneqq Wk$.}
     \label{fig:dynamicprefix}
\end{figure}
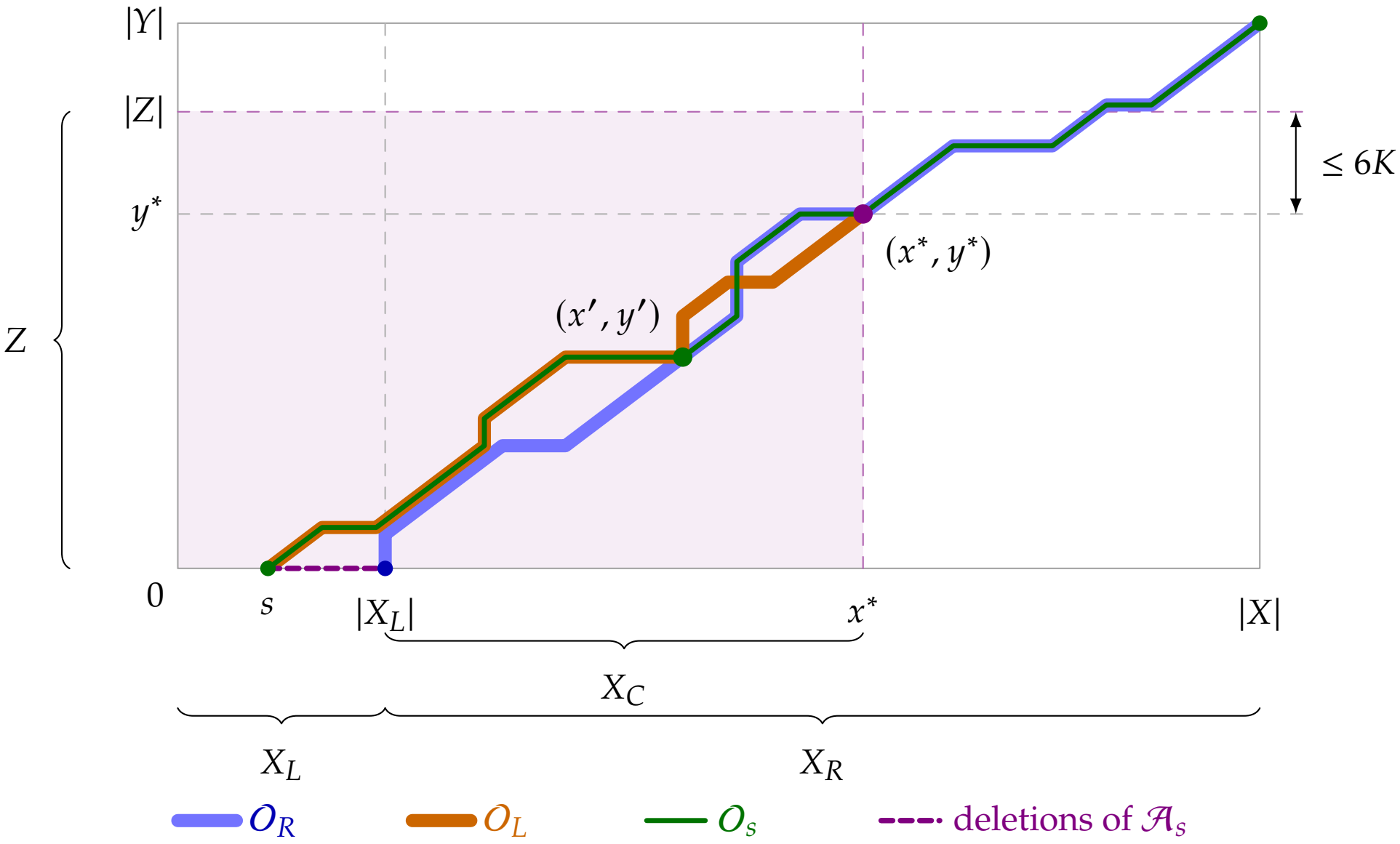

\begin{proof}
    See \cref{fig:dynamicprefix}. Let $K \coloneqq Wk$; note that $k \leq K$. Let $\hat{X}_L, \hat{X}_R$ and $\hat{Y}$ be the strings given to the algorithm at the initialization phase. Write $\hat{X} \coloneqq \hat{X}_L\hat{X}_R$.
    Let $\hat{X}_C$ be the longest prefix of $\hat{X}_R$ satisfying $\selfed(\hat{X}_C) \leq 19K$. Throughout the updates we will maintain the prefix $Z$ of $Y$ of length $\min(|Y|, |X_C| + 3K)$, and we let $\hat{Z}$ be this prefix at initialization.

    We maintain breakpoint representations of alignments $\mB_L \mid \hat{X}_L \onto X_L$, $\mB_R \mid \hat{X}_R \onto X_R$, $\mC \mid \hat{Y} \onto Y$ and $\mC_Z \mid \hat{Z} \onto Z$, representing changes made throughout the lifetime of the algorithm. Moreover, we maintain a prefix $X_C$ of $X_R$, initially $\hat{X}_C$, by tracking its end explicitly: an edit in $X_R$ is also applied to $X_C$ if $X_C=X_R$ or if it affects a position of $X_C$ (where an insertion of a character that becomes $X_R\position{i}$ affects $X_C$ if $i<|X_C|$), and otherwise leaves $X_C$ unchanged.
    Thus, edits in $X_L$ do not affect the cut defining the prefix $X_C$ of $X_R$, and every edit in $X_R$ induces at most one edit in $X_C$. Let $d_L,d_R,d_Y$ denote the numbers of edits applied to $X_L,X_R,Y$, respectively, so $d_L+d_R+d_Y\leq k$ and $\ed(\hat{X}_C,X_C)\leq d_R\leq k$.
    Throughout the lifetime of the algorithm, we have
    \begin{equation}\label{eq:dyn:bounds}
        \wed(X_R,Y)\leq 3K \qquad\text{and}\qquad W\cdot|X_L|+\wed(X_R,Y)\leq 4K.
    \end{equation}
    Indeed, \cref{lem:triw} applied to the alignment of $\hat{X}_R$ onto $\hat{X}$ that inserts $\hat{X}_L$ and to a $w$-optimal alignment of $\hat{X}$ onto $\hat{Y}$ yields $\wed(\hat{X}_R,\hat{Y})\leq W\cdot|\hat{X}_L|+\wed(\hat{X},\hat{Y})\leq 2K$, and \cref{lem:triw-cor} yields $\wed(X_R,Y)\leq \wed(\hat{X}_R,\hat{Y})+W\cdot(d_R+d_Y)$.
    Hence, $\wed(X_R,Y)\leq 2K+W\cdot(d_R+d_Y)$ and $W\cdot|X_L|\leq W\cdot(|\hat{X}_L|+d_L)\leq K+W\cdot d_L$, so both bounds follow from $W\cdot(d_L+d_R+d_Y)\leq K$.

    \subparagraph*{Initialization.}
    First, we use \cref{lm:selfed2} to compute $\hat{X}_C$.
    Then, we initialize the data structures of \cref{thm:dynamic_ed} and \cref{lem:bb_compded} with the following inputs:
    \begin{itemize}
        \item We initialize \cref{thm:dynamic_ed} with strings $\hat{X}_R,\hat{Y}$, length bound $2n$, and threshold $3K$ to maintain $\wed(X_R,Y)$; by \cref{eq:dyn:bounds}, the threshold is never exceeded.
        During the algorithm, in addition to $\wed(X_R,Y)$, we maintain the breakpoint representation of a $w$-optimal alignment $\mO_R \mid X_R \onto Y$ guaranteed by \cref{thm:dynamic_ed}, which we view as an alignment that maps the fragment $X\fragmentco{|X_L|}{|X|}$ of $X$ to $Y$. We also keep the largest position $y^* \in \fragment{0}{|Y|}$ satisfying $(x^*,y^*) \in \mO_R$, where $x^* \coloneqq |X_L| + |X_C|$. Note that, by \cref{thm:dynamic_ed}, this $y^*$ can be computed at initialization and after any update in $\Oh(K)$ time using the breakpoint representation of $\mO_R$. Moreover, $y^* \in \fragment{\max(|X_C|-3K, 0)}{\min(|X_C|+3K, |Y|)}$, because $\mO_R$ makes at most $\wed_{\mO_R}(X_R,Y)\leq 3K$ insertions and deletions.
        In the same scan, we store $d_R^* \coloneqq \wed_{\mO_R}(X\fragmentco{x^*}{|X|},Y\fragmentco{y^*}{|Y|}) = \wed(X\fragmentco{x^*}{|X|},Y\fragmentco{y^*}{|Y|})$.

        \item On the other hand, we also initialize \cref{lem:bb_compded} with strings $\hat{X}_L \hat{X}_C$, $\hat{Z}$ and threshold $21K$. Note that by doing so, for every start $s \in \fragment{0}{|X_L|}$ and the end position $y^* \in \fragment{\max(|X_C|-3K, 0)}{\min(|X_C|+3K, |Y|)} \subseteq \fragment{\max(0, |Z|-6K)}{|Z|}$ we have that the queried distance is bounded because
        \begin{align*}
            \wed(X\fragmentco{s}{|X_L| + |X_C|}, Z\fragmentco{0}{y^*})
            &= \wed(X\fragmentco{s}{x^*}, Y\fragmentco{0}{y^*}) \\
            &\leq W\cdot(|X_L|-s) + \wed(X\fragmentco{|X_L|}{x^*}, Y\fragmentco{0}{y^*}) \\
            &\leq W\cdot|X_L| + \wed(X_R, Y) \leq 4K,
        \end{align*}
        where the first inequality deletes $X\fragmentco{s}{|X_L|}$, the second one uses $(x^*,y^*)\in\mO_R$ and \cref{fct:split-alignment}, and the last one is \cref{eq:dyn:bounds}.
        In particular, \cref{lem:bb_compded} returns this distance exactly rather than $\infty$.

        We verify the remaining initialization conditions. The triangle inequality from \cref{lem:selfed-properties} gives
        \[
            \selfed(\hat{X}_L\hat{X}_C) \leq \selfed(\hat{X}_C) + 2\ed(\hat{X}_C,\hat{X}_L\hat{X}_C) \leq 19K+2|\hat{X}_L| \leq 21K.
        \]
        Moreover, taking $s=0$ in the preceding bound and appending the at most $6K$ remaining characters of $Z$ shows that $\ed(X_LX_C,Z) \leq \wed(X_LX_C,Z\fragmentco{0}{y^*})+6K \leq 10K$, in particular at initialization. Finally, $s\leq |X_L|\leq 2k\leq 21K$ and $|Z|-y^*\leq 6K$ place every query in the ranges allowed by the threshold $21K$.

    \end{itemize}
    Furthermore, we initialize $\mB_L$, $\mB_R$, $\mC$, and $\mC_Z$ using identity alignments.

    \subparagraph*{Update.}
    We interpret an edit as a pair $(\mB_i, \mC_i)$ of two alignments $\mB_i : X \onto X'$ and $\mC_i : Y \onto Y'$. If the update is in $X$, then $Y' = Y$, $\mC_i$ is the identity alignment and $X'$ is the new version after the edit encoded in $\mB_i$ is applied. The symmetric case applies if the edit is in $Y$.

    Given some edit $(\mB_i, \mC_i)$, we use its restriction to the affected string to update $\mB_L$, $\mB_R$, and $\mC$ using \cref{cor:alignment-composition-algorithm} in time $\Oh(k)$.

    Furthermore, we reflect an edit in $X_R$ or $Y$ in the instance of \cref{thm:dynamic_ed}. We also reflect the induced edits in $X_LX_C$ and $Z$ in the instance of \cref{lem:bb_compded}. An edit in $X_R$ induces at most one edit in $X_C$, and hence changes $|X_C|$ by at most one. Thus, an edit in $X$ induces at most one edit in $X_LX_C$ and at most one insertion or deletion at the end of $Z$. An edit in $Y$ induces at most two edits in $Z$: apply the edit if it affects the maintained prefix, and then, if necessary, insert or delete its last character to restore $|Z|=\min(|Y|,|X_C|+3K)$. The required character is retrieved from $Y$ with one \PILLAR operation.

    Consequently, at most two edits are passed to \cref{lem:bb_compded} per original update, so its lifetime of $21K$ edits suffices for all $k$ original updates. We update $\mC_Z$ by composing with these edits, again in $\Oh(k)$ time. Finally, we obtain the current $\mO_R$ and recompute $x^*$, $y^*$, and $d_R^*$ as at initialization.

    \subparagraph*{Query.}
    On input $s \in \fragment{0}{|X_L|}$, we query $\wed(X\fragmentco{s}{x^*}, Y\fragmentco{0}{y^*})$ from \cref{lem:bb_compded} (which returns it exactly, as shown above), and we output $\wed(X\fragmentco{s}{x^*}, Y\fragmentco{0}{y^*}) + d_R^*$.
    We prove the correctness in the following claim.

    \begin{claim}
        For each $s \in \fragment{0}{|X_L|}$, we have
        \begin{align}
            \wed(X\fragmentco{s}{|X|}, Y) = \wed(X\fragmentco{s}{x^*}, Y\fragmentco{0}{y^*}) + \wed(X\fragmentco{x^*}{|X|}, Y\fragmentco{y^*}{|Y|}). \label{eq:dyn:split}
        \end{align}
    \end{claim}
    \begin{claimproof}
        Fix $s \in \fragment{0}{|X_L|}$, and let $\mO_s \mid X\fragmentco{s}{|X|} \onto Y$ be a $w$-optimal alignment, to be chosen below.

        Note that the upper bound of \cref{eq:dyn:split} follows by a simple application of \cref{fct:split-alignment}.
        For the lower bound of \cref{eq:dyn:split}, it suffices to argue that there is $(x', y') \in \mO_s \cap \mO_R$ that satisfies $x' \leq x^*$ and $y' \leq y^*$.
        Indeed, we can use $(x',y'),(x^*, y^*), (|X|,|Y|) \in \mO_R$ and the optimality of $\mO_R$ to get
        \begin{align*}
            \wed(X\fragmentco{x'}{|X|}, Y\fragmentco{y'}{|Y|}) &= \wed(X\fragmentco{x'}{x^*}, Y\fragmentco{y'}{y^*}) +  \wed(X\fragmentco{x^*}{|X|}, Y\fragmentco{y^*}{|Y|}),
        \end{align*}
        which combined with $(s,0),(x',y'), (|X|,|Y|) \in \mO_s$ and the optimality of $\mO_s$ yields:
        \begin{align*}
            \MoveEqLeft \wed(X\fragmentco{s}{|X|}, Y) \\
            &= \wed(X\fragmentco{s}{x'}, Y\fragmentco{0}{y'}) +  \wed(X\fragmentco{x'}{|X|}, Y\fragmentco{y'}{|Y|}) \\
            &= \wed(X\fragmentco{s}{x'}, Y\fragmentco{0}{y'}) + \wed(X\fragmentco{x'}{x^*}, Y\fragmentco{y'}{y^*}) \\
            &\qquad +  \wed(X\fragmentco{x^*}{|X|}, Y\fragmentco{y^*}{|Y|}) \\
            &\geq \wed(X\fragmentco{s}{x^*}, Y\fragmentco{0}{y^*}) + \wed(X\fragmentco{x^*}{|X|}, Y\fragmentco{y^*}{|Y|}). && \text{(\cref{fct:split-alignment})}
        \end{align*}
        Now, to prove that such $(x',y') \in \mO_s \cap \mO_R$ exists, consider the alignment $\mA_s \mid X\fragmentco{s}{|X|} \onto Y$ that deletes the first $|X_L|-s$ characters, and then follows $\mO_R$, which has cost at most
        \[
            \wed_{\mA_s}(X\fragmentco{s}{|X|}, Y) \leq W\cdot(|X_L|-s) + \wed(X_R, Y) \leq W\cdot|X_L|+\wed(X_R,Y) \leq 4K,
        \]
        where the last inequality is \cref{eq:dyn:bounds}.
        It suffices to prove that at least one of $x^*=|X|$, $s = |X_L|$, or $\selfed(X\fragmentco{|X_L|}{x^*}) > 4 \cdot \wed_{\mA_s}(X\fragmentco{s}{|X|},Y)$ holds. Indeed, let $\mO_L \mid X\fragmentco{s}{x^*} \onto Y\fragmentco{0}{y^*}$ be a $w$-optimal alignment. Apply \cref{lem:selfed-lb} to $\mA_s$, with cut vertices $(|X_L|,0)$ and $(x^*,y^*)$, and $w$-optimal alignments $\mO_L$ and $\mO_R$ (shifting the $X$-coordinates by $s$). If $x^*=|X|$, our choice of $y^*$ gives $y^*=|Y|$, so the second cut is the final vertex. The lemma yields a point $(x',y')\in\mO_L\cap\mO_R$ and a $w$-optimal alignment obtained by following $\mO_L$ up to $(x',y')$ and then $\mO_R$. Choose this alignment as $\mO_s$. Since $(x',y')\in\mO_L$, it satisfies $x'\leq x^*$ and $y'\leq y^*$, as required.
        Thus, assuming $x^* < |X|$ and $s < |X_L|$, it remains to prove $\selfed(X_C) > 16K$.

        We distinguish two cases: either $\hat{X}_C = \hat{X}_R$ or $\selfed(\hat{X}_C) = 19K$ because of the maximality of $\hat{X}_C$ and continuity of $\selfed$ from \cref{lem:selfed-properties}. In the former case, we have $X_C = X_R$ by construction and so $x^* = |X_L|+|X_C| = |X|$. In the latter case, we have $\selfed(X_C) \geq \selfed(\hat{X}_C) - 2\ed(\hat{X}_C, X_C) \geq 19K - 2k \geq 17K > 16K \geq 4\wed_{\mA_s}(X\fragmentco{s}{|X|},Y)$ because of the triangle inequality from \cref{lem:selfed-properties} and $k\leq K$.
    \end{claimproof}

    \subparagraph{Runtime.}
    Recall that $K=Wk$. Computing $\hat{X}_C$ takes time $\Oh(K^2)$ plus $\Oh(K^2)$ \PILLAR operations by \cref{lm:selfed2}. Initializing \cref{thm:dynamic_ed} (with threshold $3K$) takes $\Oh(WK^2\log^2 (n+W))$ time plus $\Oh(K^2\log(W+1))$ \PILLAR operations, and initializing \cref{lem:bb_compded} (with threshold $21K$) takes $\Oh(WK^2\log^2 n)$ time plus $\Oh(K^2)$ \PILLAR operations. All additional work scans breakpoint representations of size $\Oh(K)$, using $\Oh(K)$ \PILLAR operations to retrieve the characters needed for $d_R^*$ and for $Z$. Each update invokes \cref{thm:dynamic_ed} at most once, which takes $\Oh(W^2K\log^2 (n+W))$ time plus $\Oh(WK\log(W+1))$ \PILLAR operations, and \cref{lem:bb_compded} at most two times, which takes $\Oh(WK\log^2 n)$ time, and performs $\Oh(K)$ additional work. A query invokes \cref{lem:bb_compded} and adds the stored $d_R^*$, taking time $\Oh(\log K)$. Since $K=Wk$, these bounds match the claimed ones.
\end{proof}

\prefixdyned

\begin{proof}
    Let $K\coloneqq Wk$.
    Every $(x,d)\in\mathrm{Pref}_k(X,Y)$ satisfies $\abs{|X|-x-|Y|}\leq d\leq k$, so $|\mathrm{Pref}_k(X,Y)|\leq 2k+1$.
    We store $\mathrm{Pref}_k(X,Y)$ explicitly and recompute it after every update, so a query takes $\Oh(k)$ time.
    Upon initialization and after every $k$th update, we start a new \emph{phase} and rebuild all data structures using \PILLAR operations on the current strings $\hat{X},\hat{Y}$: we set
    \[
        a\coloneqq\max\{0,|\hat{X}|-|\hat{Y}|-3k\} \quad\text{and}\quad b\coloneqq\max\{a,\min\{|\hat{X}|,|\hat{X}|-|\hat{Y}|+3k\}\},
    \]
    so that $0\leq a\leq b\leq|\hat{X}|$ and $b-a\leq 6k$, and check whether $\wed(\hat{X}\fragmentco{a}{|\hat{X}|},\hat{Y})\leq 8K$ using \cref{fct:static_ed}.

    \begin{claim}\label{clm:prefixdyned:phase}
        If $\mathrm{Pref}_k(X,Y)\neq\emptyset$ at some point during the phase, then $\wed(\hat{X}\fragmentco{a}{|\hat{X}|},\hat{Y})\leq 8K$.
    \end{claim}
    \begin{claimproof}
        Let $\mB\mid\hat{X}\onto X$ and $\mC\mid\hat{Y}\onto Y$ represent the at most $k$ edits made so far in the phase, so that $\ed_{\mB}(\hat{X},X)+\ed_{\mC}(\hat{Y},Y)\leq k$, and consider $(x,d)\in\mathrm{Pref}_k(X,Y)$.
        Pick $\hat{x}$ with $(\hat{x},x)\in\mB$.
        The restriction of $\mB$ to an alignment of $\hat{X}\fragmentco{\hat{x}}{|\hat{X}|}$ onto $X\fragmentco{x}{|X|}$ makes at most $\ed_{\mB}(\hat{X},X)$ edits, so \cref{lem:triw-cor} (applied to the inverse alignments) yields $\wed(\hat{X}\fragmentco{\hat{x}}{|\hat{X}|},\hat{Y})\leq d+W\cdot k\leq 2K$.
        Moreover, $\abs{(|\hat{X}|-\hat{x})-(|X|-x)}\leq\ed_{\mB}(\hat{X},X)$ and $\abs{|\hat{Y}|-|Y|}\leq\ed_{\mC}(\hat{Y},Y)$, so $\abs{|\hat{X}|-\hat{x}-|\hat{Y}|}\leq d+k\leq 2k$, which implies $a\leq\hat{x}\leq b$.
        Since deleting $\hat{X}\fragmentco{a}{\hat{x}}$ costs at most $W\cdot(b-a)\leq 6K$, we conclude that $\wed(\hat{X}\fragmentco{a}{|\hat{X}|},\hat{Y})\leq 6K+2K=8K$.
    \end{claimproof}

    \subparagraph*{Case 1: $\wed(\hat{X}\fragmentco{a}{|\hat{X}|},\hat{Y})>8K$.}
    By \cref{clm:prefixdyned:phase}, $\mathrm{Pref}_k(X,Y)$ remains empty during the phase.

    \subparagraph*{Case 2: $\wed(\hat{X}\fragmentco{a}{|\hat{X}|},\hat{Y})\leq 8K$.}
    We maintain $X=X_{\mathsf{pre}}X_LX_R$, starting from $\hat{X}\fragmentco{0}{a}$, $\hat{X}\fragmentco{a}{b}$, and $\hat{X}\fragmentco{b}{|\hat{X}|}$, by applying each edit of $X$ to the part containing the edited position (insertions at either endpoint of $X_L$ go to $X_L$), and we store $|X_{\mathsf{pre}}|$.
    An instance of \cref{lem:dyn_prefix} for $X_L$, $X_R$, and $Y$ with parameters $n$ and $8k$ receives all edits of $X_L$, $X_R$, and $Y$; its assumptions hold as $b-a\leq 6k\leq 8k$, $\wed(\hat{X}\fragmentco{a}{|\hat{X}|},\hat{Y})\leq 8K = W\cdot 8k$, and a phase has at most $k\leq 8k$ updates.
    After the rebuild and after each update, we query it for every $s\in\fragment{0}{|X_L|}$, which yields $\wed(X\fragmentco{|X_{\mathsf{pre}}|+s}{|X|},Y)$, and keep the pairs with distance at most $k$.
    This suffices since every $(x,d)\in\mathrm{Pref}_k(X,Y)$ satisfies $|X_{\mathsf{pre}}|\leq x\leq|X_{\mathsf{pre}}|+|X_L|$: the length $\ell\coloneqq|X|-x$ satisfies $|\hat{Y}|-2k\leq\ell\leq|\hat{Y}|+2k$, whereas $|X_LX_R|\geq|\hat{Y}|+2k$ unless $a=0$ (and then $X_{\mathsf{pre}}$ stays empty), and $|X_R|\leq|\hat{Y}|-2k$ unless $b=|\hat{X}|$ (and then $X_R$ stays empty).

    \subparagraph*{Runtime.}
    A rebuild takes $\Oh(W^3k^2\log^2(n+W))$ time plus $\Oh(W^2k^2\log(W+1))$ \PILLAR operations by \cref{fct:static_ed} (with threshold $8K$) and \cref{lem:dyn_prefix}, which amortizes to $\Oh(W^3k\log^2(n+W))$ time plus $\Oh(W^2k\log(W+1))$ \PILLAR operations per update of the phase.
    Moreover, each update costs $\Oh(W^3k\log^2(n+W))$ time plus $\Oh(W^2k\log(W+1))$ \PILLAR operations in \cref{lem:dyn_prefix} and $\Oh(k\log (Wk))$ time for the $|X_L|+1\leq 7k+1$ queries.
\end{proof}

\appendix
\section{Deferred Proofs}
\label{sec:appendix}

\metricpartition

\begin{proof}
Choose a radius \(R\) uniformly from \([\Delta/4,\Delta/2]\), choose a
uniformly random permutation \(\pi\) of \(X\), and assign each \(x\in X\) to the first
point \(z\) in \(\pi\) satisfying \(d(x,z)\le R\).  Points assigned to the same center
are at distance at most \(2R\le\Delta\), proving the first property.

For \(x\in X\) and \(r\ge 0\), let \(B(x,r)=\{z\in X : d(x,z)\le r\}\).
Fix \(x,y\in X\), and write \(\delta=d(x,y)\).  If
\(\delta\ge\Delta/8\), the second property follows from the trivial upper bound 1 and
\(\log(2N)\ge\log 4>1\).
Assume henceforth that \(\delta<\Delta/8\).  For a fixed value of \(R\), let
\[
  A=B(x,R-\delta)
  \qquad\text{and}\qquad
  U=B(x,R+\delta).
\]
Every possible center of either \(x\) or \(y\) belongs to \(U\).  If the first point of
\(U\) in the permutation belongs to \(A\), then it lies within distance \(R\) of both
\(x\) and \(y\), so the two points are assigned to the same center.  Consequently,
conditional on \(R\),
\[
  \Pr[\cP(x)\ne\cP(y)\mid R]
  \le 1-\frac{|A|}{|U|}
  \le \log\frac{|U|}{|A|}.
\]
Set \(V(r)=|B(x,r)|\) and \(f(r)=\log V(r)\).  Averaging the last inequality over
\(R\in[\Delta/4,\Delta/2]\) gives
\begin{align*}
  \Pr[\cP(x)\ne\cP(y)]
  &\le \frac{4}{\Delta}
     \int_{\Delta/4}^{\Delta/2}
       \bigl(f(r+\delta)-f(r-\delta)\bigr)\,dr\\
  &=\frac{4}{\Delta}\left(
      \int_{\Delta/2-\delta}^{\Delta/2+\delta} f(s)\,ds
      -\int_{\Delta/4-\delta}^{\Delta/4+\delta} f(s)\,ds
    \right)\\
  &\le \frac{4}{\Delta}\cdot 2\delta\log(2N)
   =8\log(2N)\cdot\frac{\delta}{\Delta}.
\end{align*}
This proves the claim.
\end{proof}

\subsection{Proof of Lemma~\ref{lem:bb_compded}}\label{app:bb_compded}

Before the proof, we recall the construction behind \cite[Lemma 8.5]{GK25}, which maintains a $w$-optimal alignment of a string $X$ onto a string $Y$ as a shortest path between two corners of a grid graph.
Our extension modifies only the two extreme \emph{separators} of this construction, so that we obtain the distances between many pairs of vertices instead of a single pair; everything in between remains as in~\cite{GK25}.

\subparagraph*{Graphs and matrices.}
The \emph{alignment graph} of $X$ and $Y$ has vertex set $\fragment{0}{|X|}\times\fragment{0}{|Y|}$ and, whenever both endpoints exist, edges from $(x,y)$ to $(x+1,y)$, $(x,y+1)$, and $(x+1,y+1)$ of costs $w(X\position{x},\varepsilon)$, $w(\varepsilon,Y\position{y})$, and $w(X\position{x},Y\position{y})$, respectively.
Hence, the distance from $(x,y)$ to $(x',y')$ is $\wed(X\fragmentco{x}{x'},Y\fragmentco{y}{y'})$ if $x\leq x'$ and $y\leq y'$.
The \emph{augmented} alignment graph also contains the reverse of every edge, at cost $W+1$; this makes all distances finite without changing those above.
The \emph{boundary matrix} of $X$ and $Y$ stores the distances in the augmented graph from all \emph{input} vertices (those with $x=0$ or $y=0$) to all \emph{output} vertices (those with $x=|X|$ or $y=|Y|$), both ordered along the boundary from $(0,|Y|)$ to $(|X|,0)$.
By planarity, this matrix $A$ is \emph{Monge}, that is, $A_{i,j}+A_{i+1,j+1}\leq A_{i,j+1}+A_{i+1,j}$ holds for all $i,j$; its \emph{core} consists of the pairs $(i,j)$ for which this inequality is strict.
Moreover, $A$ is \emph{$(W+1)$-bounded-difference}: adjacent entries differ by at most $W+1$.
Integer Monge matrices with this property have cores of size $\Oh(W)$ times their smaller dimension, and the min-plus product $A\otimes B$ of two suitably represented Monge matrices can be computed in time near-linear in their dimensions and core sizes.

\subparagraph*{Blocks and separators.}
Let $\widehat X,\widehat Y$ be the initial strings.
Unless they are short, \cite[Lemma 7.1]{GK25} partitions $\widehat X$ into blocks $\widehat X_i=\widehat X\fragmentco{\widehat x_i}{\widehat x_{i+1}}$ of length $\Theta(k)$, for $i\in\fragmentco{0}{m}$, and assigns to each of them a fragment $\widehat Y_i=\widehat Y\fragmentco{\widehat y_i}{\widehat y'_{i+1}}$ of length $\Oh(k)$ that extends the range $\fragmentco{\widehat x_i}{\widehat x_{i+1}}$ by $\Theta(k)$ positions in both directions (truncated to $\widehat Y$).
It also returns a set $F$ of $\Oh(k)$ indices such that $\widehat X_i=\widehat X_{i-1}$ and $\widehat Y_i=\widehat Y_{i-1}$ hold for all $i\notin F$.
The edits performed so far are recorded by the \emph{update alignments} of $\widehat X$ onto $X$ and of $\widehat Y$ onto $Y$, which map $\widehat X_i$ and $\widehat Y_i$ to the current fragments $X_i=X\fragmentco{x_i}{x_{i+1}}$ and $Y_i=Y\fragmentco{y_i}{y'_{i+1}}$.
Let $G_i$ be the subgraph of the augmented alignment graph induced by $\fragment{x_i}{x_{i+1}}\times\fragment{y_i}{y'_{i+1}}$, and let $G$ be the union of these subgraphs.
For $i\in\fragmentoo{0}{m}$, the graphs $G_{i-1}$ and $G_i$ share the separator $V_i=\{(x_i,y) : y\in\fragment{y_i}{y'_i}\}$; in~\cite{GK25}, $V_0=\{(0,0)\}$ and $V_m=\{(|X|,|Y|)\}$.
Let $D_{i,j}$ be the matrix of distances in $G$ from $V_i$ to $V_j$.
By the monotonicity of shortest paths~\cite[Lemma 5.2]{GK25}, every $D_{i,i+1}$ is a submatrix of the boundary matrix of $X_i$ and $Y_i$; moreover, as every path from $V_0$ to $V_m$ in $G$ visits all separators, $D_{0,m}=D_{0,1}\otimes\cdots\otimes D_{m-1,m}$.
These products are maintained in a balanced binary tree with leaves $D_{i,i+1}$ and root $D_{0,m}$.
Initially, identical subtrees are shared, so only $\Oh(k\log n)$ nodes are built explicitly; an edit affects $\Oh(1)$ leaves, which are rebuilt together with their $\Oh(\log n)$ ancestors.

\subparagraph*{Weaker assumption.}
Initially, \cite[Lemma 8.5]{GK25} requires $\wed(X,Y)\leq k$, whereas \cref{lem:bb_compded} requires only $\ed(X,Y)\leq k$.
The stronger bound is needed there only to show that $G$ contains a $w$-optimal alignment of $X$ onto $Y$ and to retrieve this alignment.
We replace the former argument below and do not need the latter; the remaining steps, including \cite[Lemma 7.1]{GK25}, use only that $\ed(X,Y)\leq k$ and, consequently, $\big||X|-|Y|\big|\leq k$.

\bbcompded

\begin{proof}
    We modify the construction of \cite[Lemma 8.5]{GK25}, using its notation. Let $\widehat X,\widehat Y$ be the initial strings and $d_X,d_Y$ the costs of the maintained update alignments. Then $d_X+d_Y\leq k$ and $\ed(X,Y)\leq2k$.
    Since the output is capped at $k$, a query $(a,b)$ needs to be answered exactly only if $d\coloneqq\wed(X\fragmentco{a}{|X|},Y\fragmentco{0}{b})\leq k$; in this case, every vertex $(u,v)$ of a $w$-optimal alignment of $X\fragmentco{a}{|X|}$ onto $Y\fragmentco{0}{b}$ satisfies $|(u-a)-v|\leq d\leq k$ by \cite[Lemma 5.3]{GK25} (as $w$ is normalized), and hence $-k\leq u-v\leq 2k$.

    If $\min\{|\widehat X|,|\widehat Y|\}\leq6k$, then $|X|+|Y|\leq14k$ throughout the updates. Apply \cite[Theorem 5.10]{GK25} to $\#X,Y\#$ for a fixed sentinel $\#\notin\Sigma$, extending $w$ by $w(\#,a)=w(a,\#)\coloneqq W$ for $a\in\Esigma$, allowing either original string to be empty. A query $(a,b)$ asks for the boundary distance from $(a+1,0)$ to $(|X|+1,b)$, which equals $\wed(X\fragmentco{a}{|X|},Y\fragmentco{0}{b})$ by \cite[Lemma 5.2]{GK25} and is retrieved in $\Oh(\log k)$ time by \cite[Lemma 4.4]{GK25}; we return $\infty$ if it exceeds $k$. All claimed bounds follow.

    Otherwise, use parameter $2k$, so \cite[Lemma 7.1]{GK25} is applied with threshold $6k$, yielding $|\widehat X_i|\in\fragmentco{6k}{12k}$, $\widehat y_i=\max\{0,\widehat x_i-6k\}$, and $\widehat y'_{i+1}=\min\{|\widehat Y|,\widehat x_{i+1}+18k\}$. Since $d_X+d_Y\leq k$ and each edit shifts every block boundary by at most one position (as in \cite{GK25}, we map the boundaries through the edits one at a time), the current blocks satisfy $|X_i|\geq5k$, $y_i\leq\max\{0,x_i-5k\}$, and $y'_{i+1}\geq\min\{|Y|,x_{i+1}+17k\}$. Retain the interior separators and set $V_0=\{(a,0):a\in\fragment{0}{\min\{k,|X|\}}\}$ and $V_m=\{(|X|,b):b\in\fragment{\max\{0,|Y|-k\}}{|Y|}\}$. These lie on the input boundary of $G_0$ and output boundary of $G_{m-1}$: $x_1\geq5k$ and $y_{m-1}\leq\max\{0,|X|-10k\}\leq\max\{0,|Y|-8k\}\leq\max\{0,|Y|-k\}$.

    For $(a,0)\in V_0$ and $(|X|,b)\in V_m$ with $d\coloneqq\wed(X\fragmentco{a}{|X|},Y\fragmentco{0}{b})\leq k$, consider a $w$-optimal alignment of $X\fragmentco{a}{|X|}$ onto $Y\fragmentco{0}{b}$. Every vertex $(u,v)$ on this alignment satisfies $-k\leq u-v\leq2k$, so the block bounds imply that its portion with $u\in\fragment{x_i}{x_{i+1}}$ lies in $G_i$. Thus, $G=\bigcup_iG_i$ contains the alignment and its endpoint distance equals $d$ by \cite[Lemma 5.2]{GK25}. If $d>k$, then the endpoint distance in $G$ is at least $d>k$, because $G$ is a subgraph of the augmented alignment graph of \cite[Section 5]{GK25}, in which the distance between these two vertices equals $d$ by \cite[Lemma 5.2]{GK25}; hence, we return $\infty$ whenever the retrieved entry exceeds $k$.

    Order $V_0$ by increasing first coordinate and the other sets by decreasing second coordinate. Each $D_{i,i+1}$ is a contiguous submatrix of the block boundary matrix, and the separator factorization $D_{0,m}=\bigotimes_{i=0}^{m-1}D_{i,i+1}$ remains valid. These matrices are Monge and $(W+1)$-bounded-difference, so all tree matrices have dimensions $\Oh(k)$ and core size $\Oh(Wk)$ by \cite[Observation 5.7 and Lemmas 4.9--4.10]{GK25}. The initialization and update analyses of \cite[Lemma 8.5]{GK25} apply with two additions; note that the lifetime of $\floor{2k/W}$ edits in \cite[Lemma 8.5]{GK25} is only used there to bound the maintained distance $\wed(X,Y)$, which we do not need, whereas the bounds on the block lengths used above hold for any $k$ edits.
    First, \cite{GK25} extends $F$ so that $\fragmentco{0}{m}\setminus F\subseteq\fragment{2}{m-5}$; thus, $0,1,m-1\in F$, so the leaves $0$ and $m-1$ are built explicitly, and the equalities $D_{i,i+1}=\cdots=D_{i'-1,i'}$ for consecutive $i,i'\in F\cup\{m\}$, which justify sharing identical subtrees, only involve matrices $D_{j,j+1}$ with $j\in\fragment{1}{m-2}$; these are unaffected by the new sets $V_0$ and $V_m$, as we retain the interior separators.
    Second, after each edit, we also rebuild the leaves $0$ and $m-1$, retrieving $D_{0,1}$ and $D_{m-1,m}$ as contiguous submatrices of the boundary matrices of $G_0$ and $G_{m-1}$ in $\Oh(Wk\log^2 n)$ time~\cite[Theorem 5.10 and Lemma 4.7]{GK25}, as well as their $\Oh(\log n)$ ancestors in $\Oh(Wk\log n)$ time each~\cite[Lemma 4.6]{GK25}; hence, an update still takes $\Oh(Wk\log^2 n)$ time. Finally, \cite[Lemma 4.4]{GK25} retrieves the requested entry of $D_{0,m}$ in $\Oh(\log k)$ time.
\end{proof}

\bibliographystyle{alphaurl}
\bibliography{main}
\end{document}